\documentclass[%
 aps,
 reprint,
 preprintnumbers,
 nofootinbib,
 amsmath,amssymb,
 prd,
twocolumn,
]{revtex4-2}

\usepackage{amsmath}
\usepackage{amssymb}
\usepackage{slashed}  % for Feynman/Dirac slash

\usepackage{graphicx}% Include figure files
\usepackage{dcolumn}% Align table columns on decimal point
\usepackage{bm}% bold math
\usepackage{hyperref}% add hypertext capabilities
\usepackage[normalem]{ulem} % for \sout{}

\usepackage{booktabs} % Make tables bearable to look at
\usepackage[svgnames,table]{xcolor}
\usepackage[caption=false]{subfig}

\usepackage{mathrsfs} % Lagrangian (\mathscr{L})
\usepackage{multirow}

\usepackage{color} % for coloured text
\usepackage{parskip}

\newcommand\op{\theta}
\newcommand\crit{\theta_{\mathrm{c}}}
\newcommand\thetadot{\langle|\dot{\op}|_c\rangle}
\newcommand\dyn{\langle\mathbf{d}\rangle}
\newcommand\Tself{T_\text{f,self}}
\newcommand\Tlat{T_\text{f,lat}}
\newcommand\alphaT{\alpha_{\bar{\theta}}}
\newcommand\bubbleProb{P_\mathrm{c}^\mathrm{normalised}}

\newcommand{\standardExtraRowHeight}{\setlength{\extrarowheight}{3pt}}

\graphicspath{
  {./}
}

\begin{document}

\preprint{HIP-2026-26/TH}

\title{Convergence of nucleation rate calculations for first-order phase transitions}

\newcommand{\HIPetc}{\affiliation{
Department of Physics and Helsinki Institute of Physics,
PL 64, % (Gustaf H\"{a}llstr\"{o}min katu 2),
FI-00014 University of Helsinki,
Finland
}}

\newcommand{\Nottingham}{\affiliation{
    School of Physics and Astronomy,
    University of Nottingham,
    Nottingham NG7 2RD,
    U.K.
}}

\author{Oliver Gould}
\email{oliver.gould@nottingham.ac.uk}
\Nottingham

\author{Anna Kormu}
\email{anna.kormu@helsinki.fi}
\HIPetc

\author{David J. Weir}
\email{david.weir@helsinki.fi}
\HIPetc

\date{December 9, 2026}% It is always \today, today,

\begin{abstract}
We study bubble nucleation in the real singlet scalar theory -- a $\phi^3+\phi^4$ theory with a tree-level potential barrier. We perform lattice simulations to determine the bubble nucleation rate and present the full calculation of the thermodynamic phase transition parameters from lattice simulations at the 
time of phase transition completion.
Comparing our lattice results to perturbation theory, we find extremely good
agreement on homogeneous thermodynamic observables already at one-loop order.
At fixed temperature, the bubble nucleation rate shows a significantly
larger disagreement between methods, though this is reduced at one-loop
compared to tree-level.
Further,
investigating different parameter points
with successively weaker couplings, we find
that perturbative predictions of the
nucleation rate do converge broadly as expected towards the lattice result.
\end{abstract}

\maketitle

\section{Introduction}

First-order phase transitions are of widespread interest in physics. In the Standard Model of particle physics, there are no first-order primordial phase transitions~\cite{Kajantie:1996mn, Csikor:1998eu, DOnofrio:2015gop}. However they have regularly been invoked as a mechanism to explain physics ranging from dark matter~\cite{Schwaller:2015tja, Chala:2016ykx, Croon:2018erz,Breitbach:2018ddu,Fairbairn:2019xog,Baker:2019ndr,Ahmadvand:2021vxs,Azatov:2021ifm,Baldes:2022oev,Giudice:2024tcp,Ai:2024ikj, Benso:2025vgm} to the baryon number asymmetry~\cite{Kuzmin:1985mm, Cline:2021iff, Ellis:2022lft, Bruggisser:2022rdm, Kanemura:2023juv, Idegawa:2023bkh} (see Refs.~\cite{Cline:2006ts,Morrissey:2012db,vandeVis:2025efm} for reviews). A first-order phase transition would also produce a stochastic background of gravitational waves, which might in certain circumstances be observable~\cite{Gowling:2022pzb,Caprini:2024hue,Hindmarsh:2024ttn} and has even been suggested as a partial explanation for the tentative observations by pulsar timing arrays~\cite{Bringmann:2023opz,Bringmann:2026xcx,Madge:2023dxc,Goncalves:2025uwh}. Phase transitions are also studied in the laboratory, in systems ranging from superfluids~\cite{QUEST-DMC:2024crp, Zenesini:2023afv} to ultracold atoms~\cite{Jenkins:2023npg, Song:2021pyy}.

A first-order phase transition begins with the nucleation of bubbles of the new phase. The details of the bubble nucleation rate calculation are therefore very important. However, they are also difficult to get right.
Historically, the rates have been calculated by the instanton method introduced by Callan and Coleman \cite{Coleman:1977py, Callan:1977pt} that generalised Langer's classical theory of nucleation~\cite{Langer:1967ax} to relativistic fields. In the finite temperature case, the early papers by Langer~\cite{Langer:1967ax, Langer:1969bc, langer1974metastable} introduce the calculation at one-loop.
Later, both Linde~\cite{Linde:1980tt} and Affleck~\cite{Affleck:1980ac} arrive 
at different conclusions, both disagreeing with Langer.
Affleck's formula misses radiative corrections, while Linde's formula fails to properly treat the negative mode for over-barrier transitions. A related calculation of the sphaleron rate yielded a third different expression~\cite{Arnold:1987mh}. The bubble nucleation calculations have been revisited again in Refs.~\cite{Plascencia:2015pga, Andreassen:2016cff, Ai:2019fri}, finding apparent consensus at zero temperature, although some open questions remain on details of the derivation~\cite{Garbrecht:2025tos}. Besides the instanton and direct methods, Langer's statistical approach to bubble nucleation has been
re-examined in the context of cosmology, raising questions about the validity of
Langer's approach~\cite{Pirvu:2024nbe}. Refs.~\cite{Hirvonen:2025hqn,
Gould:2026mtl} concluded
that Langer's approach should work when the metastable phase is sufficiently
well thermalised, expected to hold for strongly exponentially suppressed rates
$\sim e^{-100}$.

At the same time, analogue experiments are investigating the bubble nucleation rate in a laboratory setting. While there is
qualitative agreement~\cite{Zenesini:2023afv, Song:2021pyy}, a fully realised quantitative comparison between theory and experiment is still missing. Besides bubble nucleation in cold atom systems, there are long-standing studies of the A-B transition of Helium-3 which remain inconclusive~\cite{QUEST-DMC:2024crp}.

Regardless of whether we are interested in a phase transition in the early universe, an analogue system, or some other physical model, the general idea is the same. As a system cools down, at some point it will reach the critical temperature $T_{\rm c}$,
defined to be the temperature at which there are two degenerate minima in the effective potential.
After further supercooling, the
system is initially in the metastable (false vacuum) state and has to overcome the potential barrier either by thermal fluctuations or quantum tunnelling in order to enter the energetically favourable stable phase (true vacuum).
This results in bubbles of the stable phase emerging, expanding and colliding with each other, surrounded by the metastable phase. 

In this paper we work in a high-temperature effective field theory. Focusing on the dynamics of only one isolated bubble and its real time evolution from the metastable phase to the stable phase, we will determine
the bubble nucleation rate. By determining the temperature $T_\text{f}$ at which the phase transition completes
we will establish how quickly the metastable phase is converted to the stable phase. 

The method we use is similar to Langer's approach, but the system is treated nonperturbatively by combining lattice Monte Carlo simulations and real-time evolution. This method was first introduced by Moore to study sphalerons~\cite{Moore:1998swa} and later 
applied to bubble nucleation at the electroweak scale
in Ref.~\cite{Moore:2000jw}, with subsequent studies in Refs.~\cite{Moore:2001vf, Gould:2022ran, Gould:2024chm}.

Besides the statistical field theory approach mentioned above, bubble nucleation
can be studied as a real-time process~\cite{Grigoriev:1988bd,
valls1990nucleation, Alford:1991qg, Alford:1993zf, Alford:1993ph,
Borsanyi:2000ua}. In these works, nucleation theory was tested by studying the
time evolution of discretised scalar fields in the presence of a thermal bath.
Notably, Refs.~\cite{valls1990nucleation, Alford:1993ph,  Borsanyi:2000ua}
studied bubble nucleation in 2+1 spacetime dimensions with a tree-level barrier
and the same potential as ours.   This method involves evolving the fields in time, waiting until a growing bubble appears and recording the time taken for the bubble to appear. Since the nucleation rate 
varies exponentially with temperature,
and good statistics are needed to produce a reliable estimate, this approach is only viable over a narrow temperature range for which the nucleation rate is sufficiently fast. Recently, these real-time studies have been revisited in Refs.~\cite{Batini:2023zpi, Pirvu:2024nbe,Dutka:2025ghb, Hirvonen:2025hqn,Gould:2026mtl}. 

In this paper, we continue the story from
Refs.~\cite{Gould:2021dzl,Gould:2024chm} where we study a model of a single real scalar field. This theory is chosen due to the simpler perturbative expansion~\cite{Ekstedt:2022zro, Gould:2023ovu} that should allow us to understand the underlying dynamics. Furthermore, since this theory has a barrier already at tree-level, it is
expected to result in stronger transitions~\cite{Chung:2012vg}. In the context of the scalar extended Standard Model (xSM), this feature has been argued to be crucial for the transition to be strong enough to produce an observable gravitational wave signal~\cite{Ellis:2022lft} (see also Ref.~\cite{Gould:2019qek}).

In Ref.~\cite{Gould:2021dzl}, it was demonstrated that the dynamics of stronger transitions are better captured by perturbative estimates, compared to their weaker counterparts. The loop expansion parameter is inversely proportional to the latent heat of the transition, so that perturbation theory converges faster for stronger transitions. Ref.~\cite{Gould:2021dzl} found good agreement between perturbative and lattice estimates already at one-loop when comparing to the renormalisation group-improved perturbative results. 
The full bubble nucleation rate calculation on the lattice was carried out in
Ref.~\cite{Gould:2024chm}, finding a $9\%$ discrepancy between lattice and
perturbative estimates of its logarithm.
This is a larger disagreement than would be expected based on measurements of other important observables, such as the field condensate, for the same model in Ref.~\cite{Gould:2021dzl}. Motivated by this, we extend our study of bubble nucleation rates in Ref.~\cite{Gould:2024chm} to additional benchmark points.
We present evidence
for the convergence of the tree-level and one-loop results. In addition, we study the accuracy of perturbative measurements of the cosmological observables describing the phase transition, such as the phase transition strength and inverse duration, at the 
temperature when the phase transition completes.

This paper is organised as follows: in Section~\ref{sec:model} we present our model and show how the dimensionally-reduced 3D theory relates to our choice of embedding into 4D physics; Section~\ref{sec:perturbative} describes perturbative approaches to calculating the nucleation rate; and in Section~\ref{sec:lattice} we summarise how the nucleation rate is computed nonperturbatively on the lattice. In Section~\ref{sec:lattice_thermo} we introduce the calculation of the free energy and subsequent thermodynamical observables based on our lattice simulations.
Our results can be found in Section~\ref{sec:results}, and finally we conclude with a discussion in Section~\ref{sec:discussion}.

\section{The model}
\label{sec:model}
We consider the following Lagrangian for a scalar field $\varphi$,
\begin{align}
  \label{eq:lagrangian}
  \mathscr{L} &= -\frac{1}{2}\partial_{\mu}\varphi\partial^{\mu}\varphi-V(\varphi) - J_1 \varphi - J_2 \varphi^2, \\
     V(\varphi) &= \sigma \varphi +\frac{1}{2}m^2\varphi^2+\frac{1}{3!}g\varphi^3+\frac{1}{4!}\lambda\varphi^4,
     \label{eq:potential_4d}
\end{align}
where $\sigma$, $m^2$, $g$ and $\lambda$ are the scalar model parameters, $J_1$ and $J_2$ the interaction terms, and we have used the mostly plus metric signature.
We choose to couple our scalar field to a single Dirac fermion $\psi$, with Lagrangian
\begin{equation}
\mathscr{L}_\text{Dirac} =\bar{\psi}(i\slashed{\partial} - m_\psi)\psi \,,
\end{equation}
and the standard Yukawa interaction term,
\begin{equation}
   J_1  = y \bar{\psi}\psi \,, \qquad J_2 = 0 \,.
\end{equation}
It would be straightforward to extend our model to other interaction terms. 
For instance, previously in Ref.~\cite{Gould:2024chm} the theory was connected to the real scalar extended Standard Model, by choosing $J_1=\kappa_1 H^\dagger H$, $J_2=\tfrac{1}{2}\kappa_2 H^\dagger H$, where $H$ is the Higgs field.

Direct real-time simulations of this quantum field theory are essentially impossible, due to the real-time sign problem. However, phase transitions in this model generically take place at high temperatures $\pi T\gg m$,
\footnote{More precisely, the relevant hierarchy is $\pi T\gg m_3$, with $m_3$ defined in Eq.~\eqref{eq:msq_3}, and evaluated around
the metastable minimum. This holds for all the parameter points we study, for which
$(m_3/(\pi T))_\text{BM1}=0.043$, $(m_3/(\pi T))_\text{BM2}=0.038$ and  $(m_3/(\pi
T))_\text{BM3}=0.018$.}
in which case quantum fluctuations can be integrated out to arrive at an effective classical theory of Langevin dynamics for the long-wavelength modes of $\varphi$~\cite{Aarts:1996qi, Aarts:1997kp, Bodeker:1996wb, Greiner:1996dx},
\begin{align}
  \partial_t\phi(t,\mathbf{x}) &= 
  \frac{\delta H[\phi, \pi]}{\delta \pi(t, \mathbf{x})}
  \,,
  \label{eq:langevin_phi} \\
  \partial_t\pi(t, \mathbf{x}) &= 
  -\frac{\delta H[\phi, \pi]}{\delta \phi(t, \mathbf{x})}
  -\gamma\pi(t, \mathbf{x})+\xi(t, \mathbf{x}) \,,
  \label{eq:langevin_pi}
\end{align}
where $\phi$ describes the long-wavelength modes of $\varphi$, and $\pi$ is the conjugate momentum to $\phi$. The effective Hamiltonian is
\begin{align}
  H[\phi, \pi] &= \int \mathrm{d}^3 x\ \left(\frac{1}{2}\pi^2 + S_3[\phi]  \right)\,, \label{eq:hamiltonian_3d} \\
  S_3[\phi] &= \int \mathrm{d}^3 x\ \left(\frac{1}{2}\partial_i \phi \partial_i \phi+ V_3(\phi) \right) \,, \label{eq:action_3d}\\
  V_3(\phi)&= \Lambda_3 + \sigma_3\phi + \frac{1}{2}m_3^2\phi^2 +\frac{1}{3!}g_3\phi^3+\frac{1}{4!}\lambda_3\phi^4
  \,. \label{eq:potential_3d}
\end{align}
Note that the Hamiltonian is dimensionless, defined to include a factor $\frac{1}{T}$ which has been absorbed by the fields, following e.g.\ Ref.~\cite{Kajantie:1995dw}. The evolution equations also contain damping and noise for the momentum field, controlled by the damping parameter $\gamma$ and with Gaussian random field $\xi$, which has local white-noise correlations,
\begin{equation}
  \langle \xi(t, \mathbf{x}) \xi(t', \mathbf{x}') \rangle = 2\gamma \delta(t-t')\delta^{(3)}(\mathbf{x}-\mathbf{x}') \,.
  \label{eq:noise}
\end{equation}
The coefficient $2\gamma$ is fixed by the fluctuation--dissipation relation.
This effective classical theory is stochastic and nonlinear but has no sign problem, so is ideally suited for computer simulations.

The parameters of the effective classical theory, $\gamma$, $\Lambda_3$,
$\sigma_3$, $m_3^2$, $g_3$ and $\lambda_3$, are functions of the parameters of
the underlying quantum field theory, appearing in Eq.~\eqref{eq:lagrangian}.
They are so-called Wilson coefficients, or effective parameters, and can be
derived by matching observables between the full theory and the effective
theory. The parameters of the scalar effective action, Eq.~\eqref{eq:action_3d},
can be derived by matching static correlation functions, and their derivation
comes under the banner of \textit{high-temperature dimensional
reduction}~\cite{Kajantie:1995dw}. The additional parameter $\gamma$ requires
matching time-dependent correlation functions, and its derivation can be carried
out within \textit{hard-thermal loop effective theory}~\cite{Braaten:1991gm,
Blaizot:2001nr, Caron-Huot:2007cma}; see also Refs.~\cite{Aarts:1996qi,
Aarts:1997kp, Bodeker:1996wb, Greiner:1996dx}.

For our specific Yukawa model, the derivation of the static matching relations
was carried out at to next-to-leading order in Ref.~\cite{Gould:2023jbz}, and an
error corrected in Ref.~\cite{Chala:2025oul}. These derivations assume that all
three couplings in the original theory are equally perturbative, i.e.\
$\lambda\sim g^2/m^2 \sim y^2$, which we follow. The parameter $\gamma$ is zero
at leading order, as argued in Refs.~\cite{Andersen:1997hq, Braaten:1991gm}.
Note however that $\gamma$ has not been matched beyond leading order as far as
we are aware. At higher orders additional operators may appear in the
hard-thermal loop effective theory. Thus, for simplicity, we limit ourselves to
using the following leading order matching relations,
\begin{align} 
  \label{eq:Lambda_3}
  \Lambda_3(T) &= - \frac{\pi^2}{20} T^3 + 
  \left[\frac{m^2}{24} + \frac{m_f^2}{12} + \frac{\lambda T^2}{1152} + \frac{5 y^2 T^2}{576} \right]T
  \,,\\
  \sigma_3 (T) &= 
  \frac{1}{24}(g+4ym_{\psi})T^{3/2} \label{eq:sigma_3} \,,\\
  m_3^2(T) &= m^2+\frac{1}{24}(\lambda+4y^2)T^2 \label{eq:msq_3}\,, \\
  g_3 (T) &= \sqrt{T}g \label{eq:g_3} \,,\\
  \lambda_3 (T) &= T\lambda \label{eq:lambda_3} \,,\\
  \gamma(T) & = 0\,,
\end{align}
where we have worked in the basis with $\sigma=0$.
These relations are sufficient to calculate e.g.\ the free-energy to $O(y^3
T^4)$ accuracy, with the leading corrections appearing at $O(y^4 T^4)$. Note
also that the contributions of ultraviolet and infrared modes factorise in
physical observables (see e.g.\ Ref.~\cite{Gould:2021dzl}), and our primary
interest is the latter. We use the same matching relations for both our
perturbative and lattice computations. Any discrepancies should therefore
arise purely within the classical effective field theory (EFT).

The Langevin equations that we simulate have ultraviolet divergences, and
hence, after regularisation, the effective parameters depend on the
renormalisation scale $\mu_3$~\cite{Gould:2021dzl},
\begin{align} 
  \label{eq:Lambda3_running}
  \frac{\mathrm{d}\Lambda_3}{\mathrm{d}\log \mu_3} =& \frac{g_3^2}{12(4\pi)^2} \,,\\
  \label{eq:sigma3_running}
  \frac{\mathrm{d}\sigma_3}{\mathrm{d}\log \mu_3} =& \frac{g_3 \lambda_3}{6(4\pi)^2} \,,\\
  \label{eq:m3sq_running}
  \frac{\mathrm{d}m_3^2}{\mathrm{d}\log \mu_3} =& \frac{\lambda_3^2}{6(4\pi)^2} \,.
\end{align}
The effective couplings $g_3$ and $\lambda_3$ are
renormalisation scale invariant, and $\gamma$ is at least not renormalised
away from zero~\cite{Aarts:1996qi, Aarts:1997kp}.
We use Eqs.~\eqref{eq:sigma3_running} and \eqref{eq:m3sq_running} only to estimate
missing higher-order terms in perturbative computations.
Note that this renormalisation scale $\mu_3$ arises purely within the classical EFT,
and is unrelated to the renormalisation scale in the Yukawa model itself.

The equilibrium probability distribution is a stationary state and attractor
of the Langevin equation, in which the probability of a given $\phi$ and $\pi$ configuration
is proportional to the Boltzmann factor $\exp(-H[\phi, \pi])$.
For time-independent observables constructed purely from
$\phi$, the Gaussian momentum field $\pi$ can be integrated out. The resulting
equilibrium probability distribution of $\phi$ is then proportional to
$\exp(-S_3[\phi])$.

The probability of some time-independent operator $\mathcal{O}(\phi)$ taking the value
$\mathcal{O}$ in the equilibrium distribution is then
\begin{equation}
  \label{eq:constrained_probability}
  P(\mathcal{O}) = \frac{\int \mathcal{D}\phi \, \delta(\mathcal{O}(\phi)-\mathcal{O}) \, e^{-S_3[\phi]}}{\int \mathcal{D}\phi \, e^{-S_3[\phi]}}  \,.
\end{equation}
From this we can define the constrained free energy as
\begin{equation}
  \label{eq:constrained_free_energy}
  F(\mathcal{O}) = -T\log P(\mathcal{O}) \,.
\end{equation}
For homogeneous observables, the constrained free energy will be proportional to
the spatial volume $\mathcal{V}$, so that the constrained free energy density $f=F/\mathcal{V}$ is a more useful quantity.

\subsection{Selecting the benchmark points}
\label{sec:bm_selection}

The strength of a first-order phase transition is tied to the jump in the
linear condensate between phases,
  \begin{equation}
    \Delta\langle\overline{\phi}\rangle = \frac{1}{2}\int_{\overline{\phi}<\overline{\phi}_c} \mathrm{d}\overline{\phi} \ \overline{\phi}P(\overline{\phi})-\frac{1}{2}\int_{\overline{\phi}>\overline{\phi}_c} \mathrm{d}\overline{\phi} \ \overline{\phi}P(\overline{\phi}),
    \label{eq:linear_condensate}
  \end{equation}
where the overline on $\overline{\phi}$ signifies the volume average of $\phi$,
angle brackets denote ensemble averages and $P(\overline{\phi})$ is the
constrained probability density~\eqref{eq:constrained_probability}.

We have used $\overline{\phi}_c$ to signify the minimum of the probability between
the phases. As shown in Eqs.~(4.4) and (4.15) of Ref.~\cite{Gould:2021dzl},
the perturbative expansion parameter is inversely proportional to
$\Delta\langle\overline{\phi}\rangle$, so that perturbation theory converges better
for stronger transitions. This is corroborated numerically in Figure~7 of
Ref.~\cite{Gould:2021dzl}, which shows better agreement between perturbation
theory and the lattice for stronger transitions.
In order to make reliable estimates, it is evident that one must consider higher
loop orders as the expansion parameter grows, until at some point the theory
is nonperturbative and all loops are
required.

In Ref.~\cite{Gould:2024chm}, we had chosen a point where we expected to find
good agreement between perturbation theory and the lattice, since in
Ref.~\cite{Gould:2021dzl} the two methods were found to agree on the value of
the linear condensate jump to within $0.2\%$ already at the one-loop level.
However, for the nucleation rate $\Gamma$ 
we found that there is a discrepancy of 9\% in $|\log \Gamma|$
compared to the one-loop result~\cite{Gould:2024chm}.
To further investigate this behaviour, we now expand our analysis to two more
points -- one where the agreement should be better (BM1), and another where it is
expected to be worse (BM3). Our previous benchmark point is labelled BM2.
The parameters are chosen so that, at the critical temperature, the jump in
the linear condensate $\Delta \langle \overline{\phi}\rangle$ varies by approximately
a factor of two between neighbouring benchmark points.
See Section~\ref{sec:results} for the lattice measurements of the linear
condensate at each benchmark point.

We have chosen to study an embedding in the Yukawa model, and the parametrisation of the full 4d model can be found in Table~\ref{tab:4d_params}. Note that in Refs.~\cite{Gould:2021dzl, Gould:2024chm} the 
same 3d theory was instead studied in an xSM embedding. In general, the parameters
have been chosen such that the resulting 3d EFT
model follows a path (as a function of temperature) in the parameter space where
it goes through a first order phase transition, see Table~\ref{tab:bench_params}
for the 3d parameters at the simulated temperature.

\begin{table}[tb]
  \begin{center}
\standardExtraRowHeight    
    \setlength{\tabcolsep}{4pt}
    \begin{ruledtabular}
    \begin{tabular}{*4l} 
       & BM1 & BM2 & BM3 \\
      \midrule
      $\sigma$ & $0$ & $0$ & $0$\\
      $m^2$&$1$& $1$& $1$\\
      $g$ & $0.739387$ & $1.051824$& $ 1.008640$\\
      $\lambda$  & $0.204545$& $ 0.435049$& $ 0.423982$ \\
      $y$ & $ 0.335944$ & $0.064074$& $0.104881$ \\
      $m_{\psi}$& $1.996917$& $3.986800$ & $3.276260$ \\
    \end{tabular}
  \end{ruledtabular}
    \caption{The chosen 4d benchmark parameters for the Yukawa model, given in
    the $\sigma=0$ basis.}
    \label{tab:4d_params}
  \end{center}
\end{table}

\begin{table}[tb]
  \begin{center}
    \standardExtraRowHeight
    \setlength{\tabcolsep}{4pt}
    \begin{ruledtabular}
    \begin{tabular}{*4l} 
      & BM1 & BM2 & BM3 \\ \midrule
      $\tilde{\sigma}_3$ & $-0.297086$ & $-0.016687$ & $-0.00119105$ \\
      $\tilde{m}_3^2$ & $-0.537760$ & $-0.082770$ & $-0.01597223$ \\
      $\tilde{g}_ 3$ & $0$ & $0$ & $0$ \\
      $\tilde{\lambda}_3$ & $1$ & $1$ & $1$\\
      $T_\text{sim}\; (\mathrm{TeV})$ & $2.59808$ & $2.80624$ & $2.98826$
    \end{tabular}
  \end{ruledtabular}
    \caption{Tabulated values of the renormalised $\overline{\mathrm{MS}}$ couplings
    for the three benchmarks. We have shifted the field and hence parameter basis (denoted
    by tildes) such that the cubic term
    disappears and the couplings are made
    dimensionless; see the discussion around
    Eqs.~\eqref{eq:sigma_tilde_3} to \eqref{eq:mu_tilde_3}. $T_\text{sim}$ denotes the
    simulation temperature and the critical temperature for all three benchmarks
    is $T_{\rm c}=3.0 \; \mathrm{TeV}$.}
    \label{tab:bench_params}
  \end{center}
\end{table}

\section{Perturbative calculations}
\label{sec:perturbative}

We aim to compare perturbative and lattice calculations of various phase
transition parameters. For this, the effective field theory approach provides a
useful factorisation of the problem. For both our perturbative and lattice
calculations, we start with the 3d EFT defined by Eq.~\eqref{eq:action_3d}. In
so doing, we take the effective parameters \eqref{eq:Lambda_3} to
\eqref{eq:lambda_3} as fixed functions of temperature. While higher loop
corrections in dimensional reduction would modify these functions, the different
contributions to the effective parameters are not independently visible from the
perspective of the EFT. 
This is
the sense in which the calculation factorises.

In the full four-dimensional theory, the 
interaction vertices have the following expansion parameters
\begin{equation} \label{eq:expansion_parameter_4d}
  \frac{g^2}{(4\pi)^2m^2} \,,\quad \frac{\lambda}{(4\pi)^2} \,,\quad \frac{y^2}{(4\pi)^2} \,.
\end{equation}
We assume these to be small and of the same order, so that theory is weakly
coupled
and the different interactions are comparable in strength.
In this case, at zero temperature the loop expansion matches the expansion in powers of couplings. For dimensional reduction the loop expansion and the coupling expansion no longer align. However, the expressions for the effective parameters are nevertheless an expansion in integer powers of $\lambda$, $y^2$ and $g^2/m^2$.

The perturbative expansion within the EFT is different to that in the full theory, and is generically more strongly coupled. The expansion parameters for the three- and four-point interactions are
\begin{equation} \label{eq:expansion_parameter_3d}
  \frac{g_3^2}{(4\pi) m_3^{3}} \,,\quad \frac{\lambda_3}{(4\pi) m_3} \,.
\end{equation}
The additional inverse powers of the mass 
arise because the canonical mass dimensions of
the couplings are different in three dimensions. The different power of $(4\pi)$
is also a reflection of the reduced dimensionality.
At high temperatures, where
the positive contribution to the effective mass in Eq.~\eqref{eq:msq_3}
dominates so that $m_3^2\sim \lambda T^2$, these are both of order
$\sqrt{\lambda}/(4\pi)$, implying that the convergence of perturbation theory
within the EFT is half as fast in log space.

For concreteness, we define the 3d perturbative expansion parameter as
\begin{equation} \label{eq:expansion_parameter_3d_definition}
  \mathfrak{a} \equiv \frac{1}{(4\pi)}  \text{max}\left(\frac{g_3^2}{(\sqrt{3}m_3)^3}, \frac{\lambda_3}{\sqrt{3} m_3}\right) \,,
\end{equation}
evaluated about the metastable phase. The additional factors of
$\sqrt{3}$ in Eq.~\eqref{eq:expansion_parameter_3d_definition} ensure that both arguments of the maximum
function agree with the expansion parameter defined in Ref.~\cite{Gould:2021dzl}
at the critical temperature.

Note that the perturbative expansion within the EFT is a classical loop
expansion. The loops arise due to integration over the distribution of initial
conditions, and subsequent noise realisations~\cite{Aarts:1996qi,
Aarts:1997kp, Bodeker:1996wb, Greiner:1996dx, Jeon:2004dh}.

In the vicinity of a phase transition, the positive and negative contributions to the effective mass in Eq.~\eqref{eq:msq_3} approximately balance, so that it is possible for $m_3^2\ll \lambda T^2$. The expansion parameters in the EFT, Eq.~\eqref{eq:expansion_parameter_3d}, can then become large, so that the EFT is strongly coupled. This certainly happens for second-order phase transitions, for which $m_3 = 0$, but can also happen for weakly first-order transitions.

For the perturbative calculations in this work, we perform a strict expansion~\cite{Fukuda:1975di, Farakos:1994xh, Gould:2023ovu} in powers of the expansion parameters~\eqref{eq:expansion_parameter_3d}. That is, we perform a leading-order analysis based on the tree-level potential~\eqref{eq:potential_3d}, and then include loop corrections within the EFT perturbatively. The leading one-loop correction to the potential is
\begin{equation} \label{eq:potential_one_loop}
  V_3^{(1)}(\phi) = -\frac{1}{12\pi}\left(m_3^2 + g_3 \phi + \frac{1}{2}\lambda_3 \phi^2\right)^{3/2} \,,
\end{equation}
where we have shifted the field such that $\sigma_3=0$. The two- and three-loop corrections can be found in Ref.~\cite{Gould:2021dzl}.

Within the strict perturbative expansion, the position of the minimum and the corresponding free energy are expanded in a formal expansion parameter $\varepsilon$,
\begin{align}
  \phi_\text{min}(T) &= \sum_{n=0}^\infty \phi_\text{min}^{(n)}(T) \varepsilon^n\,,\\
  f(T) &= \sum_{n=0}^\infty V_\text{min}^{(n)}(T) \varepsilon^n\,.
\end{align}
Once the tree-level expression $\phi_\text{min}^{(0)}$ is given, the calculation
of higher order corrections amounts to solving linear equations. At
next-to-leading order, the result for the free energy density
and potential minimum read
\begin{align}
  f(T) &= V_3^{(0)} + \varepsilon V_3^{(1)} \,, \\
  \phi_\text{min}^{(1)} &= -\left(\frac{\mathrm{d}^2V_3^{(0)}}{\mathrm{d}\phi^2}\right)^{-1} \frac{\mathrm{d}V_3^{(1)}}{\mathrm{d}\phi} \,,
\end{align}
where all expressions on the right-hand sides are evaluated at $\phi=\phi_\text{min}^{(0)}$. As a formal expansion parameter, in the end we take $\varepsilon=1$.

Our perturbative calculation of the nucleation rate follows that of our previous work~\cite{Gould:2024chm}, based on Langer's classical nucleation theory~\cite{Langer:1969bc}. The leading-order critical bubble $\phi_\text{b}$ is the solution to
\begin{align}
  \frac{\mathrm{d}^2\phi}{\mathrm{d}r^2} + \frac{2}{r}\frac{\mathrm{d}\phi}{\mathrm{d}r}-\frac{\mathrm{d}V_3(\phi)}{\mathrm{d}\phi}=0\,.
\end{align}
It is a saddle-point of the path-integral solution to the corresponding Fokker-Planck equation.
The nucleation rate per unit volume $\Gamma$ at one-loop order reads
\begin{equation}
  \Gamma^{(1)} = A_\text{dyn} 
  \times A_\text{stat}\,,
\label{eq:oneloop_rate}
\end{equation}
where the dynamical and statistical factors read
\begin{align} \label{eq:Adyn_pertubative}
  A_\text{dyn} &= \frac{1}{2\pi}\left(\sqrt{|\lambda_-| +\frac{\gamma^2}{4}}-\frac{\gamma}{2}\right) \,,\\
  A_\text{stat} &= \sqrt{\bigg|\frac{\det(S_3''[\phi_0]/2\pi)}{\det'(S_3''[\phi_\text{b}]/2\pi)}\bigg|} \left(\frac{\Delta S_3[\phi_\text{b}]}{2\pi}\right)^\frac{3}{2}e^{-\Delta S_3[\phi_\text{b}]}\,. \label{eq:Astat}
\end{align}
Here $\phi_0$ is the leading-order metastable phase minimum, $\Delta S_3$ is the
action difference with respect to the metastable phase minimum, $S_3''$ is the
second functional derivative of the action, and $\lambda_-$ is the only negative
eigenvalue of $S''[\phi_\text{b}]$. The prime on the functional determinant
indicates that zero modes are omitted. The critical bubble is solved with
CosmoTransitions~\cite{Wainwright:2011kj} and the functional determinants are
computed with BubbleDet~\cite{Ekstedt:2023sqc}. In most of our main results, we
focus on the limit $\gamma\to 0_+$, where Eq.~\eqref{eq:Adyn_pertubative}
simplifies, such that $A_\text{dyn} \approx \sqrt{|\lambda_-|}/(2\pi)$.

For the lower order approximations to $\Gamma$ some choice must be made for the
dimensionful prefactor. For the tree-level approximation $\Gamma^{(0)}$, we take
$A_\text{dyn}=T$ and the square root of the ratio of functional determinant in
Eq.~\eqref{eq:Astat} to be equal to $T^3$. We also show a local potential
approximation (LPA) to the nucleation rate, built upon a broken derivative
expansion. The result is ill-defined due to the one-loop
potential~\eqref{eq:potential_one_loop} taking complex values at the potential
barrier, and the variety of ad-hoc ways of removing the imaginary part lead to
additional theoretical uncertainty~\cite{Gould:2024chm}.

To estimate the theoretical uncertainty in the perturbative predictions, we vary the renormalisation scale by a factor of 2 either side of a mid-point value. Note that, in keeping with the factorisation of the problem, we only include running within the 3d EFT, and treat the matching relations to the full theory as fixed.

\section{Lattice simulations}
\label{sec:lattice}

Discretising the 3d effective Hamiltonian Eq.~\eqref{eq:hamiltonian_3d}, we have 
\begin{equation}
    H_\text{lat} = \sum_x \frac{a^3}{2} \pi_x^2 + S_\text{lat}
\label{eq:lattice_hamiltonian}
  \,,
\end{equation}
and for the lattice action,
  \begin{multline}
    S_\text{lat}=\sum_x a^3 \left[-\frac{1}{2}Z_\phi \phi_x(\nabla_\text{lat}^2 \phi)_x + \sigma_\text{3}\phi_x \right. \\
    \left. + \frac{1}{2}Z_\phi Z_m (m_3^2+\delta m_3^2)\phi_x^2 + \frac{1}{4!} Z_\phi^2(\lambda_3+\delta\lambda_3)\phi_x^4\right] \,,
    \label{eq:lattice_action}
  \end{multline}
where $a$ is the lattice spacing and the parameters
$\delta m^2$, $\delta \lambda_3$, $Z_{\phi}$ and $Z_m$ are lattice
renormalisation constants, and they can be found in
Ref.~\cite{Gould:2024chm}.
The lattice Hamiltonian and action require renormalisation, due to the thermal
fluctuations. Note that we have performed
a basis shift, $\phi\to -\frac{g_3}{\lambda_3}+\phi$, such that the cubic term
disappears, $g_3=0$. As a consequence,
the odd terms do not require renormalisation.

We have dropped the constant term
in the potential as Markov-Chain Monte Carlo (MC) simulations are only sensitive to action differences.
For a more accurate estimation of the Laplacian, we use next-to-nearest neighbours in the numerical finite differences,
\begin{multline}
(\nabla_\text{lat}^2 \phi)_x^{(2)} = \sum_i \frac{1}{a^2}\bigg(
-\frac{1}{12}\phi_{x+2i}
+ \frac{4}{3}\phi_{x+i} \\
- \frac{5}{2}\phi_x
+ \frac{4}{3}\phi_{x-i}
-\frac{1}{12}\phi_{x-2i} \bigg), \label{eq:laplacian_Oa4}
\end{multline}
where we sum over the three directions of the lattice $i$.

Our formulation of the non-perturbative calculation closely follows that of
Moore and Rummukainen, introduced in Refs.~\cite{Moore:2000jw,Moore:2001vf}. The
same approach was first applied to determining the electroweak sphaleron rate in
Ref.~\cite{Moore:1998swa}. The method treats the calculation of the bubble
nucleation rate as a problem of statistical field theory roughly mirroring
Langer's formulation~\cite{Langer:1969bc} with Monte Carlo methods replacing the
usual saddle-point approximation to sample the statistics, while the microscopic
physics of the barrier crossings are handled with Langevin dynamics. See
Ref.~\cite{scalnuc} for the simulation code.

\begin{figure}[tb]
  \centering
    \includegraphics[width=0.45\textwidth]{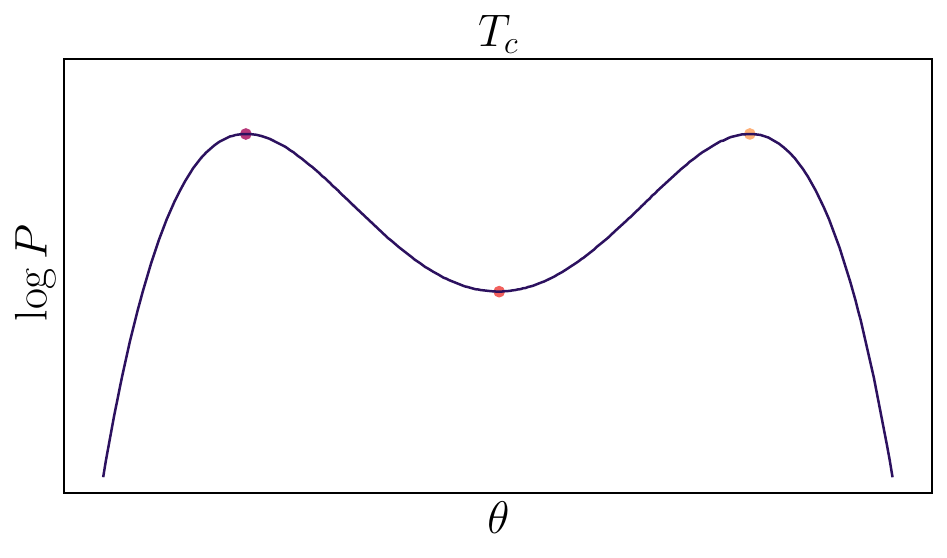}
    \hfill
    \includegraphics[width=0.45\textwidth]{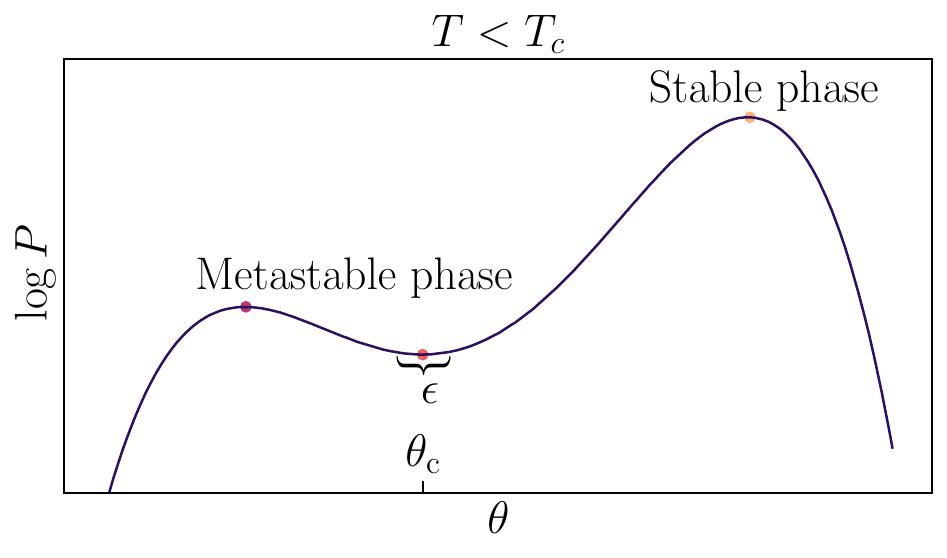}
    \caption{The probability distribution $\log P$ as a function of the order
    parameter $\op$. At the critical temperature $T_{\rm c}$ (top) the peaks of the
    metastable and stable phase are equal. Below $T_{\rm c}$ (bottom), the constrained free energy
    $F=-T\log P $ of the system now develops a new global minimum, the stable
    phase.
    Critical bubbles are configurations in the most exponentially suppressed
    region
    between the stable and metastable phase.
    In order to determine the dynamical part of the nucleation rate, we draw configurations form the small range $\epsilon$ around the critical bubble  $\crit$.}
  \label{fig:two_peak}
 \end{figure}

Consider the probability distribution $P(\op)$ of some order parameter $\op$ of the system. At the critical temperature $T_{\rm c}$, the peaks of the probability distribution are by definition equal and the two phases can coexist, see the upper sketch in Fig.~\ref{fig:two_peak}. As we move away from the critical temperature,
one of the peaks -- now the metastable phase -- becomes less favoured than the stable phase, resulting in
the situation illustrated by the lower sketch in Fig.~\ref{fig:two_peak}. Given the right volume, geometry and parametrisation of the order parameter, 
critical
bubbles lie in the region
between the metastable and stable peaks (see Section~\ref{sec:does_bubble_fit} for an explanation of the volume and geometry requirements). In other words, what we view as `critical bubbles' are a sample from the set of configurations living sufficiently near the saddlepoint between the two minima in 
free energy space. We define $\crit$ as the corresponding value of our order parameter. Our critical bubbles are configurations that are roughly
equally likely to evolve towards either the metastable or stable phase. The
real-time trajectories that we compute, starting from critical bubble
configurations, determine the dynamical part of the lattice version of the
nucleation rate.

\subsection{Simulation recipe}

As we have already seen for the one-loop estimate in Eq.~\ref{eq:oneloop_rate}, the nucleation rate can be written as a product of
statistical and dynamical
contributions. A similar factorisation holds on the lattice.\footnote{Note that while this separation is indeed present
in the perturbative calculation,
one cannot trivially associate the factors in the perturbative and lattice results
with one another.} While the
statistical and dynamical factors each depend on the
choice of the order
parameter, the full calculation is order parameter independent, due to the
dependencies cancelling out~\cite{Moore:2000jw}.
The nucleation rate on the lattice reads
\begin{equation}
  \label{eq:rate}
  \Gamma \mathcal{V} \approx \bubbleProb \frac{1}{2} \thetadot \dyn,
\end{equation}
where $\mathcal{V}$ is the volume and $\bubbleProb$ the
statistical
factor, proportional to the probability of finding critical bubbles in the
equilibrium distribution.
The real-time dynamical part
is separated into the rate of change of the order parameter $|\dot{\op}|_c$ and
the fraction of tunnelled trajectories $\mathbf{d}$, together $\langle |\dot{\op}|_c
\times \mathbf{d} \rangle$. For systems with many degrees of freedom, such as
ours, this
can be further approximately factorised (as shown above) due to the local
absolute rate of change of the order parameter
being dominated by uncorrelated short-time fluctuations, whereas
the fraction of trajectories depending
on longer time-correlations on much larger scales.

Since the calculation is  
order parameter independent, we discuss the calculation in terms of some generic $\op$. Generally speaking, the order parameter is some function of $\phi$ that can distinguish between the metastable and stable phases. Note that it does not need to be a true order parameter in the sense of the Landau theory of phase transitions, where one of the expectation values would be zero.

Given a suitable geometry and volume, and choice of order parameter, the nucleation rate
calculation can be separated into three different steps, corresponding to the three factors in Eq.~\ref{eq:rate}:

\begin{enumerate}
  \item Use multicanonical MC simulations to obtain first the weight function $W(\op)$ and then the probability distribution $P(\op)$. Draw lattice configurations from a narrow range $\epsilon$ around the critical bubble $\crit$, such that $\op \in [\crit - \frac{\epsilon}{2}, \crit + \frac{\epsilon}{2}]$.
  
\item Perform real-time evolution on field configurations acquired in the
previous step to determine the fraction of tunnelled trajectories $\dyn$
starting from the near-critical bubble configurations.

\item Determine the rate of change of the order parameter $|\dot{\op}|_c$,
needed for the (absolute) probability flux $\bubbleProb\thetadot$ of the
configurations passing through the critical bubble. In our model, which has a Gaussian
momentum distribution, this can be done analytically.
\end{enumerate}

We outline these steps in detail below.

\subsubsection*{Step 1: Probability}

To simulate Eq.~\eqref{eq:lattice_action} we use Metropolis-Hastings and overrelaxation updates combined with the multicanonical approach. 
Our code \cite{scalnuc} is based on that first developed for Ref.~\cite{Gould:2021dzl}, and full details of the algorithms used and tests performed to validate the code can be found in Appendix~D of that paper. However, for completeness we summarise the methods here.

To overcome the problems with sampling a canonical ensemble 
that exhibits a two phase structure with an exponentially suppressed mixed phase, we 
use the multicanonical algorithm~\cite{Berg:1991cf, Berg:1992qua, Laine:1998qk}.
This involves introducing an additional weight term $W(\op)$ in the exponent
of the probability distribution.
In standard Metropolis, the update to the previous configuration is small. Therefore, while sampling the full distribution $P(\op)$, shown in Fig.~\ref{fig:two_peak}, is theoretically possible, in practise this approach fails due to the exponential suppression
between the metastable and stable phases.
 The multicanonical weight $W(\op)$
 is constructed such that the distribution loses the two peak structure and both phases can be sampled -- as well as the critical bubble region between them.
With sufficient statistics, expectation values of any measured observable $\mathcal{O}$ are
unaffected by the choice of weight function,
\begin{align} 
  \langle \mathcal{O}\rangle &\propto \int \mathcal{D}\phi \  \mathcal{O}e^{-S_\text{lat}(\phi)}\\ \nonumber
  &= \int \mathcal{D}\phi \  \left(\mathcal{O}e^{-W(\theta(\phi))}\right)e^{-S_\text{lat}(\phi)+W(\theta(\phi))}.
\end{align}
The weight function is computed in discrete bins $w_i$. For simulation purposes the values in each discrete bin are turned into a piece-wise continuous function
\begin{equation}
  \widetilde{W}(\op) = w_i - (w_{i+1}-w_i)\frac{\op-\op_i}{\op_{i+1}-\op_i} \quad \op_i \leq \op < \op_{i+1}.
\end{equation}
The simulation is restricted to the desired
range of order parameter values by setting the value of the weight at
the boundaries to a large negative number $W_-$, i.e.
\begin{equation}
\label{eq:op_min_max}
  W(\theta) =
\begin{cases}
  W_- & \text{if} \quad \op \leq \op_\text{min}, \\
  \widetilde{W}(\theta) &  \text{if} \quad \op_\text{min}  < \op < \op_\text{max}, \\
  W_- & \text{if} \quad \op \geq \op_\text{max}.
\end{cases}
\end{equation}

The optimum choice of the weight function is
\begin{align} \label{eq:weight_optimum}
    W_\text{opt.}(\op) = \log \int \mathcal{D}\phi\ \delta(\theta(\phi) - \op)\ e^{-S(\phi)} ,
\end{align}
i.e.\ the logarithm of the marginal distribution of the order parameter. With
this choice, the obtained distribution of the order parameter would be flat.

In practice, one first performs an MC run in which the weight function is
updated iteratively in order to approximate Eq.~\eqref{eq:weight_optimum}, following the algorithm of Ref.~\cite{Laine:1998qk}.
This run continues until successive updates of
the weight function are smaller than the desired accuracy, at which point the
weight function is deemed to have converged.
Using the fixed, converged weight function, one then performs a second MC
run to obtain the final results, in particular
our final estimate for the probability distribution $P(\op)$.
Since the measurables will be reweighted\footnote{By reweighting we refer
both to removing the effect of the weight function, and later reweighting the
probability distribution $P(\op)$ to other parameter points depending on $T$
following Ref.~\cite{Ferrenberg:1988yz}.}, there is no
`wrong' choice of $W(\op)$. However, if the weight function is not accurate
enough it will prevent us from properly sampling both phases.

While the multicanonical approach enables
to sample the full $\op$ range, without the simulation effectively getting stuck in one of the phases, otherwise we employ 
a standard mixture of Metropolis and overrelaxation updates,
traversing all sites in a four-colour `checkerboard' pattern (the four colours
are needed due to our improved Laplacian). The local Metropolis trial update
$\delta \phi$ to $\phi$ is a uniformly distributed random number with mean zero
and range $\sigma$ tuned automatically during pre-thermalisation step
to keep the Metropolis acceptance rate between 65\% and 70\%. After each Metropolis update we perform four overrelaxation update  sweeps over the whole lattice; this completes one full step of our MC algorithm. 
By updating 
$\phi_x$ 
to a distant value in field space $\phi'_x$ with the same contribution to the lattice action $S$, overrelaxation can help to considerably reduce autocorrelation times. However, a Metropolis-style accept/reject step must still be carried out for ergodicity. 

Overrelaxation relies on the fact that the Hamiltonian has some
symmetry, such that $S(\phi)=S(\phi')$.
In our case after excluding the trivial solution $\phi = \phi'$, we are left
with a cubic equation with either one or three real solutions
$\phi'\neq \phi$. These nontrivial solutions are chosen as proposed updates with
equal probability. When carrying out multicanonical simulations the
change in weight $W(\op')-W(\op)$ must be taken into account, but even without
the multicanonical simulations an accept/reject
step is required to account for the change in measure across field space.
In Ref.~\cite{Fodor:1994ih} this form
of step is derived in two ways, from the transition matrix and also by looking
at the probability densities of finding the system in some state between $S$ and
$S+{\rm d} S$. We only summarise the latter here; see also
Refs.~\cite{Kajantie:1995kf, Gould:2021dzl}. Consider the lattice action
as a function of the field at a single site, $S(\phi)$.
The condition $S(\phi)=S(\phi')$ ensures the probability densities of the two
configurations are equal, however the probabilities of finding a field
configuration in a given small interval also depend on how fast the
probability density changes as the field varies, i.e.\ the measure. To achieve detailed
balance, we equate the probabilities of choosing a field configuration in a small interval $(\phi, \phi+{\rm
d}\phi)$ or $(\phi', \phi'+{\rm d}\phi')$, giving
\begin{equation}
  e^{-S(\phi)} {\rm d}\phi = e^{-S(\phi')} {\rm d}\phi' = e^{-S(\phi)} \left|\frac{{\rm d}\phi}{{\rm d}\phi'}\right| {\rm d}\phi' \,.
\end{equation}
This can be achieved by a Metropolis-style accept-reject step for the measure,
\begin{equation}
  \left|\frac{d\phi}{d\phi'}\right| =\left|\frac{S'(\phi')}{S'(\phi)}\right|, \qquad p(\phi')=\min\left(\left|\frac{d\phi}{d\phi'}\right|, 1\right),
\end{equation}
and the proposed state $\phi'$ is accepted with probability $p(\phi')$.

After properly sampling our parameter space with multicanonical MC, we have
arrived at a probability distribution of the order parameter, see
Fig.~\ref{fig:two_peak}. The probability of configurations at the critical
bubble is defined as

\begin{equation}
  P(|\op-\crit|<\epsilon/2) = \int_{\op-\epsilon/2}^{\op+\epsilon/2} d\op \ P(\op),
  \label{eq:prob_critical}
\end{equation}

and we normalise Eq.~\ref{eq:prob_critical} to the probability of the system being in the metastable phase $P(\op<\crit)$ arriving at
\begin{equation} \label{eq:Pc_normalised}
    \bubbleProb=\frac{P(|\op-\crit|<\epsilon/2)}{\epsilon P(\op<\crit)}.
\end{equation}
This quantity has units of inverse order parameter, such that when
multiplied by $\langle |\dot{\op}| \rangle$ the result is a flux, with units of
inverse time.

The small interval $\epsilon$ around the critical bubble is where we draw our near-separatrix (note this is sometimes also called the transition surface) field configurations.
This step determines the initial conditions for the real-time evolution;
near-separatrix field configurations are saved from the MC simulations, and
then evolved as discussed in the Section~\ref{sec:dynamic}.

Note that there is no guarantee that configurations sampled around the minimum of the order parameter distribution truly correspond to critical bubbles. However by ensuring that the shape of the bottom of the distribution resembles that expected of a thin-wall spherical bubble (see Fig.~\ref{fig:vol_fraction}, right) we seek to ensure that any other fluctuations in the bulk are highly suppressed. We discuss this in greater detail in Section~\ref{sec:finite_vol}.

\subsubsection*{Step 2: Dynamical prefactor} 
\label{sec:dynamic}

To get the full rate
we must consider the dynamics of the barrier crossing. The real-time evolution must preserve the canonical ensemble, which both Hamiltonian and Langevin equations fulfil. We evolve
critical bubble lattice configurations
sampled in 
Step~1, following Eqs.~\ref{eq:langevin_phi} and \ref{eq:langevin_pi}.  

Our choice of algorithm for real-time evolution is a symplectic fourth-order accurate Forest-Ruth~\cite{Forest:1989ez}, combined with momentum refresh (other names include `partial momentum refreshment' and `partial momentum Monte Carlo')~\cite{Horowitz:1991rr,Moore:2001vf, Neal:2011mrf}.
Let us write the standard leapfrog update such that all the fields are evolved
onto the same timestep (known as `kick-drift-kick'):
\begin{align}
  \pi_{t+\frac{1}{2},x} &=\pi_{t,x} - \frac{1}{a^3}\frac{\partial S_\text{lat}}{\partial \phi_{t,x}}\frac{\Delta t}{2} ,\\
  \phi_{t+1,x} &= \phi_{t,x} + \pi_{t+\frac{1}{2},x}\Delta t ,\\
  \pi_{t+1,x} &=\pi_{t+\frac{1}{2},x} - \frac{1}{a^3}\frac{\partial S_\text{lat}}{\partial \phi_{t+1,x}}\frac{\Delta t}{2} ,
\end{align}
where $\Delta t$ is the time-step, $S_\text{lat}$ was introduced in Eq.~\ref{eq:lattice_action} and its derivative is 
  \begin{multline}
    \frac{\partial S_\text{lat}}{\partial \phi_{t,x}} =  \sigma_3 + Z_\phi Z_m (m_3^2+\delta m_3^2)\phi_x \\
    +\frac{1}{6}Z_\phi^2(\lambda_\text{3}+\delta\lambda_3)\phi_x^3 - Z_\phi(\nabla^2\phi)_{x}.
  \end{multline}  
The Forest-Ruth algorithm 
then involves three consecutive update steps, with $\Delta t_1$, $\Delta t_2$ and $\Delta t_3$
\begin{align}
  \Delta t_1 &= (2-2^{1/3})^{-1} \Delta t , \\
  \Delta t_2 &= -2^{1/3}(2-2^{1/3})^{-1} \Delta t, \\
  \Delta t_3 &= \Delta t_1 . 
\end{align}

This handles the deterministic part of the real-time update scheme, and due to
the symplecticity of the algorithm, at $\gamma=0$ the algorithm conserves energy
over long times, with errors of order $O(\Delta t /a)^5$ and the algorithm is reversible to
numerical precision. 
We have chosen this algorithm to mitigate errors due to the finite time step that would divert us from the correct ensemble behaviour.

\begin{figure}[tb]
  \centering
  \includegraphics[width=0.4\textwidth]{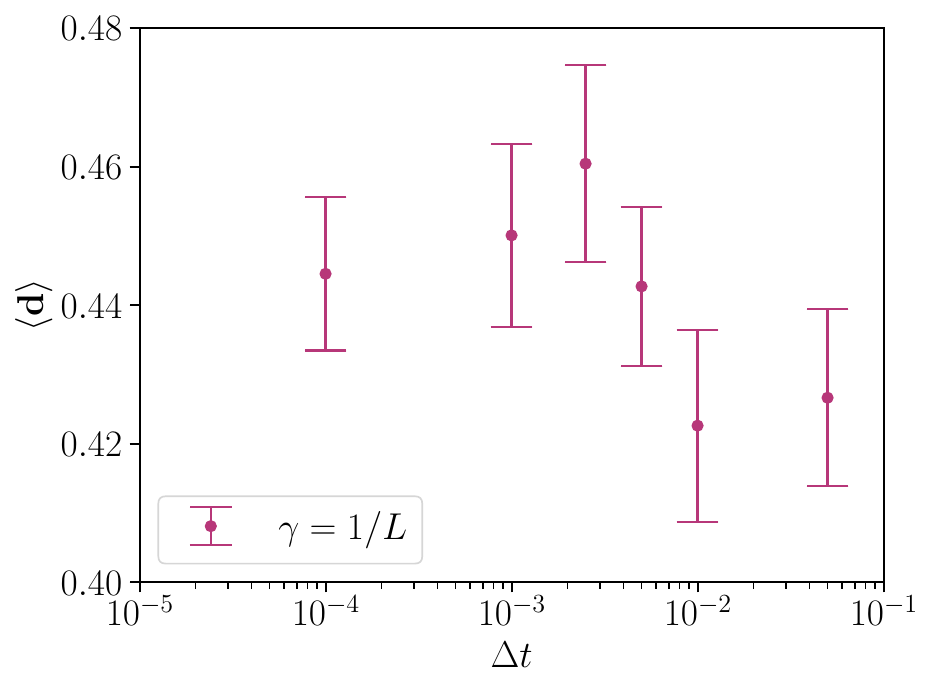}
  \caption{The fraction of tunnelled trajectories $\dyn$ (see Eq.~\eqref{eq:d}) for BM1 while varying the size of the time step $\Delta t$. The lattice size is set to $L\lambda_3=24$ with $a\lambda_3=0.5$. The damping is kept constant at $\gamma=1/L$.}
  \label{fig:timestep}
\end{figure}

 Therefore, our real-time algorithm is a mix of deterministic Hamiltonian
 evolution with an additional update on the momentum field $\pi$ to
 incorporate the damping and noise, called the
 partial momentum refresh. After each full Forest-Ruth step, we update the
 momentum field from $\pi_{t-0,x}$ to $\pi_{t+0,x}$ such that,
\begin{align}
  \pi_{t+0,x} &= \sqrt{1-\vartheta^2}\pi_{t-0,x} + \vartheta \xi_{t,x} ,\\
  \vartheta^2 &= 1-\exp(-2\gamma\Delta t) ,
\end{align}
where $\gamma$ is the damping, and $\xi$ Gaussian random noise behaving according to Eq.~\ref{eq:noise}. If we were using a standard Leapfrog algorithm with momentum refresh, for small $\Delta t$ this would be exactly equivalent to `stochastic leapfrog'.
We take $\gamma = 1/L$, where $L$ is the physical length of the lattice box, such that at the infinite volume limit $\gamma \to 0_+$. We conclude that based on Fig.~\ref{fig:timestep}, the variation in $\dyn$ is negligible at small $\Delta t$.

\begin{figure}[tb]
  \centering
    \includegraphics[width=0.49\textwidth]{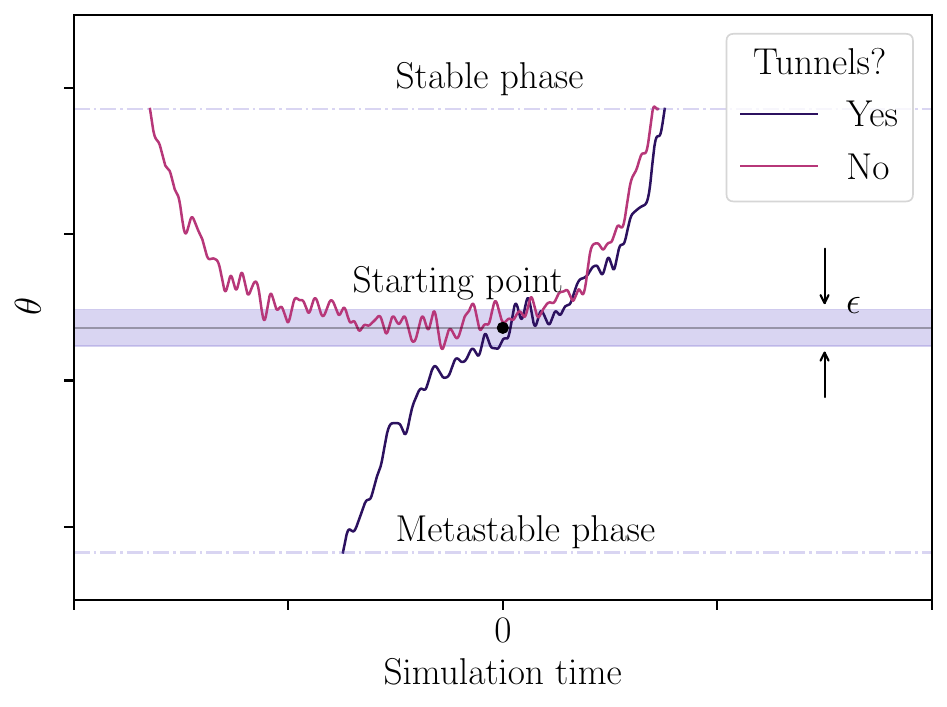}
    \caption{Example plot of the order parameter $\op$ as a function of the simulation update steps. The dashed lines are our predefined cut-offs for the metastable and stable phase, where the configuration is considered exponentially unlikely to return back. The shaded area $\epsilon$ is the region from which we sample critical bubble configurations. 
    The figure has two trajectories, one starting from the metastable phase and
    ending in the stable phase (tunnelling) and one that starts and returns from
    the same phase (non-tunnelling). Both field configurations fluctuate around
    the critical bubble.
    } 
  \label{fig:trajectories}
  \end{figure}

For the weighted fraction of tunnelled configurations $\dyn$, we start by determining which trajectories tunnel. The initial conditions for field $\phi_{t,x}$ are the 
critical bubble configurations from the previous step, and the momentum field
$\pi_{t,x}$ is drawn from its Gaussian thermal distribution
(see Eq.~\eqref{eq:lattice_hamiltonian}).
We first evolve the configuration forwards in time until the trajectory crosses
a point where it is deemed to be exponentially unlikely to return.
To achieve a full real-time trajectory, we
then return to the original initial conditions with a reversed momentum, such
that
$\pi_{t,x}\to-\pi_{t,x}$, in order to evolve the configuration backwards in time. Gluing the backwards and forwards evolution together, we have one full trajectory for a given 
critical bubble configuration, see Fig.~\ref{fig:trajectories}.

The fraction of tunnelled trajectories is then defined as the ensemble
average of
\begin{equation} \label{eq:d}
  \mathbf{d} =
\frac{\delta_{\mathrm{tunnel}}}{N_{\mathrm{crossings}}},
\end{equation}
where $N_\mathrm{crossings}$ is how many times the trajectory in question
fluctuates around the critical bubble $\crit$,
and $\delta_{\mathrm{tunnel}}$ is an indicator function for a trajectory
that tunnels.

Note that $N_{\mathrm{crossings}}$ is sensitive to the sampling rate. If we have a trajectory that has tunnelled, we have $\delta_{\mathrm{tunnel}}=1$ and otherwise $0$. This is true for both metastable$\to$stable and stable$\to$metastable trajectory paths, and therefore we 
add a factor of $\frac{1}{2}$ in Eq.~\ref{eq:rate}, to only account
for transitions that happen from the metastable to the stable phase. 
In principle, 
a true `critical bubble' configuration would be
equally likely to evolve to either of the phases, so that the trajectories
we observe either go
from one phase to the other or 
remain in the same phase. This
is also why the probability flux $\bubbleProb \thetadot$ of the critical
bubble configurations sets an upper limit on the bubble nucleation rate.

\subsubsection*{Step 3: Rate of change of the order parameter} 

  The probability flux describes how quickly configurations pass through
  the critical bubble. In order to estimate it, we need to evaluate the volume average
  change of the order parameter over a time-interval $\Delta t$ for the
  configurations at the critical bubble. It could be evaluated either on the lattice
  or analytically, and for simplicity we use the analytical evaluation which
 is possible due to the Gaussianity of the momentum field~\cite{Moore:2001vf}. 
  The (absolute) rate of change of the order parameter $\thetadot$,
  which enters the probability flux, is order parameter dependent. For our quadratic order parameter in
  Eq.~\ref{eq:op_quad}, evaluated at the critical bubble, we have
  
\begin{equation}
  \thetadot = \left< \left| \frac{\Delta \op}{\Delta t} \right|_{\crit} \right>
   =
   \sqrt{\frac{8}{\pi \mathcal{V}}(\crit+A^2)}
   ,
  \end{equation}
  where $\mathcal{V}$ is the physical volume and $A$ is a constant.
For the sake of completeness, our linear order parameter introduced in
Eq.~\ref{eq:op_lin} has the corresponding flux of $\sqrt{2/(\pi \mathcal{V})}$.

Combining the 
critical bubble probability, $\bubbleProb$
the weighted fraction of tunnelled trajectories $\dyn$ and how quickly the
barrier crossing happens $\thetadot$, we  
arrive at Eq.~\ref{eq:rate} for the full bubble nucleation rate calculated
on the lattice.

\subsection{On the choice of the order parameter}
\label{sec:finite_vol}

The choice of 
order parameter is arbitrary (with some caveats);
the order parameter-dependency of the total rate cancels out, due to the fraction of tunnelled trajectories $\dyn$ compensating for either smaller or larger probability flux, see Appendix A of Ref.~\cite{Moore:2000jw}.
The only true requirement is to have an observable that acquires distinct expectation values in the different phases. 
While different choices of the order parameter lead to the same result, from a simulation point of view, there are choices that tend to work better. The measurable should be simple enough
to allow for the samples to be easily reweighted and the statistics of tunnelled trajectories needed for $\dyn$ should accumulate at a reasonable pace. This means that the separatrix of some order parameter must be close to the ideal parametrisation where exactly half of the trajectories lead to tunnelling.

On top of these considerations, 
finite volume effects limit the volumes that we can simulate.
We will discuss first the 
geometry of mixed phase configurations in the thin wall approximation, in finite volume.
This is followed by a discussion of how fluctuations around the bulk phases can hamper the calculation -- and why certain choices of the order parameter are better when simulating at a large volume.

\subsubsection{Fitting a bubble in the box}
\label{sec:does_bubble_fit}

\begin{figure*}[tb]
  \centering
    \includegraphics[width=0.95\textwidth]{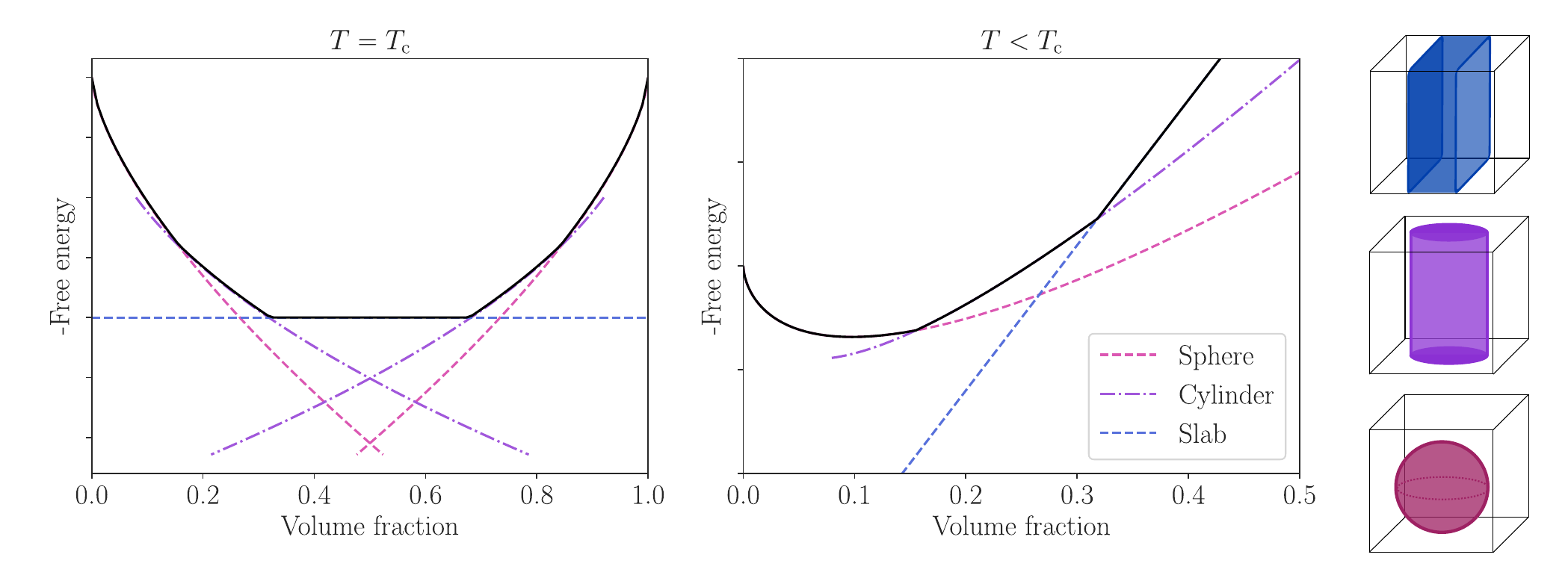}
    \caption{The free energy as function of the volume fraction $X$ estimated in the thin-wall approximation at the critical temperature (left) and below $T_{\rm c}$ (right). The dashed lines describe the different possible geometries: slab, cylinder and sphere, plotted over the ranges for which they are at least metastable~\cite{Moore:2000jw}. The solid line describes the stable solution that minimises the free energy, thus being the
    interface geometry of choice.} 
  \label{fig:vol_fraction}
 \end{figure*}

The lattice geometry has to allow for a critical bubble to form.
In this paper we simulate the system in a finite box of size $L^3$ with periodic boundary conditions, 
meaning we are sensitive to finite volume effects. The critical bubble is
defined as the mixed phase configuration that minimises the constrained free
energy $F=-T\log P$. However, depending on the lattice size, it may be more
geometrically favourable for the critical configuration (akin to the
critical bubble) to be cylindrical rather than spherical.
Broadly speaking, the possible shapes the critical configuration can take are: a bubble, a cylinder, a slab and intermediate shapes in between. 

This can be easily demonstrated using the thin-wall approximation -- which we
use as a starting point to gauge how large lattice sizes are needed for a given
benchmark point. At the critical temperature $T_{\rm c}$, the free energy densities of
the two phases are equal, see Fig.~\ref{fig:two_peak}, and the mixed phase
configurations 
acquire an additional contribution from the surface
tension $\Sigma$ between phase interfaces and we neglect the `curvature'
term~\cite{Mardor:1991dt,Kajantie:1993ya}.
Given the lattice size $L^3$ and the volume fraction $X$ that denotes the volume
occupied by the minority phase, it is straightforward to calculate the
configuration geometry with the lowest free-energy for a given value of $X$.

To solve for the value of $X$ at the bubble $\leftrightarrow$ cylinder
boundary, we equate
the surface areas of the configurations as a function of volume
\begin{equation}
  A_\text{bubble}(V)= (36\pi V^2)^{1/3}=(4\pi L V)^{1/2}=A_\text{cylinder}(V),
\end{equation}
finding that the solutions co-exist at $V =\frac{4\pi}{81} L^3$. Therefore, for $X < \frac{4\pi}{81}$ the configuration is a bubble in the thin-wall approximation with an area of $(36\pi X^2)^{1/3}L ^2$. One can perform a similar calculation for the boundary between the cylinder $\leftrightarrow$ slab configurations. Generally speaking, when $X$ is small we have a small bubble of the stable phase forming, but when the droplet grows in diameter close to $L$, a cylinder becomes the minimising solution. Note that due to periodic boundaries, this cylinder is continuous and does not have end caps. Further increasing $X$ results in a slab solution, see the left hand side of Fig.~\ref{fig:vol_fraction}. When $X>0.5$, the phases switch, and now we have a metastable phase bubble surrounded by the stable phase, repeating the geometries in reverse order.

Below $T_{\rm c}$, when estimating the the probability distribution, we must take into account the free energy density difference between the phases $\Delta f = f_\text{stable}- f_\text{metastable}$.
We now write the free energy for a spherical configuration of the stable phase surrounded by the metastable phase in a finite lattice as

\begin{align}
  \label{eq:bubble_free_energy}
  F_{\text{bubble}} -F_\text{metastable}
  &= \Sigma A_\text{bubble}(X)-\Delta f X L^3 \nonumber\\
  &= \Sigma (36\pi X^2)^{1/3}L^2-\Delta f X L^3.
\end{align}
On the right hand side of Fig.~\ref{fig:vol_fraction}, we present a sketch of
the free energy below $T_{\rm c}$ as a function of the volume fraction. Note
that the stability limits remain the same below $T_{\rm c}$, since for a given
volume fraction $X$, the term $\Delta f X L^3$
is independent of the geometry
and therefore cancels out.
Therefore, below $T_{\rm c}$, for a sufficiently large box the minimum of the probability distribution corresponds to bubble configurations, with those closest to the minimum being our `critical bubbles'.

\subsubsection{Metastable phase fluctuations}

\begin{figure*}[tb]
  \centering
  \includegraphics[width=0.6\textwidth]{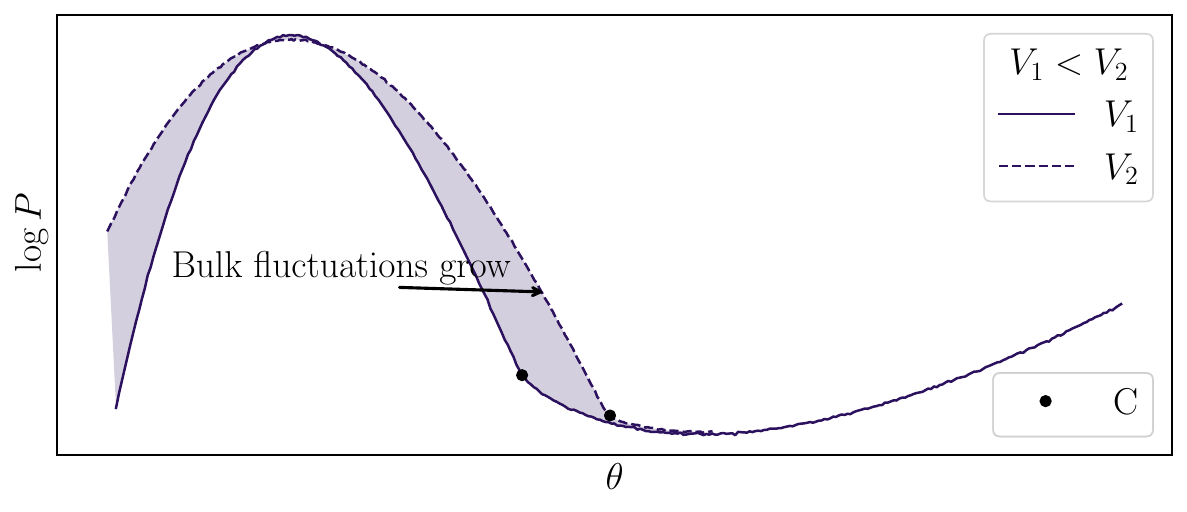}
  \caption{The effect of metastable phase bulk fluctuations have on the system. Notice how on larger volume the fluctuations about the metastable phase grow and can bury the near-critical bubble configurations. The condensation point (C) is now much closer to the separatrix.}
  \label{fig:bulk_fluctuate}
\end{figure*}

As demonstrated above, we must simulate at large enough volumes for the critical
bubble to form. However, at large volumes the bulk fluctuations about the metastable
phase
dominate for volume-averaged order parameters. The distribution of a volume
averaged order parameter has width (square root of the variance) proportional to $1/\sqrt{\mathcal{V}}$ (see for
instance Appendix~C of Ref.~\cite{Farakos:1994xh}), while the contribution of a
critical bubble to a volume-averaged order parameter is proportional to
$1/\mathcal{V}$, because it has a fixed physical volume.
Therefore,
parameter $\crit$ moves towards the metastable phase with increasing volume. This can lead to situations where the metastable
phase bulk fluctuations bury
the critical bubble phase by cutting it off either partially or completely.
In other words, delocalised bulk fluctuations become more likely to obtain the
value $\crit$ for the order parameter than a physically localised critical
bubble configuration,
see Fig.~\ref{fig:bulk_fluctuate}.

Both the bulk fluctuations and the position of $\crit$ are order
parameter-dependent.
While all volume-averaged order parameters are ultimately limited to
small enough volumes,
some choices have significantly smaller variance from bulk fluctuations.
Our initial candidate for the order parameter was simply the volume average of the field $\phi$,
\begin{equation}
  \op = \overline{\phi}. 
  \label{eq:op_lin}
\end{equation}  
However, this
choice would prevent us from simulating the large volumes needed to ensure the
correct geometry. The bulk fluctuations
cut off
the resolved bubble branch either partially or completely, causing reweighting to be unreliable and
leading to larger uncertainty in the final bubble nucleation rate. It seems that quadratic order parameters tend to perform better at battling bulk fluctuations, our results in Section~\ref{sec:results_bubble} use
\begin{equation}
  \label{eq:op_quad}
  \op = \overline{\phi^2}-2A\overline{\phi},
\end{equation}
and $A$ is a constant which we set by hand to be the peak of the histogram of
$\phi$ in metastable phase. This choice has been shown to produce better results
for the bubble nucleation rate~\cite{Gould:2024chm}.\footnote{Using the
susceptibility $\chi= \overline{\phi^2} - \overline{\phi}^2$ might improve
measurements of the critical bubble probability~\cite{Rummukainen:2026etj}, but
could prevent us from establishing whether the bubbles tunnel, since $\chi$ does
not necessarily take sufficiently distinct values in each phase.
}
In addition, the system exhibits
a condensation transition~\cite{BINDER200399}. This occurs between the
metastable phase and the critical configuration.
The effect of the condensation transition on our simulations depends on our choice of order parameter
and as the metastable phase bulk fluctuations with fixed $\theta$ become relatively more likely
with increasing volume and overlap less with critical bubble configurations, crossing the
condensation barrier becomes challenging in larger volumes.
In our multicanonical Monte Carlo simulations this will manifest as a barrier between the bulk fluctuations and the bubble configurations,
considerably slowing down the simulations. New methods, such as the expanded ensemble method~\cite{Hallfors:2025key}, have been recently proposed to overcome some of the issues.

\section{Thermodynamics and the evolution of the phase transition}
\label{sec:lattice_thermo}

\subsection{Thermodynamics on the lattice}
\subsubsection{Lattice measurements of the free energy}

To calculate 
thermodynamic quantities on the lattice, we closely follow the methods introduced in Refs.~\cite{Laine:2015kra,DOnofrio:2015gop}, which are based around lattice measurements of the interaction measure $\Theta$ (sometimes known as the trace anomaly),
\begin{equation}
  \Theta \equiv \frac{e(T) - 3p(T)}{T^4} =  T\frac{\mathrm{d}}{\mathrm{d}T}\left(\frac{p(T)}{T^4}\right),
  \label{eq:trace_anom}
\end{equation}
where $p$ is the pressure. Given lattice measurements of the interaction measure, the pressure can be reconstructed by integration. Lattice simulations can measure the interaction measure directly, but are 
unable to capture 
the overall additive constant for the pressure. This can be fixed by matching to perturbation theory at some temperature away from the transition, where the expansion parameter is small.

The free energy density for a given phase
takes the form
\begin{equation}
  f = T \left[f_3(\sigma_3, m^2_3, g_3, \lambda_3, \mu_3) + \Lambda_3\right] \,,
\end{equation}
where $\Lambda_3$ is the field independent contribution to the in the 3d
effective Lagrangian, arising purely from matching to the full 4d theory.

We can effectively remove dependence on two parameters by performing a
change of field basis, and hence a change of parameter basis (denoted by
tildes). Physical quantities like $f$ are independent of the field basis. In particular, we translate $\phi \to \phi -
g_3/\lambda_3$, which has the effect of setting to zero the coefficient of
$\phi^3$, i.e.\ $\tilde{g}_3=0$. Then we divide everything by
appropriate powers of $\lambda_3$ to set units where $\tilde{\lambda}_3=1$.
The relationship between the original and tilde basis expressions for the free
energy is then
\begin{equation}
  f = T \lambda_3^3 \left[f_3(\tilde{\sigma_3}, \tilde{m}^2_3, 0, 1, \tilde{\mu}_3)+ \tilde{\Lambda}_3\right] \,,
  \label{eq:lattice_free}
\end{equation}
where the parameters in the tilde basis are
  \begin{align}
    \tilde{\sigma}_3 &= \frac{1}{\lambda_3^{5/2}}\left(\sigma_3 - \frac{g_3 m_3^2}{\lambda_3} + \frac{g_3^3}{3\lambda_3^2} \right) \,, \label{eq:sigma_tilde_3}\\
    \tilde{m}^2_3 &= \frac{1}{\lambda_3^2}\left(m_3^2 - \frac{g_3^2}{2\lambda_3}\right) \,,\\
    \tilde{\mu}_3 &= \frac{\mu_3}{\lambda_3} \,, \label{eq:mu_tilde_3}\\
  \tilde{\Lambda}_3 &= \frac{1}{\lambda_3^3} \left(\Lambda_3
  -\frac{g_3^4}{8\lambda_3^3}
    +\frac{g_3^2 m_3^2}{2\lambda^2_3}
    -\frac{g_3\sigma_3}{\lambda_3} \right) \,.
  \end{align}
Using that $p=-f$ and inserting Eq.~\ref{eq:lattice_free} into
Eq.~\ref{eq:trace_anom}, we then express the interaction measure in terms of 
partial derivatives of the free energy
\begin{equation}
  \Theta = -\frac{\lambda_3^3}{T^3}\bigg[
    \eta_{\tilde{\Lambda}_3} +
    \eta_{\tilde{\sigma}_3}\frac{\partial f_3}{\partial \tilde{\sigma}_3}
    + \eta_{\tilde{m}^2_3}\frac{\partial f_3}{\partial \tilde{m}^2_3}
   \bigg] \,,
\end{equation}
where the $\eta$-functions are as standard~\cite{Gould:2019qek}, 
\begin{equation}
  \eta_{\kappa}\equiv T\frac{\mathrm{d}\kappa}{\mathrm{d}T}\,.
\end{equation}
From the definition of $f_3$ in terms of the partition function, the partial derivatives of $f_3$ can
then be written in terms of the linear and quadratic condensates of the field~\cite{Farakos:1994xh},
\begin{equation}
  \Theta = -\frac{\lambda_3^3}{T^3}\left[
    \eta_{\tilde{\Lambda}_3} +
    \eta_{\tilde{\sigma}_3}\left<\overline{\phi}\right>_\text{lat}
    + \eta_{\tilde{m}^2_3}\left(\frac {1}{2}\left<\overline{\phi^2}\right>_\text{lat} - \frac{\Sigma_\text{lat}}{8\pi a}\right)
   \right]
   \label{eq:theta_condensates}
\end{equation}
where we recall that the bars denote volume averages, while angle brackets
denote ensemble averages from the lattice simulation; see Eq.~\ref{eq:linear_condensate}.

The field condensates here are as directly measured on the lattice. The
linear condensate is not renormalised, while the quadratic condensate is
renormalised additively as shown inside the parentheses.
Interestingly a potential logarithmic renormalisation of the quadratic
condensate is zero in this model.
The lattice constant for the $O(a^2)$ improved lattice Laplacian is $\Sigma_\text{lat}=2.75238391130752$.

\subsubsection{Connection to pressure}
\label{sec:pressure_connection}
 Given the expression for $\Theta$, we can now compute the pressure in a
 given phase, via
\begin{equation}
  \label{eq:pressure_connection}
  \frac{p(T)}{T^4} - \frac{p(T_0)}{T_0^4} = \int_{T_0}^{T}\mathrm{d}T' \ \frac{\Theta(T')}{T'} ,
\end{equation}
up to an overall constant $p(T_0)/T_0$ at some input temperature $T_0$.
We fix this constant based on the one-loop estimate, in a regime where
perturbation theory is expected
to work well, away from the phase transition.
The constants are
\begin{align*}
\left(p_{0}/T_0^4\right)_\text{BM1} & = 0.4778 \\
\left(p_{0}/T_0^4\right)_\text{BM2} & = 0.3813 \\
\left(p_{0}/T_0^4\right)_\text{BM3} & = 0.4032,
\end{align*}
chosen in the metastable phase. Given the perturbative input for $p(T_0)/T_0$ for each benchmark,
we can now estimate the pressure in the metastable phase based on Eq.~\ref{eq:pressure_connection}.
In order to estimate the thermodynamic observables in both phases, we still need the pressure in the stable phase.
We can calculate the stable phase pressure based on the pressure difference between phases. Using the pressure $p_\mathrm{metastable}$  we have acquired, the pressure for the stable phase follows from Eq.~\ref{eq:constrained_free_energy},
\begin{equation}
  \label{eq:pressure_connection_stable}
  p_\text{stable}(T)=p_\text{metastable}(T)+\frac{T}{\mathcal{V}}\log\frac{P_\text{stable}(T)}{P_\text{metastable}(T)},
\end{equation}
evaluated at some temperature where the phases co-exist. This ensures that we
only need one perturbative input $p_0/T_0^4$ in our calculation pipeline. This
constant cancels in most observables.
The probability of the stable phase at some $T$ is given by the integral over
the probability distribution for the order parameter,
\begin{equation}
P_\text{stable} = \int_{\theta > \overline{\phi}_c}  d\theta \ P(\theta),
\end{equation}
where $\overline{\phi}_c$ denotes the minimum between the phases. Similarly, we get $P_\text{metastable}$ by integrating until $\overline{\phi}_c$.

With $p$ and $\Theta$ in hand, and the definition of enthalpy
\begin{equation}
  w=T\frac{\partial p}{\partial T}=e+p,
\end{equation}
we can compute the energy density $e$, the heat
capacity $C_\text{V}$, the speed of sound $c_\text{s}^2$, and the equation of
state parameter $e/p$, as
\begin{align}
   \frac{e}{T^4} & = \frac{1}{T^4}\left(T\frac{\mathrm{d} p}{\mathrm{d} T} - p\right) = 3\frac{p}{T^4} + \Theta,  \\
   \frac{C_\text{V}}{T^3}&=\frac{1}{T^3} \frac{\mathrm{d} e}{\mathrm{d} T} = 12\frac{p}{T^4} + 7\Theta + T\frac{\mathrm{d}\Theta}{\mathrm{d}T}, \\
   \frac{e}{p} &= 3+\frac{\Theta T^4}{p}, \\
   c_{s}^2 & = \frac{\mathrm{d}p}{\mathrm{d}T} \Big/ \frac{\mathrm{d}e}{\mathrm{d}T}=\frac{4p/T^4 + \Theta}{C_{\text{V}}}.
\end{align}

\subsection{Transition evolution}
\label{sec:transition_evolution}
In the standard picture~\cite{Caprini:2015zlo,Caprini:2019egz},
the gravitational wave (GW) signal due to a phase transition depends on the transition
strength $\alpha$, the inverse duration of the transition $\beta$, the
transition temperature $T_*$ (often taken to be the nucleation temperature, $T_\mathrm{n}$ or completion temperature\footnote{We will use the term `completion temperature' to refer to the temperature when $1/e$ of the universe remains in the metastable phase in line with much of the literature. In some references this is called the `percolation temperature', even though true percolation occurs rather earlier; see Appendix~\ref{eq:nucleation_percolation}.}, $T_\text{f}$)
and the bubble wall speed
$v_{\text{w}}$. These phase transition (PT) parameters that affect the shape of the stochastic GW power spectrum can be estimated using perturbation theory. However, as a direct consequence of the uncertainty in the details of the perturbative bubble nucleation calculation, the uncertainties in the PT parameters remain large~\cite{Gould:2021oba}. Here we compute these phase transition parameters based on
lattice data, as far as possible. Different definitions of $\alpha$ exist in the
literature, and we have chosen the pseudotrace formulation of the transition
strength $\alphaT$, see Eq.~\ref{eq:alpha}.

Unfortunately, the bubble wall speed $v_{\text{w}}$ is beyond the scope of
our study. Ref.~\cite{Mou:2020zyy} have made the first steps towards
a complete computation of the bubble wall speed on the lattice.
Current perturbative estimates of the bubble wall speed
suffer from large $O(1)$
errors~\cite{vandeVis:2025plm}, so that further lattice developments would be very welcome. However, in lieu of this,
we simply set $v_\text{w}=0.1$ in the following. This choice only has a small
effect on the completion temperature, $T_\text{f}$, as $v_\text{w}$ appears
only inside a logarithm; see Eq.~\eqref{eq:tperc} below.

From the nucleation rate, one can determine the evolution of
the phase transition. We compute the
completion temperature $T_\text{f}$, inverse
duration of the transition $\beta$, and the transition strength
$\alphaT$ based on our lattice results.
The 
completion temperature is given by solving the following equation, derived in Appendix~\ref{sec:cosmo}:
\begin{multline}
  \label{eq:tperc}
  0 \simeq 140.1 + \log(\Gamma/\lambda_3^4) + 4\log(\lambda)  + 3\log(v_\mathrm{w}) -2\log\left(g_*\right)\\
  - 4\log\left(\frac{T_\text{f}}{100\; \text{GeV}}\right) -4\log\left(\frac{\beta/H}{100}\right),
\end{multline}
which we have expressed in terms of $\Gamma/\lambda_3^4$, as this is what we
directly measure on the lattice.
We do not explicitly include the Standard Model degrees of freedom in our cosmological history,
but treat the Yukawa model as a toy model of the complete Universe. Including
the Standard Model would yield additional (large) contributions to the pressure
and other thermodynamic quantities, which we have not simulated. Given that our interest is in the comparison of perturbative and
lattice computations of the phase transition parameters, the study of
a self-consistent toy model is sufficient.
In solving Eq.~\eqref{eq:tperc} for $T_\text{f}$, we approximate $g_*\equiv 30 e/(\pi^2 T^4) \approx
4.5$ for the Yukawa model, though we separately present precise lattice results for $e/T^4$.

The inverse duration of the transition is given by
\begin{equation}
  \beta/H = -T \frac{d}{dT}\log\left(\frac{\Gamma}{\lambda_3^4}\right),
\end{equation}
where $H$ is the Hubble constant.

Our numerical results of the nucleation rate are in the units of $\lambda_3$, therefore when evaluating the
completion
temperature based on Eq.~\ref{eq:tperc} we make the following shift in units
\begin{equation}
  \log(\Gamma/T^4)=\log(\Gamma/\lambda_3^4)+\log(\lambda^4),
\end{equation}
where $\lambda_3=\lambda T$ (see Eq.~\eqref{eq:lambda_3}) and $\lambda$ does not
depend on temperature. 
Our results $\log(\Gamma/\lambda_3^4)$ can be
fit using the following function
\begin{equation}
  f(T) = \frac{A}{(T_{\rm c}-T)^2}+\frac{B}{T_{\rm c}-T}+C.
\end{equation}
When evaluating $T_\text{f}$ and $\beta$, we use the temperature derivatives of this
fit, rather than the noisy derivatives of the numerical data. This provides an
accurate representation over the range of temperatures for which we have data.

See Appendix~\ref{sec:cosmo} for further discussion of the phase transition parameters.

\section{Results}
\label{sec:results}

\subsection{Bubble nucleation rates}
\label{sec:results_bubble}

\begin{table}[tb]
  \begin{center}
\standardExtraRowHeight    
    \setlength{\tabcolsep}{4pt}
    \begin{ruledtabular}
    \begin{tabular}{*4l} 
    BM & type & $a\lambda_3$ & $L\lambda_3$\\
    \midrule
    BM1 & thermo & $0.5$ & $6,8,10,12$\\
     & bubble & $0.5$ & $12,13,14,15,16,18,20,22,24,32,36$\\
     & & $0.75$ & $36$\\
     &  & $1.0$ & $36$\\
     & & $1.5$ & $36$\\
     & & $2.25$ & $36$\\ \midrule
    BM2 & thermo & $1.5$ & $12,18,24,30,36$\\
    & bubble & $1.0$ & $42$\\ 
    & & $1.5$ & $36,39,42,51,60,72,90$\\ 
    & & $2.0$ & $42$\\ 
    & & $3.5$ & $42$\\ \midrule
    BM3 & thermo & $3.0$ & $36,48,60,72,84,64$\\
     & bubble & $2.0$ & $192$\\
     & & $3.0$ & $132,144,156,165,168,192,204$\\
     & & $3.2$ & $192$\\
     & & $4.0$ & $192$\\
     & & $4.8$ & $192$\\
     & & $6.0$ & $192$\\
    \end{tabular}
  \end{ruledtabular}
    \caption{List of the simulation volumes for each benchmark point, see Table~\ref{tab:bench_params} for the simulation parameters. For the runs that are needed to determine the bubble nucleation rate (`bubble') we use a quadratic order parameter introduced in Eq.~\ref{eq:op_quad}. We then fix the physical volume $\mathcal{V}$ and vary the lattice spacing $a\lambda_3$ to extrapolate to the continuum limit. To take the infinite volume limit, we fix $a\lambda_3$ and vary $\mathcal{V} = (L\lambda_3)^3$, where $L\lambda_3$ gives the physical side length of the lattice. The thermodynamic observable runs (`thermo') do not need to resolve the critical bubble geometry, and so are completed at smaller volumes, with Eq.~\ref{eq:op_lin} as the order parameter.}
    \label{tab:sim_vols}
  \end{center}
\end{table}

As previously stated in Section~\ref{sec:bm_selection}, in Ref.~\cite{Gould:2024chm} we studied BM2, and found that while lattice and perturbative one-loop estimates for $\Delta \langle \phi \rangle$ agreed extremely well, to $0.2\%$, there remained a much larger $9\%$ discrepancy for $|\log\Gamma|$.
Motivated by this discrepancy in the nucleation rate results, we now extend our analysis to further parameter points.
Based on the value of the expansion parameter~(\ref{eq:expansion_parameter_3d_definition}), we study one point where we expect agreement with perturbation theory to be better (BM1) and one where we expect it to be worse (BM3).
As a reminder, the continuum 3D parameters at leading-order for each benchmark point were tabulated in Table.~\ref{tab:bench_params}. We first take the continuum limit for each benchmark point, then the infinite volume limit, before performing a comparison to perturbative methods. The simulations we performed are listed in Table~\ref{tab:sim_vols}.

\begin{figure*}[tb]
  \includegraphics[width=0.3\textwidth]{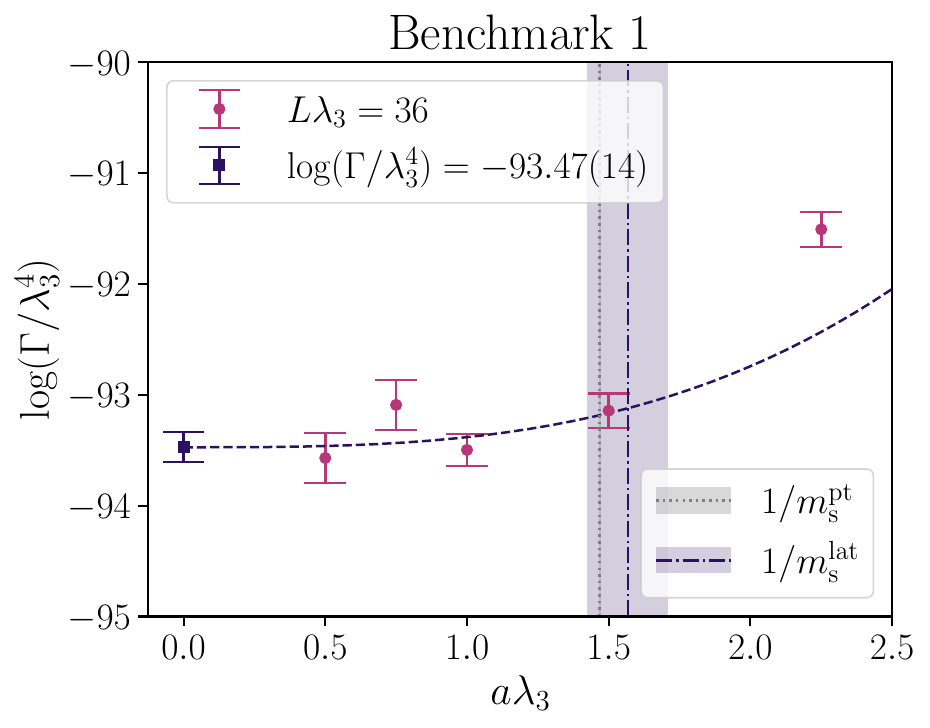}
  \hfill
  \includegraphics[width=0.3\textwidth]{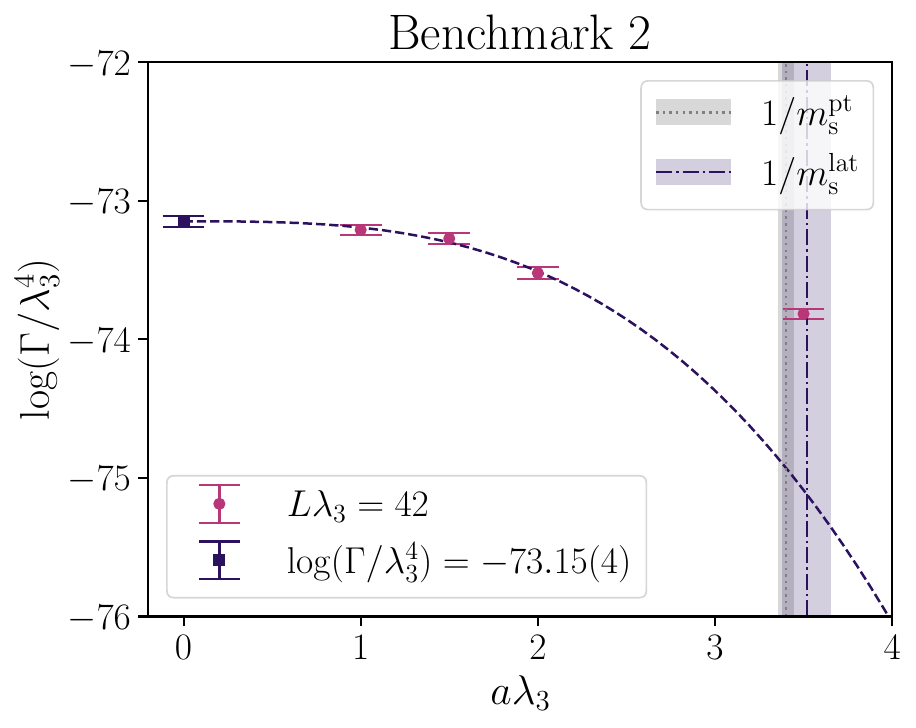} 
  \hfill
  \includegraphics[width=0.3\textwidth]{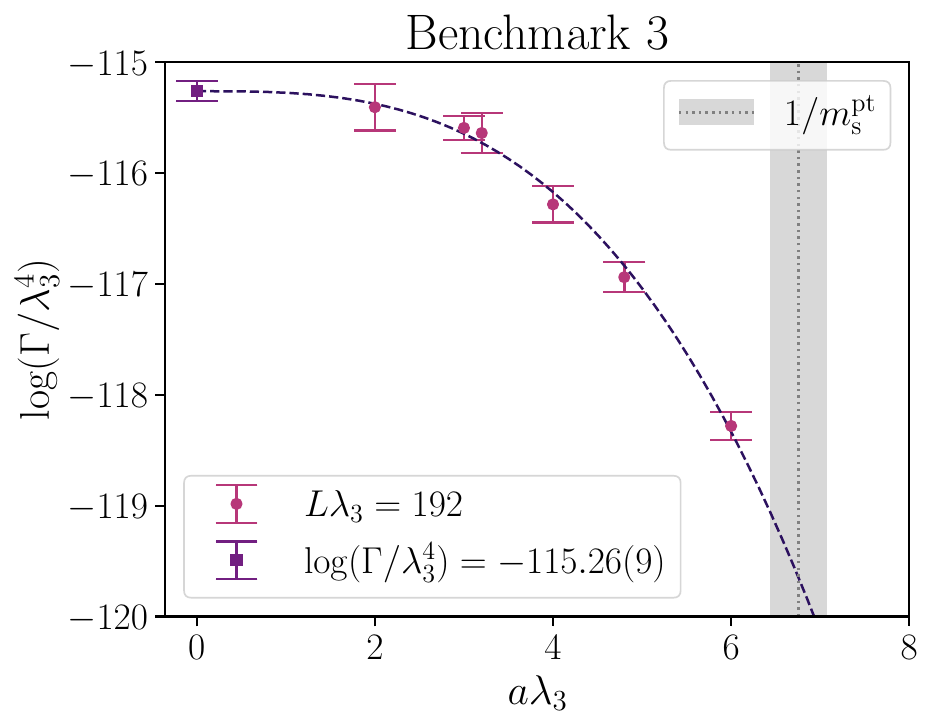}
  \hfill
  \includegraphics[width=0.3\textwidth]{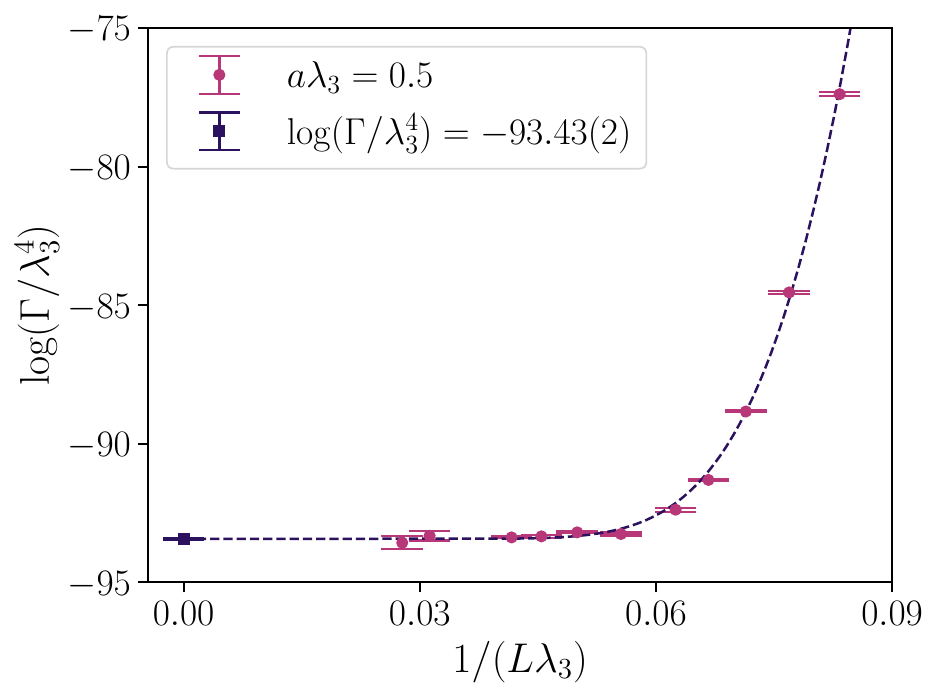}
  \hfill
  \includegraphics[width=0.3\textwidth]{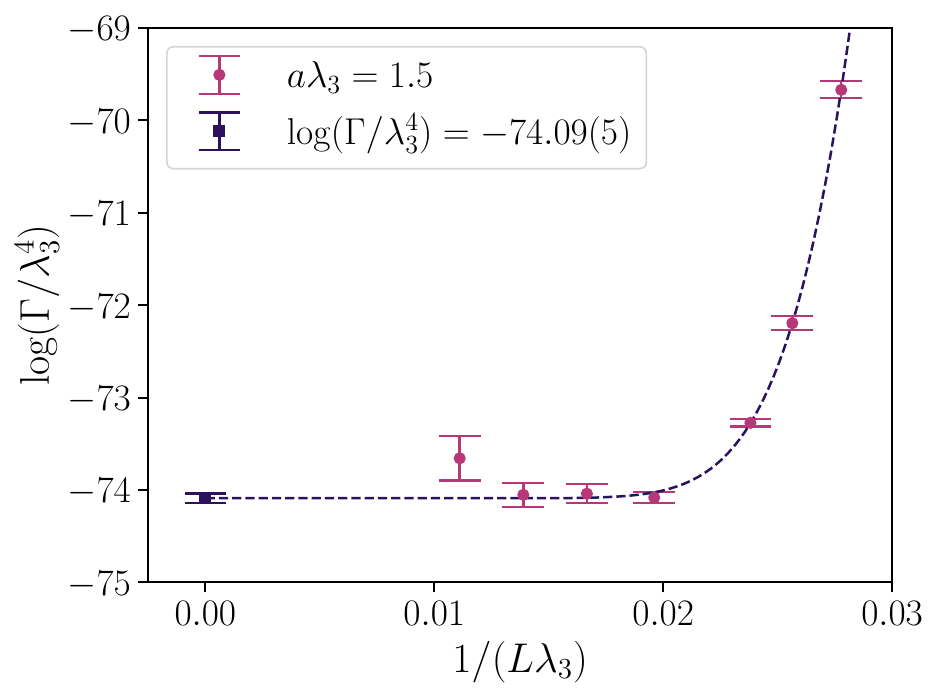}
  \hfill
  \includegraphics[width=0.3\textwidth]{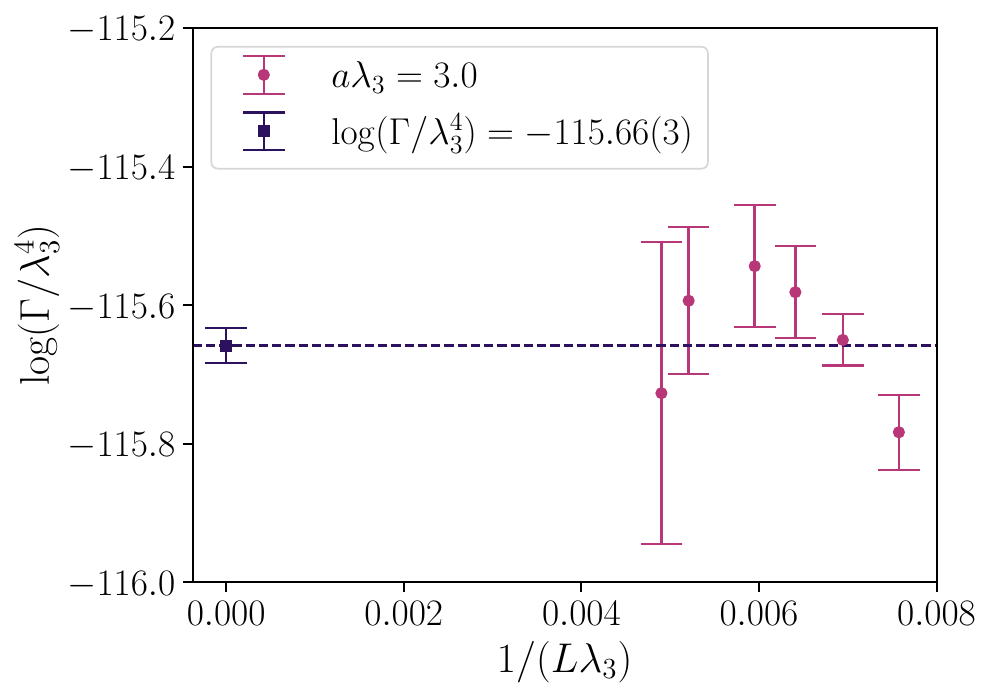}
  \caption{Continuum (top row) and infinite volume (bottom row) limits for the different benchmark points. For the continuum extrapolations, we 
  show a cubic fit, with the vertical lines denoting the perturbative one-loop estimates and
  lattice estimates for the screening mass (dotted and dash-dotted lines respectively). The latter are obtained from the fits shown in the bottom row. The perturbative screening mass error bands reflect the variation in the renormalisation scale. For the infinite volume limit, we show an exponential fit, except for BM3, which does not exhibit an exponential tail at the volumes we have studied. For each figure, the legend shows the nucleation rate based on   the fit.}
  \label{fig:cont_and_vol}
\end{figure*}

\subsubsection{Continuum limit}
Due to our $O(a^2)$ improved lattice discretisation, the error dependency should arise at $O(a^3)$ motivating the continuum limit to follow a cubic fit $f(a)=b+ca^3$. This requires the lattice spacing to be shorter than the correlation length $\xi$ of the system. This is often quoted in terms of the screening mass $m_s \equiv 1/\xi$. We vary the lattice spacing, keeping the physical volume fraction $L\lambda_3$ constant. Our results can be seen in the top row of Fig.~\ref{fig:cont_and_vol}. Taking each point in turn:

\begin{itemize}
\item For BM1,
we fix $L\lambda_3 = 36$. The shown best-fit line has $\chi^2/\text{dof}=1.64$, yielding $\log(\Gamma/\lambda_3^4)=-93.47(14)$,
where we have excluded the $a\lambda_3=2.25$ point from the fit. This point
exceeds even the perturbative estimate for the screening length $1/\xi^\text{pt}=1.464(4)$, where we would expect a cubic fit to become unreliable.

\item The results for BM2 were already presented in Ref.~\cite{Gould:2024chm}, but we include them again here for completeness. For BM2, we fix $L\lambda_3 = 42$ and the perturbative one-loop screening mass is $1/\xi^\text{pt}=3.401(12)$, therefore we exclude $a\lambda_3=3.5$. The best fit line seen in Fig.~\ref{fig:cont_and_vol} has the goodness of fit of $\chi^2/\text{dof}= 0.78$ and $\log(\Gamma/\lambda_3^4)=-73.15(4)$.

\item For BM3 and with a constant physical volume of $L\lambda_3= 192$, the best-fit line has 
$\log(\Gamma/\lambda_3^4)=-115.26(9)$ with
$\chi^2/\text{dof}=0.44$. 
Compared to the other two benchmarks, the cubic dependence on the lattice spacing is clearer, and with the one-loop screening mass of $1/\xi^\text{pt}=6.76(32)$, we are able to go to fairly large lattice spacings. 
\end{itemize}

For the BM3 infinite volume limit runs described below, we chose
$a\lambda_3=3.0$, in order to simulate at large volumes that allow a bubble
geometry. Based on the above, however, nucleation rate results at this
lattice spacing
are expected to be slightly below the continuum result.
This will lead to a small systematic error in our infinite volume extrapolation, slightly larger than our statistical errors.

\begin{table*}
  \begin{center}
\standardExtraRowHeight    
    \setlength{\tabcolsep}{4pt}
    \begin{ruledtabular}
    \begin{tabular}{lD{.}{.}{3,8}D{.}{.}{3,8}D{.}{.}{3,8}}
      & \multicolumn{1}{c}{BM1} & \multicolumn{1}{c}{BM2} & \multicolumn{1}{c}{BM3} \\ \midrule
      $\Delta \langle \phi \rangle_{\text{c}}^{\text{pt, tree-level}}$ & 2.400(4) &  1.200(7) & 0.60(1) \\ 
      $\Delta \langle \phi \rangle_{\text{c}}^{\text{pt, one-loop}}$ & 2.538(4) &  1.338(7) & 0.738(2) \\ 
      $\Delta \langle \phi \rangle_{\text{c}}^{\text{lat}}$ & 2.5332(39) & 1.3411(20) & 0.75533(16) \\ \midrule
      $m_s^{\text{pt, tree-level}}$ & 0.661(2) & 0.277 (4) & 0.135(7)  \\
      $m_s^{\text{pt, one-loop}}$ & 0.681(2) & 0.294(4) & 0.148(7)  \\
      $m_s^{\text{lat}}$  & 0.638(58) & 0.284(11) & \multicolumn{1}{c}{$-$} \\ \midrule
      $|\log \Gamma|^{\text{pt, tree-level}}$ & 62.9(7) & 33.1(21) & 25.7(69)\\
      $|\log \Gamma|^{\text{pt, LPA}}$ & 73.7(28) & 47.8(51) & 43.5(132)\\
      $|\log \Gamma|^{\text{pt, one-loop}}$ & 92.5(9) & 67.3(29) & 75.0(122)\\
      $|\log \Gamma|^{\text{lat}}$ & 93.43(2) & 74.09(5) & 115.66(3)\\
    \end{tabular}
  \end{ruledtabular}
    \caption{Results for the field linear condensate $\Delta \langle \phi \rangle_{\text{c}}^{\text{pt/lat}}$ estimated at $T_{\rm c}$ (lattice data from Ref.~\cite{Gould:2021dzl}), screening mass $m_s^{\text{pt/lat}}$ and the bubble nucleation rate $|\log \Gamma|^{\text{pt/lat}}$ based on the perturbation theory/lattice estimates at the simulation temperature $T_\text{sim}$, see Table~\ref{tab:bench_params}. All the results here are given in the units of $\tilde{\lambda}_3=1$. For the perturbative estimates, we present both the tree-level and one-loop results where the error reflects the variation in the renormalisation scale over $\mu_3/\lambda_3 \in \{0.5, 1, 2\}$. The lattice screening mass is based on the jackknifed estimates to better reflect the error,
    while the nucleation rates are the best-fit estimates. Note that for BM3 the estimation of the screening mass from the fit
    fails 
    due to the lattice volumes being too large.
    }
    \label{tab:bench_results}
  \end{center}
\end{table*}

\subsubsection{Infinite volume limit}
Our model has only massive modes, so that correlations are damped exponentially at large distances.
We therefore take the infinite volume limit of observables by fitting an exponential function of the form $f(L)=b+c\exp(-m_s L)$,
interpreting $b$ as the infinite volume result. We quote jackknife errors for the screening mass $m_s$ 
since otherwise the smallest simulation volumes dominate the error in the best fit parameters.
For the nucleation rate, the jackknife error estimate agrees closely with the error in the best fit curve.

For this we carry out simulations with fixed lattice spacing $a$, but vary the lattice size $L$. Our results are shown in the second row of Fig.~\ref{fig:cont_and_vol}, and are tabulated in Table~\ref{tab:bench_results}. Again taking each benchmark point in turn:

\begin{itemize}
\item For BM1, we fix $a\lambda_3=0.5$ and find  
the goodness of the fit displayed in Fig.~\ref{fig:cont_and_vol} to be $\chi^2/\text{dof}=15.78$ where the uncertainty is caused by searching for a reliable estimate for the screening mass that requires more data points on the tail of the exponential. Our final result for BM1 yields $\log(\Gamma/\lambda_3^4)=-93.43(2)$.
For the screening mass we have the jackknife estimate of $m_s=0.638(58)$. 

\item Again, we quote the BM2 result from Ref.~\cite{Gould:2024chm}, where we have fixed $a\lambda_3=1.5$ and the nucleation rate fit yields 
the result of $\log(\Gamma/\lambda_3^4)=-74.09(5)$ with
$\chi^2/\text{dof}=1.11$. Here the tail of the exponential is captured better, 
the jackknifed screening mass is  
$m_s=0.284(11)$. 

\item For BM3, we have fixed $a\lambda_3 = 3$, and in contrast to the other two
benchmark points BM3 does not exhibit 
exponential behaviour at the volumes
we have simulated. Due to the large box sizes required in order for the bubble
to fit geometrically, we observe that we are well into the flat part of the
exponential, and as a result cannot give an estimate on the screening length for
BM3. We cannot investigate smaller volumes, without encountering cylindrical and planar bubbles, as discussed in
Section~\ref{sec:does_bubble_fit}. Therefore, we fit a straight line $f(x)=a$
with $\chi^2\text{dof}=1.78$  and find the final result to be
$\log(\Gamma/\lambda_3^4)=-115.66(3)$.

\end{itemize}

\subsubsection{Comparison to perturbation theory}
\label{subsubsec:perturbation}
Below we present the perturbative and lattice estimates for the bubble
nucleation rate. For tabulated results of the tree-level, one-loop and lattice estimates
and for the jump in linear condensate (estimated at the critical temperature),
see Table~\ref{tab:bench_results}.

\begin{figure*}[tb]
  \includegraphics[width=0.32\textwidth]{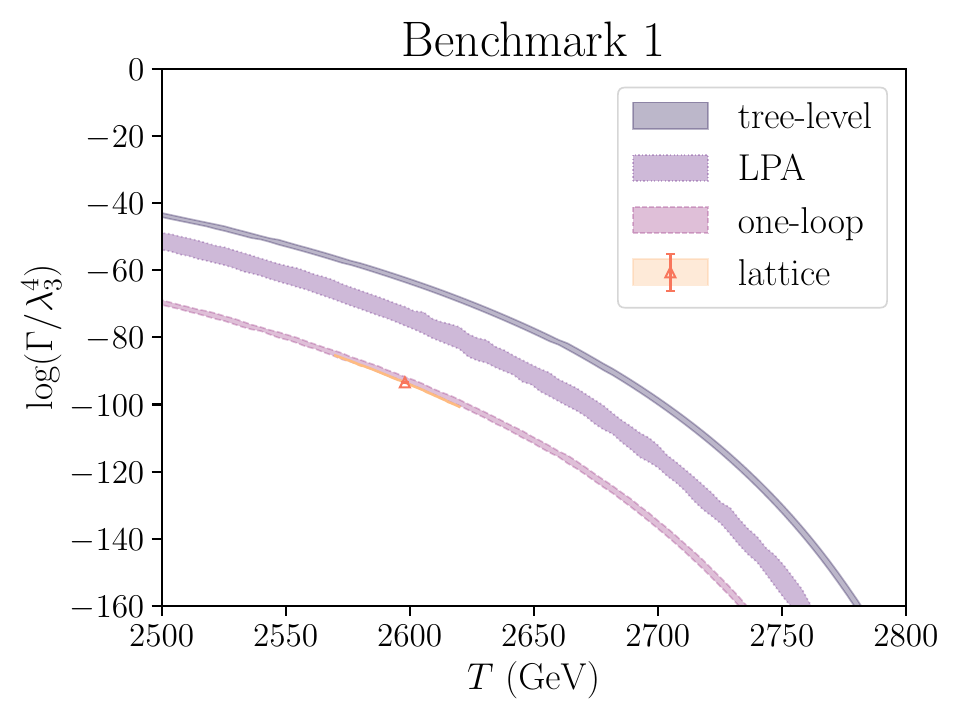}
  \hfill
  \includegraphics[width=0.32\textwidth]{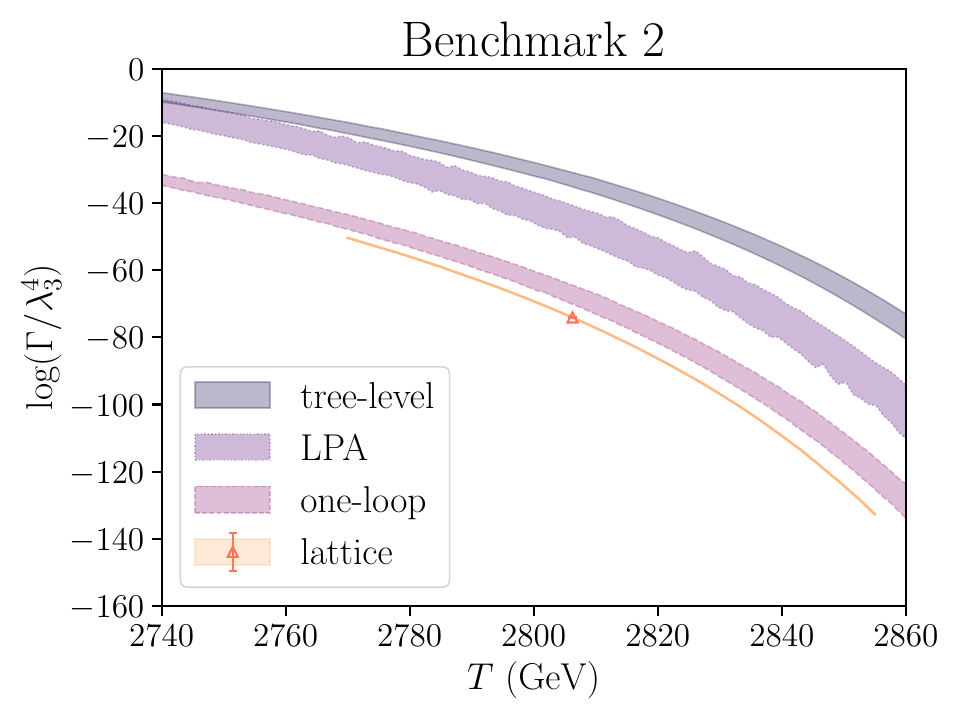}
  \hfill
  \includegraphics[width=0.32\textwidth]{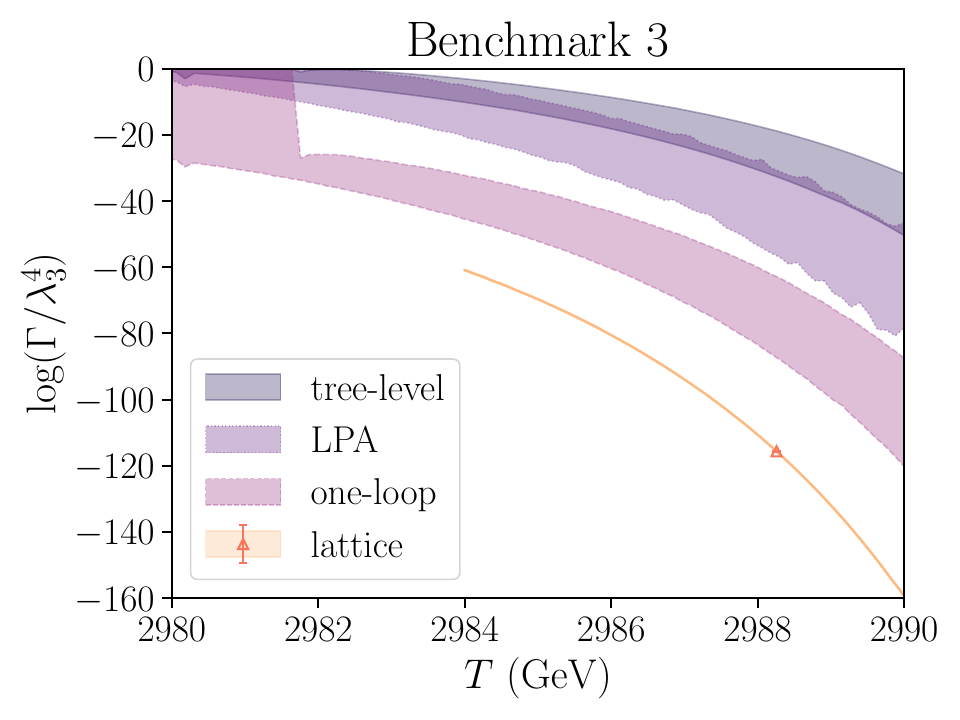}
  \caption{The nucleation rate as a function of temperature for the three
  different benchmarks. For the tree-level and one-loop estimates, the
  uncertainty bands reflect the choice of the renormalisation scale varied over
  $\mu_3/\lambda_3\in \{0.5,1,2\}$. For the LPA, the uncertainty bands reflect the choice on
  handling the imaginary parts that turn up in the calculation. The lattice results are infinite volume extrapolated and reweighted 
  (orange line) from the original simulation point (red triangle). For BM3, the
  perturbative estimates fail
  below
  roughly $T=2982 \; \mathrm{GeV}$, as the result becomes unstable at tree-level. This is
  most notable in the one-loop estimate when the results at scale $\mu_3/\lambda_3=2$ tend to zero.}
  \label{fig:rate_reweighted}
\end{figure*}

  For BM1, we have 
\begin{align} \label{eq:log_gamma_numbers_perturbative_BM1}
  |\log\Gamma|^\text{pt} &= 62.87+29.61+\cdots
    \,,\\
    |\log\Gamma|^\text{lat} &= 93.43(2)\,,
\end{align}
where the successive terms in the perturbative result track the loop number, up
to one-loop. Compared to the perturbative results, we see a discrepancy of
$33\%$ at tree-level and $21\%$ for LPA (not shown in Eq.~\eqref{eq:log_gamma_numbers_perturbative_BM1}). However, we find good agreement already
at one-loop, where our results agree within $1\%$, albeit in logarithmic space,
see Fig.~\ref{fig:rate_reweighted}. Based on results from
Ref.~\cite{Gould:2021dzl}, the linear condensate shows good agreement within
$5\%$ already at tree-level and within $0.19\%$ at one-loop.

For BM2, the nucleation rates are
\begin{align} \label{eq:log_gamma_numbers_perturbative_BM2}
  |\log\Gamma|^\text{pt} &= 32.94+34.10+\cdots
    \,,\\
    |\log\Gamma|^\text{lat} &=  74.09(5)\,.
\end{align}
As we demonstrated in our previous paper~\cite{Gould:2024chm}, the nucleation
rate fares much worse and exhibits a $56\%$ discrepancy at tree-level, $39\%$ at
LPA and $9.5\%$\footnote{Note that we are only comparing to one RG scale here.
Hence the percentages slightly differ, e.g.\ for BM2 the quoted $9\%$
is for the perturbative result averaged over RG scales,
as
are
the results tabulated in Table~\ref{tab:bench_results}.} at one-loop. The linear condensate estimates agree within $11\%$
at tree-level and $0.23\%$ at one-loop.

For BM3, the nucleation rate is
\begin{align} \label{eq:log_gamma_numbers_perturbative_BM3}
  |\log\Gamma|^\text{pt} &= 25.28+48.99+\cdots
    \,,\\
    |\log\Gamma|^\text{lat} &= 115.66(3)\,.
\end{align}
Based on the larger expansion parameter,
we expect a larger disagreement between the lattice and
perturbative calculations to show up for BM3. This indeed turns out to be the
case. In Fig.~\ref{fig:rate_reweighted}, we see that the perturbative estimates
perform worse and depend more strongly on the renormalisation scale and
calculation method. At the simulation point, the difference to tree-level is
$78\%$, LPA $64\%$ and one-loop $36\%$. The linear condensate disagrees by $21\%$
at tree-level
and $2.3\%$ at one-loop.

\subsection{Thermodynamics and phase transition completion}
\label{sec:results_thermo}

A major motivation for studying first-order phase transitions on the lattice is to make accurate, falsifiable predictions of observables. Foremost among these observables is the stochastic background of gravitational waves produced during and after a first-order phase transition. To accurately compute the resulting gravitational wave power spectrum, we will need good control over the uncertainties in both the `microscopic' physics discussed in this paper (completion temperature, phase transition strength, etc.), and the `macroscopic' physics of bubble collisions and their aftermath. In this section, we present lattice-based estimates for key thermodynamic quantities that affect the shape of the GW power spectrum, allowing us to compare how much the uncertainty in the nucleation rate affects the thermodynamics of the system.
As demonstrated in Sec.~\ref{subsubsec:perturbation}, perturbation theory
fares relatively poorly for the rate of bubble nucleation, except at
one-loop at our most weakly coupled parameter point, BM1.
However, as the thermodynamic quantities only depend on volume-averaged condensates
that have been demonstrated to be well-behaved at $T_{\rm c}$, we expect the
cosmological parameters to be better
matched
by perturbation theory.

\subsubsection{Thermodynamic observables}
\label{sec:thermodynamic_observables}

\begin{figure*}[tb]
  \includegraphics[width=0.3\textwidth]{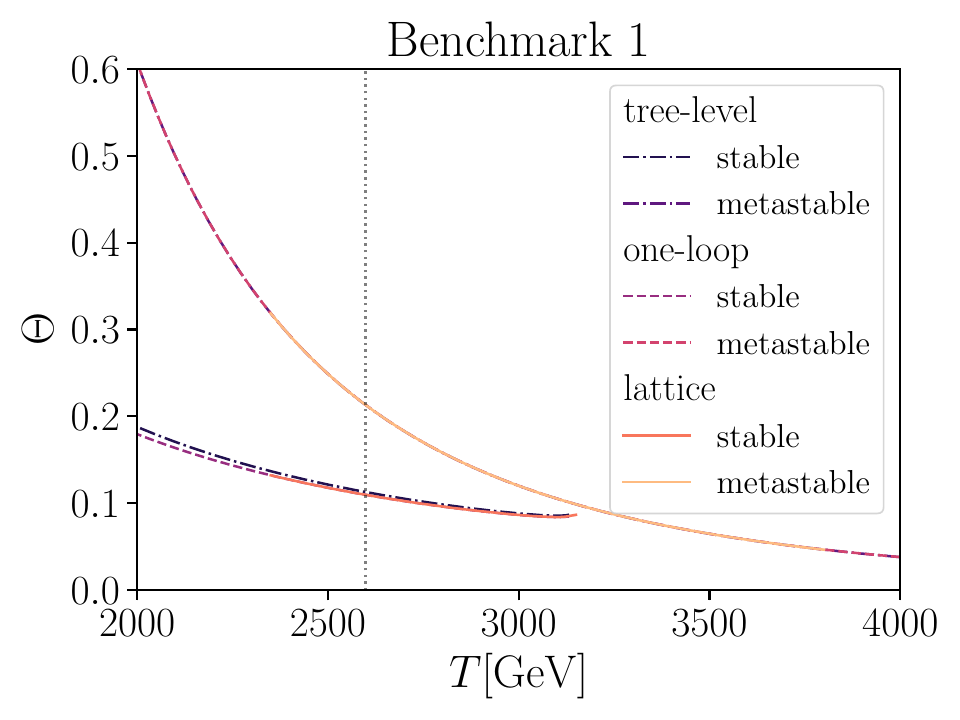}
  \hfill
  \includegraphics[width=0.3\textwidth]{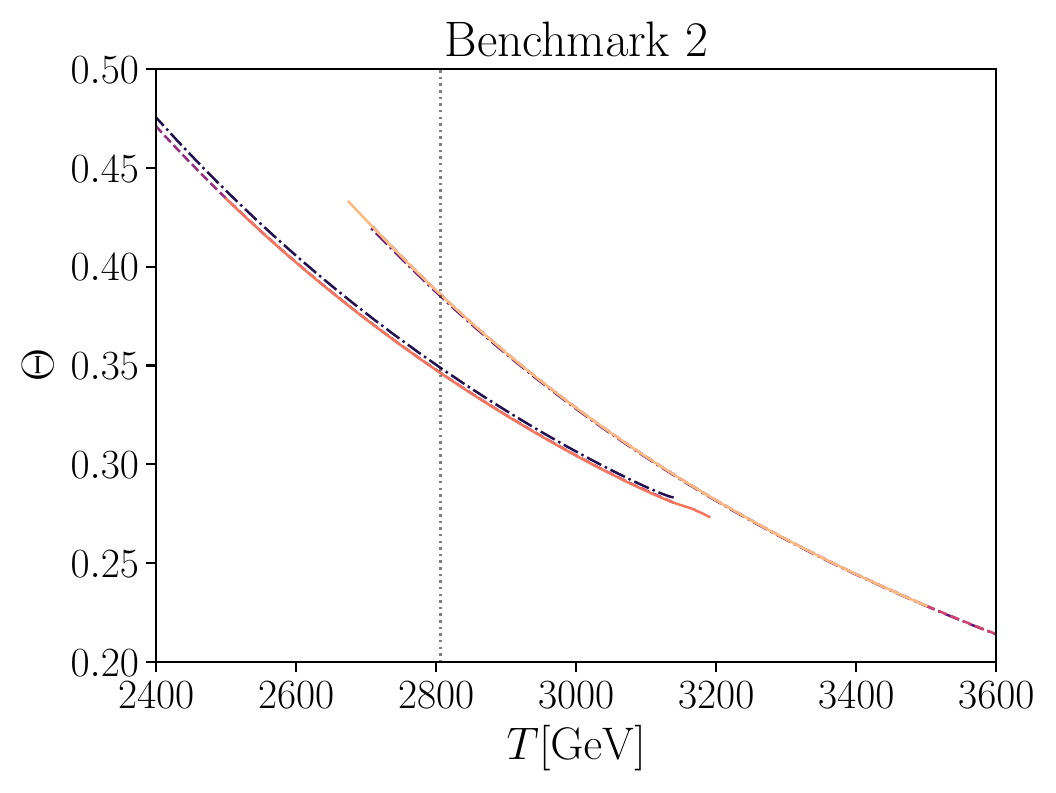}
  \hfill
  \includegraphics[width=0.3\textwidth]{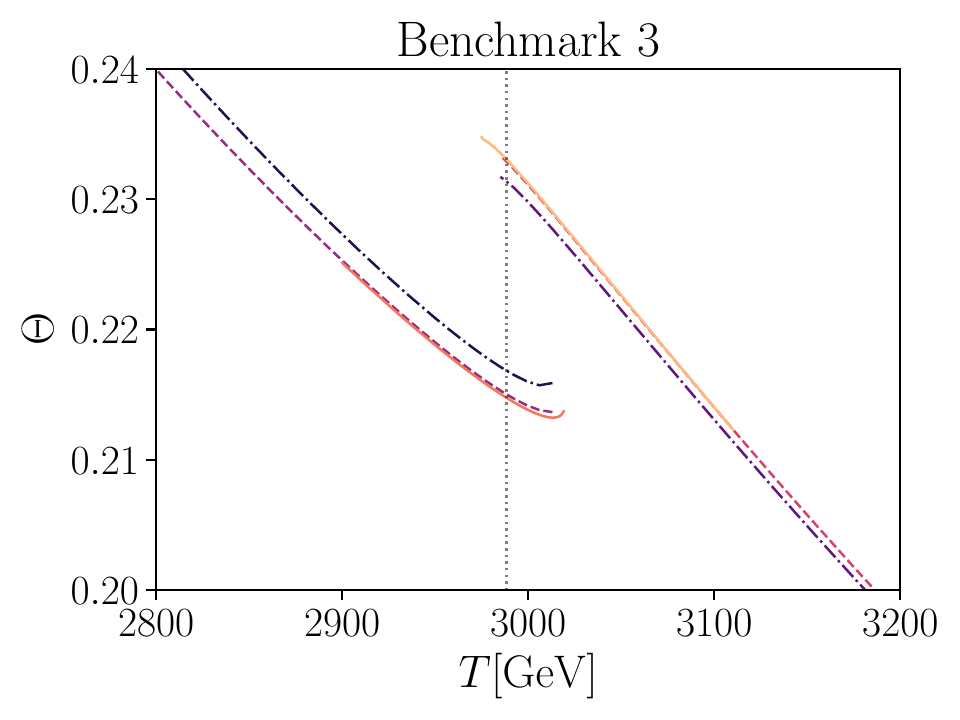}
  \hfill
  \includegraphics[width=0.3\textwidth]{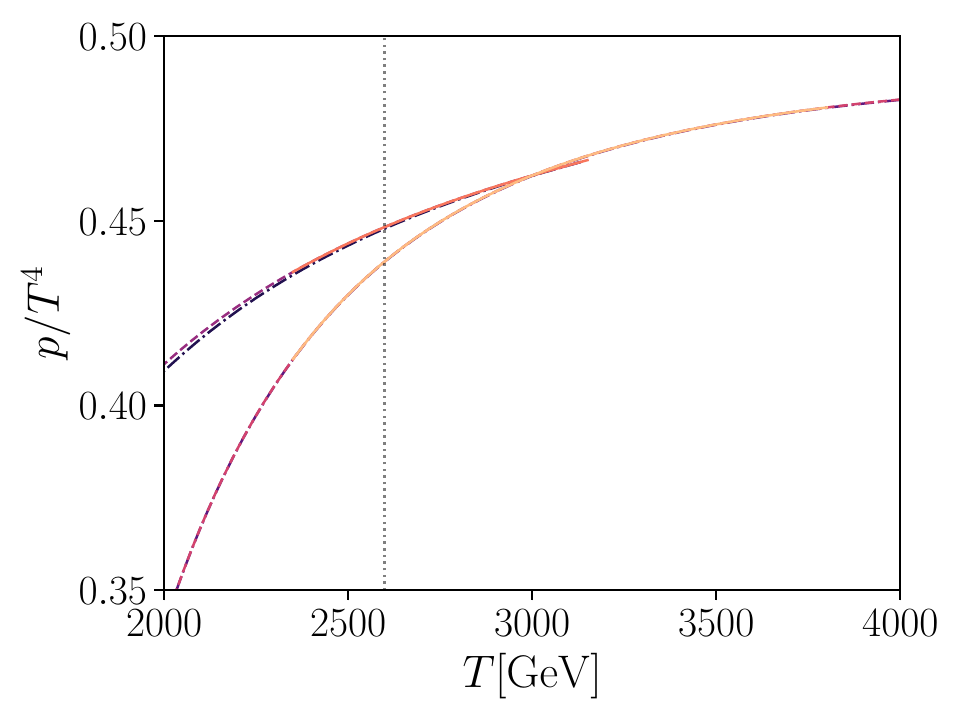}
  \hfill
  \includegraphics[width=0.3\textwidth]{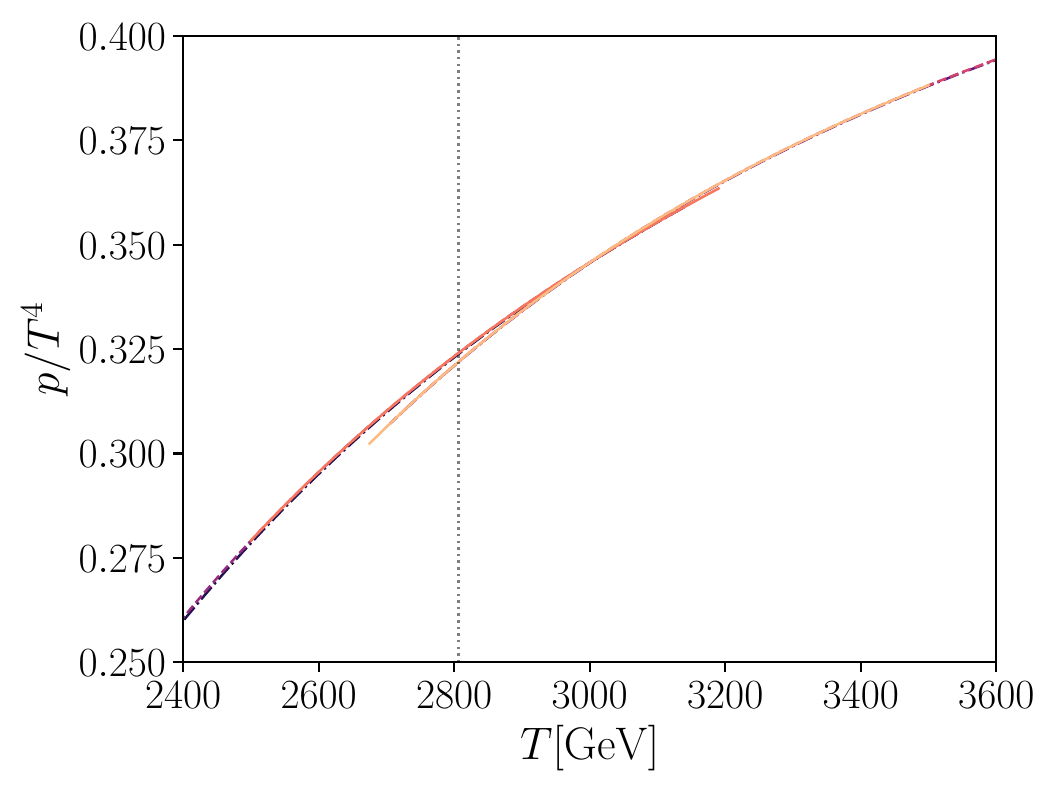}
  \hfill
  \includegraphics[width=0.3\textwidth]{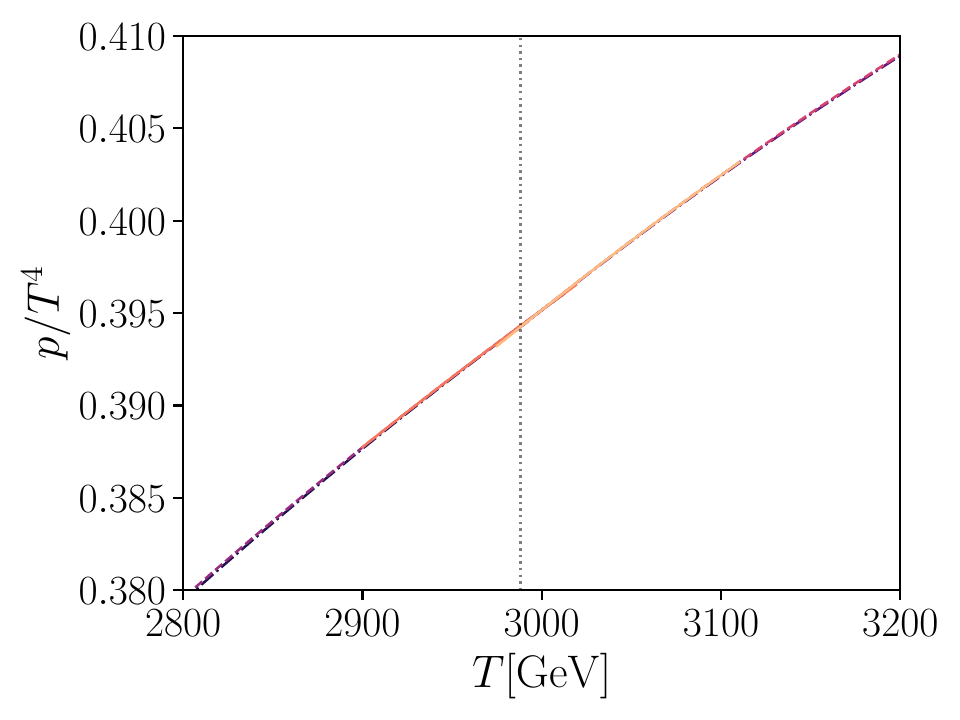}
  \hfill
  \includegraphics[width=0.3\textwidth]{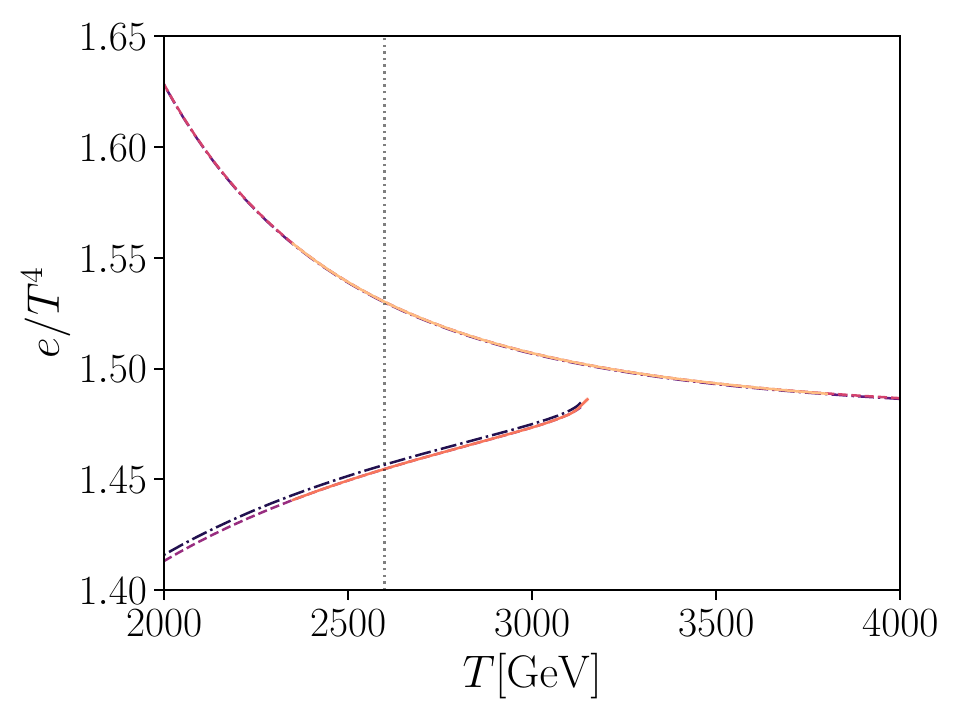}
  \hfill
  \includegraphics[width=0.3\textwidth]{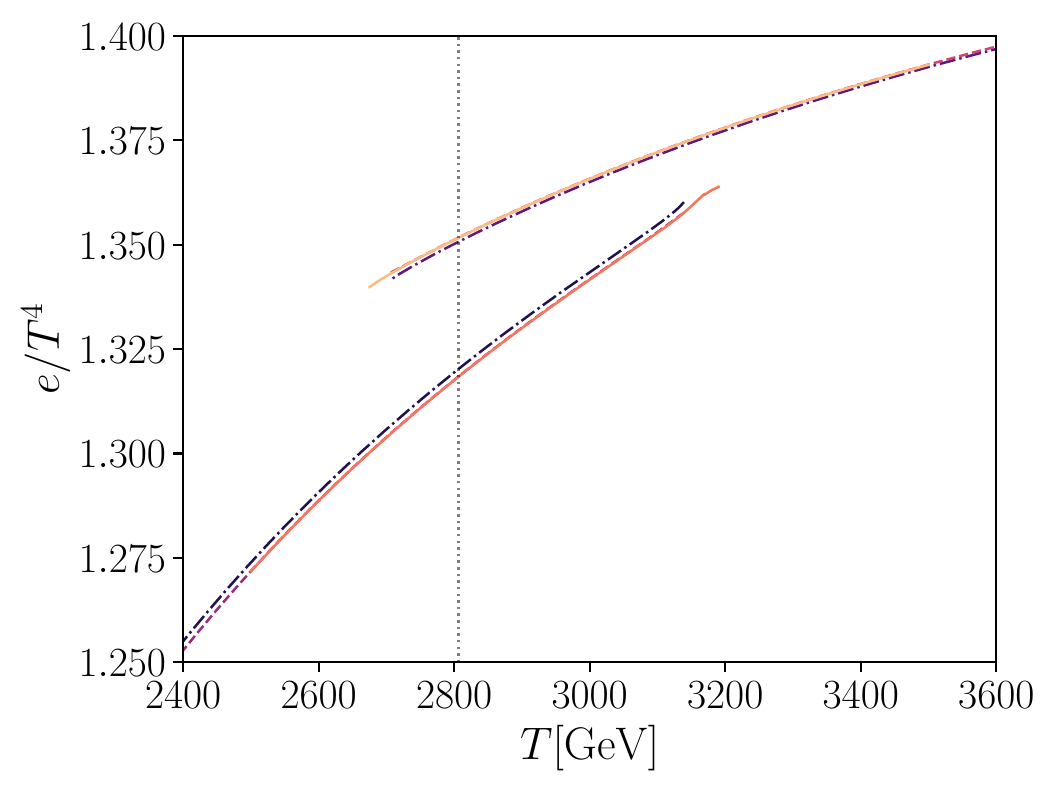}
  \hfill
  \includegraphics[width=0.3\textwidth]{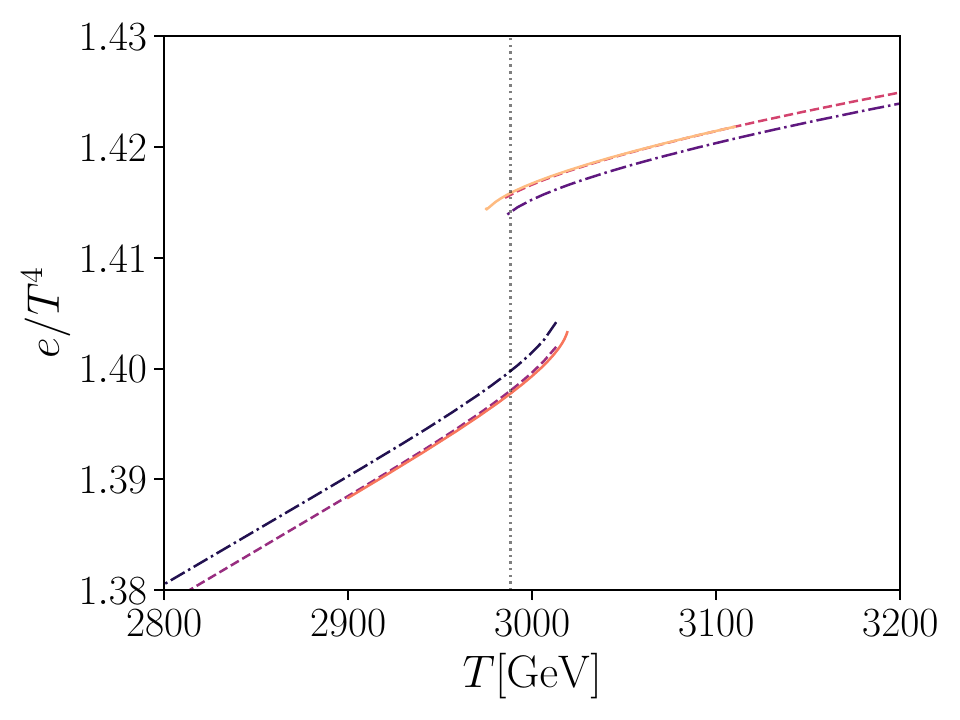}
  
  \caption{Interaction measure $\Theta$ (top row), pressure $p/T^4$ (middle row) and energy density $e/T^4$ (bottom row) as a function of temperature, estimated at tree-level, one-loop and based on lattice data. All benchmarks show good agreement already at one-loop. For BM3, the tree-level estimate displays a discrepancy of $21\%$ in the interaction measure difference between phases $\Delta \Theta$ evaluated at $T_\text{sim}$ (dotted vertical line) during the co-existence of the phases when we expect perturbation theory to struggle to capture the underlying dynamics. Away from phase co-existence perturbation theory is expected to perform reasonably well.
  In this figure the vertical axis ranges differ between benchmarks, in order to better facilitate comparison with perturbation theory. In Fig.~\ref{fig:thermo_part2} we plot quantities that are more amenable to comparison with the same vertical axis ranges.}
  \label{fig:thermo_part1}
\end{figure*}

\begin{figure*}[tb]
  \includegraphics[width=0.3\textwidth]{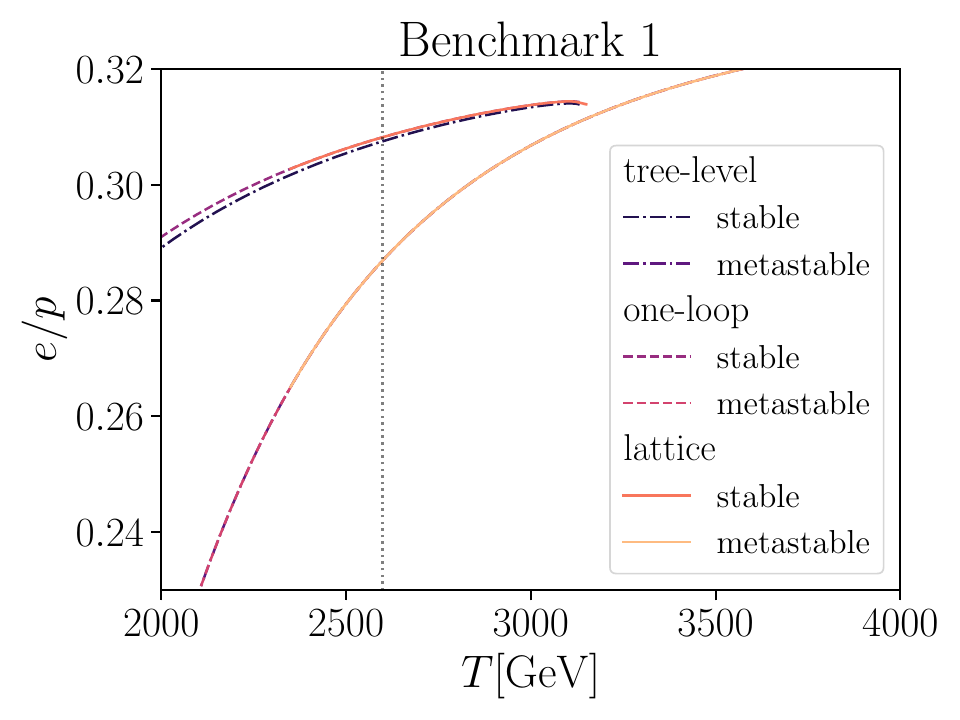}
  \hfill
  \includegraphics[width=0.3\textwidth]{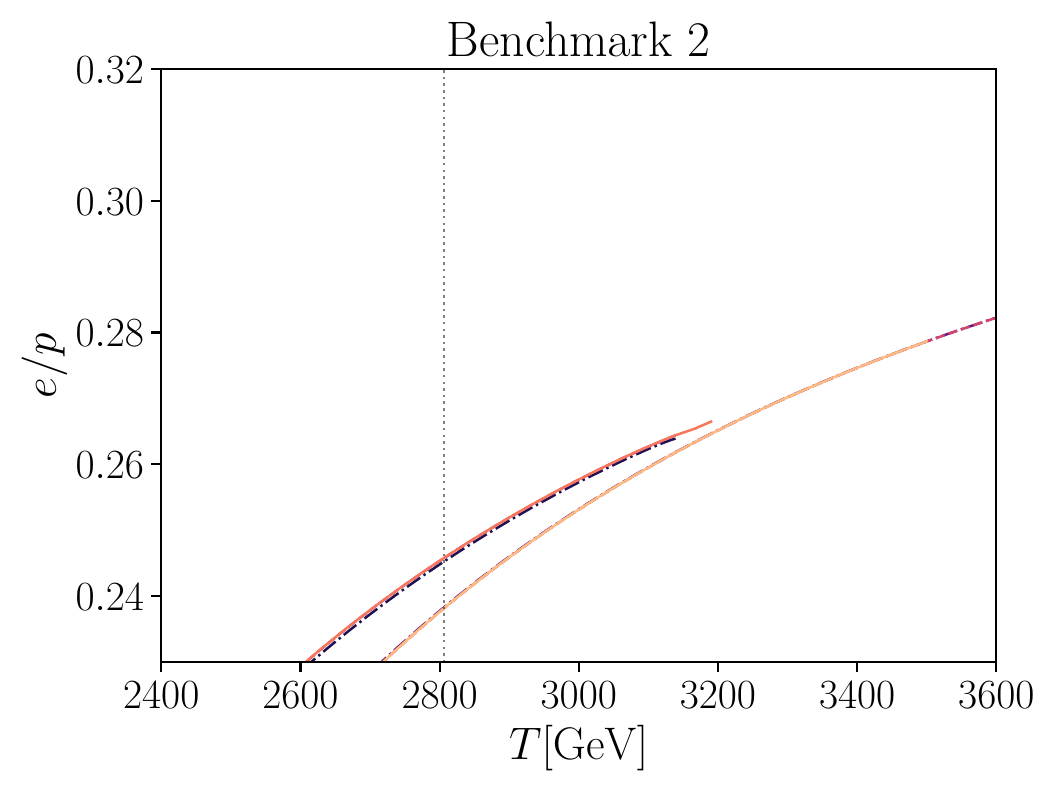}
  \hfill
  \includegraphics[width=0.3\textwidth]{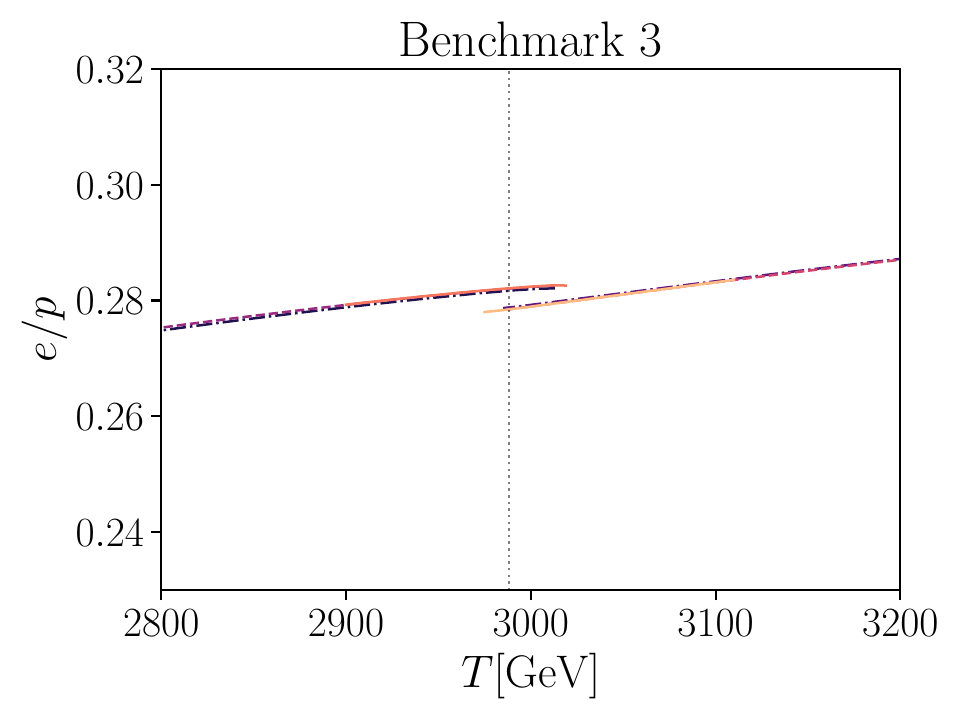}
  \hfill
  \includegraphics[width=0.3\textwidth]{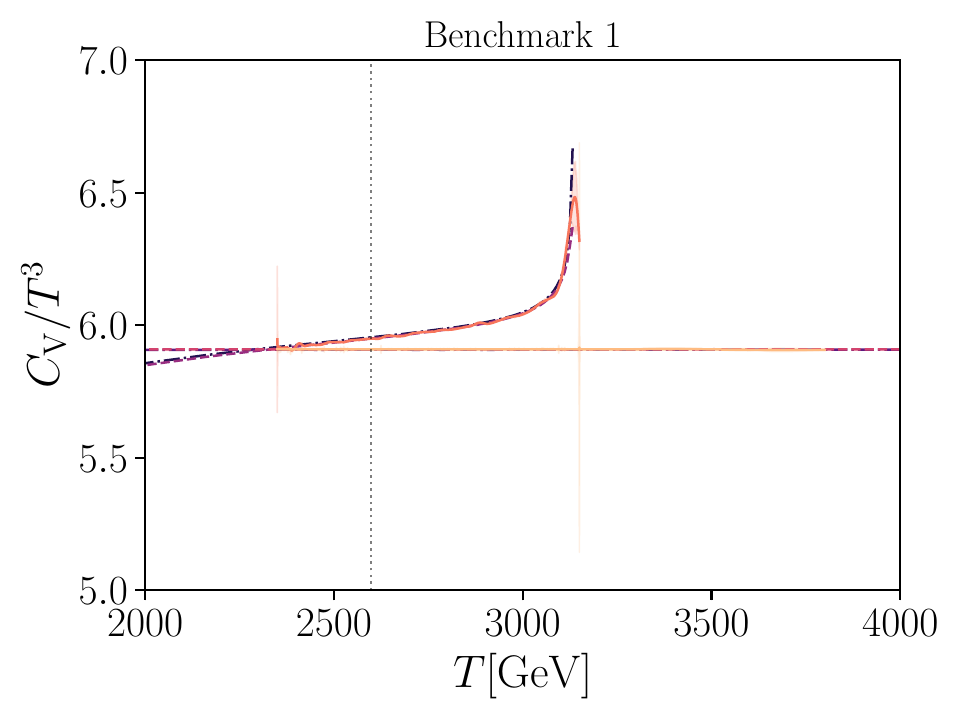}
  \hfill
  \includegraphics[width=0.3\textwidth]{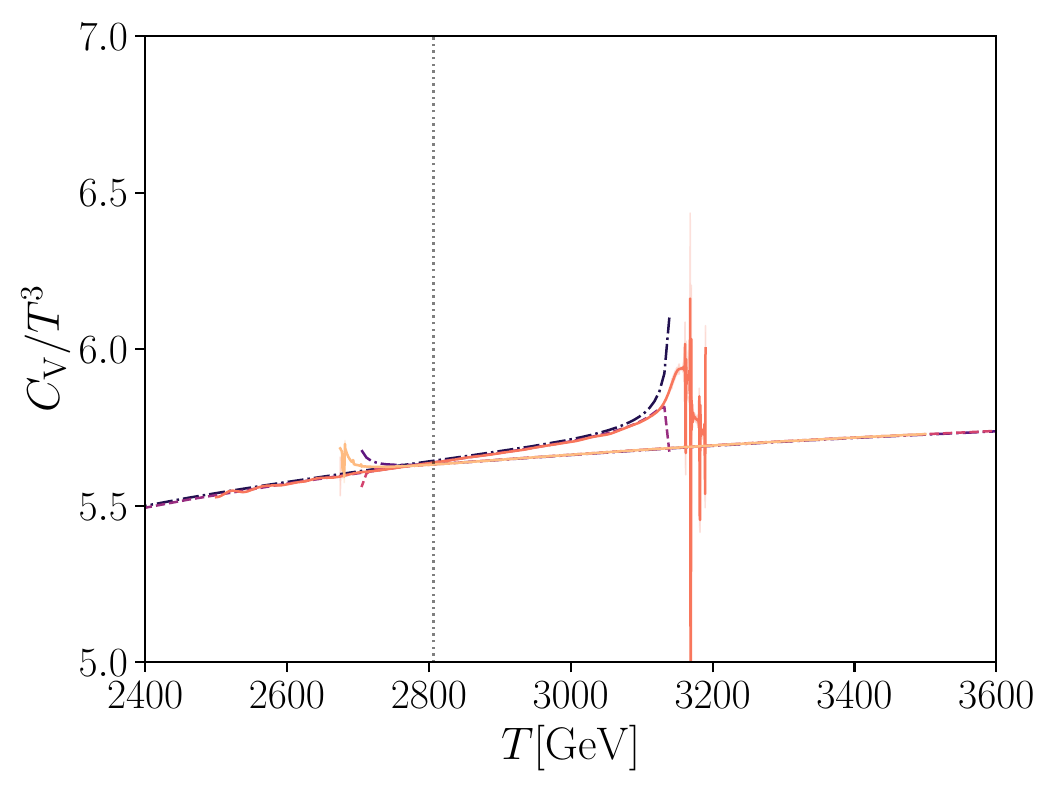}
  \hfill
  \includegraphics[width=0.3\textwidth]{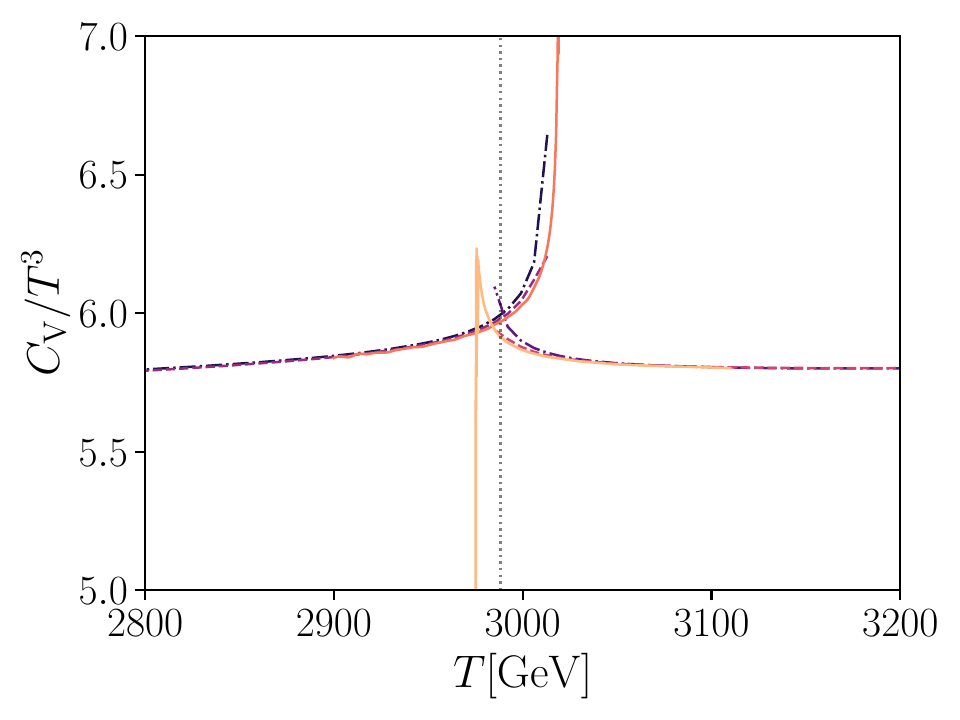}
  \hfill
  \includegraphics[width=0.3\textwidth]{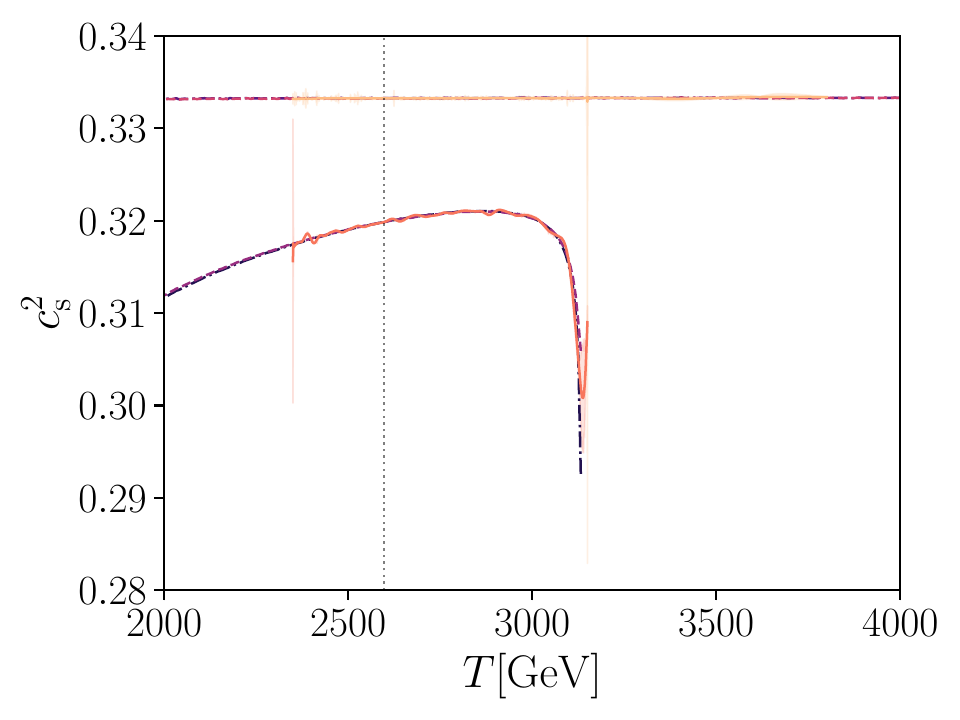}
  \hfill
  \includegraphics[width=0.3\textwidth]{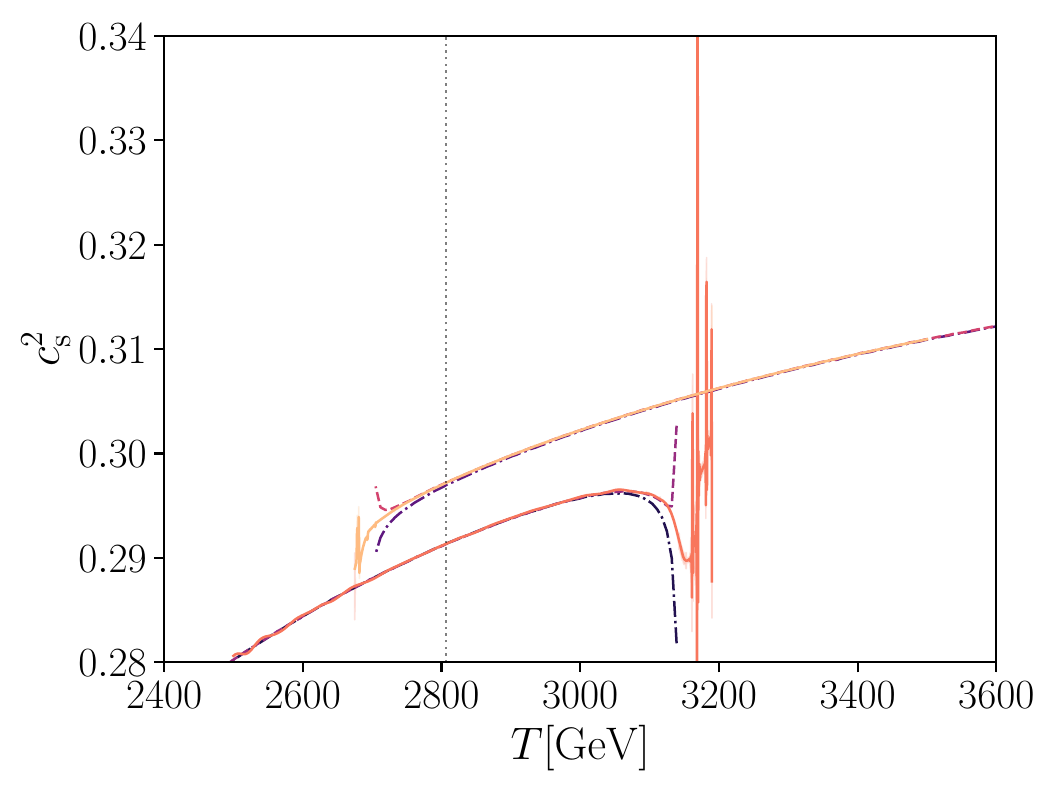}
  \hfill
  \includegraphics[width=0.3\textwidth]{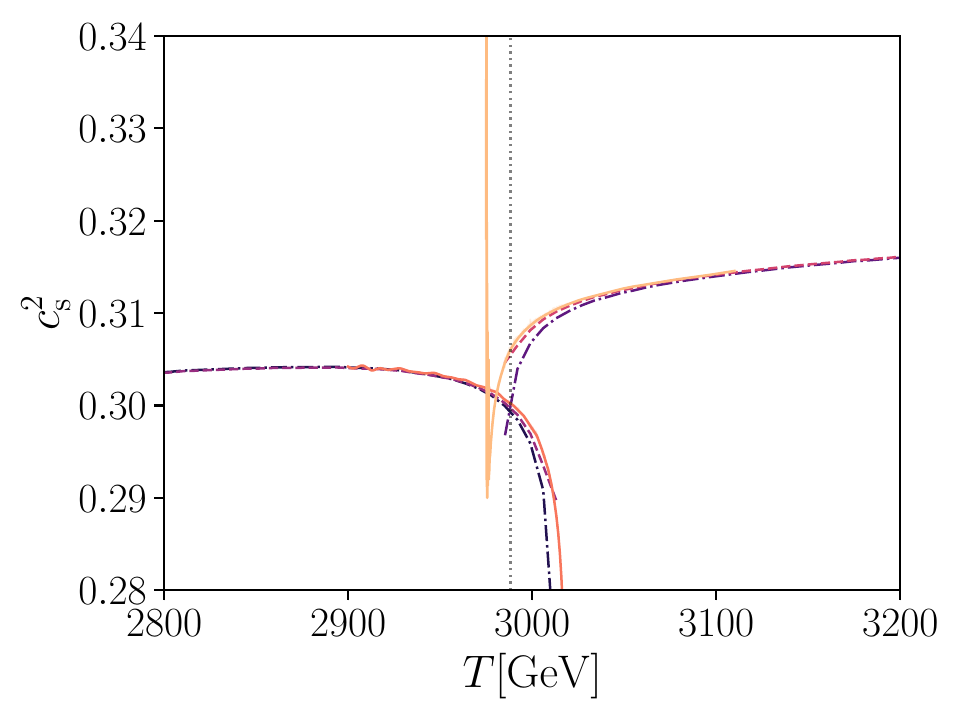}

  \caption{Equation of state parameter $e/p$ (top row), heat capacity $C_V/T^3$
  (middle row) and the speed of sound $c_s^2$ (bottom row) as a function of
  temperature, estimated at tree-level, one-loop and based on lattice data. The
  dotted vertical line marks the simulation temperature $T_\text{sim}$.
  Close to the end points of the phase co-existence derivatives of our
  lattice date are noisy,
  especially $C_V/T^3$ and $c_s^2$ which require a second order derivative.
  }
  \label{fig:thermo_part2}
\end{figure*}

As discussed in Section~\ref{sec:lattice_thermo}, we can use measurements of the interaction measure $\Theta$ as the starting point for computing thermodynamic quantities in each phase.
In Figs.~\ref{fig:thermo_part1} and~\ref{fig:thermo_part2} we present the results for 
$\Theta$, as well as the pressure $p/T^4$, internal energy $e/T^4$, equation of state parameter $e/p$, heat capacity $C_\text{V}/T^3$ and speed of sound $c_s^2$ both for the stable and metastable phase.
The results show that the uncertainty present in the thermodynamical observables
is better matched
by perturbation theory than the bubble nucleation rates, with the largest
disagreement
for BM3. This is, however, to be expected given BM3 has the largest
expansion parameter.

To compute these quantities on the lattice, we have taken
Eq.~\ref{eq:theta_condensates} for $\Theta$ as a starting point, which relies on
measurements of condensates  $\langle \overline{\phi}\rangle$ and $\langle
\overline{\phi^2}\rangle$. Since these condensates are measured from the same
lattice data, our
error analysis assumes the data to be correlated to some degree. 
For each benchmark, we simulate at a single temperature $T_\text{sim}$ (given in
Table~\ref{tab:bench_params}), and
then reweight to
vary the temperature over the range
for which our chosen weight function boundaries
$(\op_\text{min},\op_\text{max})$ yield reliable results (c.f.
Eq.~\ref{eq:op_min_max}).
In this section we can use smaller simulation volumes,
since we are only interested in the values of the linear and quadratic condensates in the stable and metastable phase and do not consider near-critical bubble configurations. Moreover, we have used the more conventional linear order parameter $\theta = \overline{\phi}$ introduced in Eq.~\ref{eq:op_lin}, for a simpler analysis when reweighting the condensates to other temperatures. To ensure that our finite-volume effects are under control, we investigate the infinite volume limit behaviour of $\Theta$ and conclude that the simulation volumes
used in this section are sufficient; see Appendix~\ref{app:infinite_volume}. The following results are evaluated at the simulation temperature $T_\text{sim}$, which we emphasise varies for each benchmark point.

We define the difference in $\Theta$ between the phases as 
\begin{equation}
  \Delta\Theta \equiv \Theta_\text{metastable}-\Theta_\text{stable},
\end{equation}
and compare the differences between the lattice and perturbative estimates.

\begin{itemize}
  \item For BM1, we fix $L\lambda_3=12$. The disagreement in $\Delta\Theta$ at tree-level is $3.1\%$ and $0.046\%$ at one-loop. When looking at the equation of state parameter $e/p$ in the two different phases, we find a $0.23\%$ difference at tree-level and at one-loop we find agreement with the lattice data within statistical errors, and hence at better than $0.00018\%$ for the stable phase. For the metastable phase, the difference in $e/p$ is $0.0012\%$ at tree-level and $0.0035\%$ at one-loop, demonstrating how well perturbation theory manages to capture the thermodynamics of the system.
  
  \item For BM2, we have $L\lambda_3=30$, and we see a difference of $8.6\%$ at tree-level and $0.12\%$ at one-loop in $\Delta\Theta$. In the stable phase the disagreement in $e/p$ is $0.22\%$ at tree-level and $0.0097\%$ at one-loop. The difference is $0.053\%$ at tree-level and $0.0058\%$ at one-loop for the metastable phase.
  
  \item For BM3, with  $L\lambda_3=72$, the tree-level estimate of
  $\Delta\Theta$ exhibits a $21\%$ disagreement. Similarly, the one-loop
  estimate exhibits the largest disagreement, at $2.4\%$, of the three benchmarks. Based on
  Fig.~\ref{fig:thermo_part2}, it is clear that the difference between the
  estimates stays small also for BM3, the difference in $e/p$ is $0.15\%$
  at tree-level and $0.019\%$ at one-loop for the stable phase. Similarly, the
  metastable phase exhibits a difference of $0.12\%$ at tree-level and $0.012\%$
  at one-loop.
  
\end{itemize}

For every observable and benchmark point, the one-loop perturbative results
agree better with the lattice than the tree-level results (or equally well where
the tree-level agrees within lattice statistical uncertainties). This is strong
evidence that perturbation theory is converging.
In going from BM3 to BM2 to
BM1 the effective coupling decreases by a factor of 2 at each step, and the
agreement between lattice and perturbation theory gets progressively better.

\subsubsection{Phase transition parameters at $T_\text{f}$}
The estimation of the completion temperature $T_\text{f}$ and the inverse duration of the transition $\beta/H$ can be calculated directly using the lattice estimation of the bubble nucleation rate, see Section~\ref{sec:transition_evolution} and Appendix~\ref{sec:cosmo}. In contrast to our thermodynamic observables that use the linear order parameter in Eq.~\ref{eq:op_lin} and are evaluated at fixed volume, the lattice 
completion temperature $\Tlat$ is calculated using infinite volume extrapolated data, fixing the lattice spacing $a\lambda_3$. 
As with our results in Section~\ref{sec:results_bubble}, the calculation of
$\Tlat$ uses our quadratic order parameter introduced in Eq.~\ref{eq:op_quad}.

In addition, we present the results for the
completion temperature based on the tree-level and one-loop perturbative estimates, with errors given by the variation in the renormalisation scale $\mu_3/\lambda_3 \in \{0.5,1,2\}$. The analysis is carried over such that at each scale $\mu_3/\lambda_3$ we calculate $\beta/H$ and $|\log\Gamma|^\text{pt}$. This choice is reflected in the reduced errors (see Table~\ref{tab:thermo_results})
compared to those we see for the rate in Fig.~\ref{fig:rate_reweighted} and Table~\ref{tab:bench_results}. For $\beta/H$, we present the result at the completion temperature, both at the lattice estimate $\Tlat$ and in a self-consistent manner; tree-level, one-loop and lattice results are presented at their respective completion temperature estimations, denoting this by $\Tself$.

Below we compare the differences in $T_\text{f}$ and $\beta/H$ at $\Tself$ (see Table~\ref{tab:thermo_results} for the $\Tlat$ results):
\begin{itemize}
  \item For BM1, $\Tlat$ is estimated at $a\lambda_3 =0.5$, finding $3.1\%$ discrepancy at tree-level and $0.17\%$ at one-loop. The difference in $\beta/H$ is $40\%$ at tree-level and $6.1\%$ at one-loop.

  \item For BM2, with $a\lambda_3= 1.5$, the
  completion temperature agrees within $2\%$ at tree-level and $0.27\%$ at one-loop. $\beta/H$ differs by $44\%$ at tree-level and $1.6\%$ at one-loop.
 
  \item For BM3, we set $a\lambda_3 =3.0$ and, as with the previous benchmarks, find good agreement in the estimation of the completion temperature.
  The tree-level result agrees already within $0.2\%$ and the one-loop result within $0.08\%$. However, it shows the largest disagreement in $\beta/H$ with $98\%$ at tree-level and $20\%$ at one-loop.
\end{itemize}

The completion temperature is captured well by perturbative estimates, consistently across all three benchmark points. The largest discrepancy is present at the tree-level estimation of $T_\text{f}$. 
Surprisingly, the largest disagreement is found for the most weakly coupled
point.
We believe this is due to the range of temperatures for which we see (local) phase
co-existence being largest for BM1.
Note that this deviation from the true
completion temperature will carry over
to the other estimations, clouding the picture for our study of the
convergence of the thermodynamical quantities at completion.
As expected,
BM3 shows the largest
discrepancy
in $\beta/H$, but somewhat surprisingly BM1 shows a marginally larger
discrepancy than BM2.

We also estimate $\Theta$ and $\alphaT$, that rely on the thermodynamic
observables and smaller simulation volume runs, evaluated at the self-consistent 
completion temperature:

\begin{itemize}
  \item For BM1, when looking at the interaction measure $\Theta$ in the stable phase, we see a $2.7\%$ difference at tree-level and $0.29\%$ at one-loop when compared to the lattice estimate. Similarly, for the metastable phase the differences are $11\%$ and $0.66\%$ for tree-level and one-loop respectively. When comparing the differences in $\alphaT$, they are $22\%$ at tree-level and $1.1\%$ at one-loop. The perturbative estimates show good agreement at one-loop.

    \item For BM2, similarly, the interaction measure exhibits good agreement already at tree-level with $2.2\%$ for the stable phase and $3.7\%$ for the metastable phase. The one-loop estimates improve these percentages, $0.49\%$ and $0.64\%$ for the stable and metastable phase respectively. In $\alphaT$ the differences are $19\%$ at tree-level and $2.2\%$ at one-loop.
    
    \item For BM3, $\Theta$ shows good agreement already at tree-level within
    $0.74\%$ and $0.02\%$ at one-loop in the stable phase. Similarly for the
    metastable phase, the agreement is $1.1\%$ and $0.23\%$ at tree-level and
    one-loop respectively. However, it seems to have the largest disagreement in
    $\alphaT$: $22\%$ at tree-level and $3.2\%$ at one-loop.
\end{itemize}
    
The surprisingly large disagreements with the lattice measurements of $\Theta$
at tree-level for BM1
are likely due to uncertainties in the tree-level
completion temperature, as discussed above.

\section{Discussion}
\label{sec:discussion}

In this paper, we have carried out a broad-ranging lattice
study of the first-order phase transitions in a Yukawa model. The lattice simulations were carried out within the corresponding high-temperature EFT, which describes a single real scalar field without a $\mathrm{Z}_2$ symmetry, essentially the simplest model in three spatial dimensions with a first-order phase transition.

Our study goes beyond previous works in two key directions.
First, for a specific four-dimensional model we have computed
the phase transition parameters entering the gravitational wave power spectrum,
excluding only the bubble wall speed. Notably, we have measured the nucleation
rate and used this as the basis for an accurate estimation of the
completion temperature $T_\text{f}$, assuming a given wall speed. This is
an important step towards developing an end-to-end nonperturbative prediction
pipeline for gravitational wave signals from cosmological first-order phase
transitions. In particular, this is the first lattice study to compute
$\alphaT$, the transition strength evaluated at $T_\text{f}$.
Second, we have extended Ref.~\cite{Gould:2024chm} by performing simulations at
multiple parameter points. The perturbative expansion parameter differs by a
factor $\sim 4$ across our parameter points, allowing us to assess the
convergence of perturbative predictions. Our nonperturbative lattice results
also provide an anchor and guide for the development of different perturbative
methods for the study of phase transitions~\cite{Gould:2023ovu}.

\begin{figure}[tb]
  \includegraphics[width=0.45\textwidth]{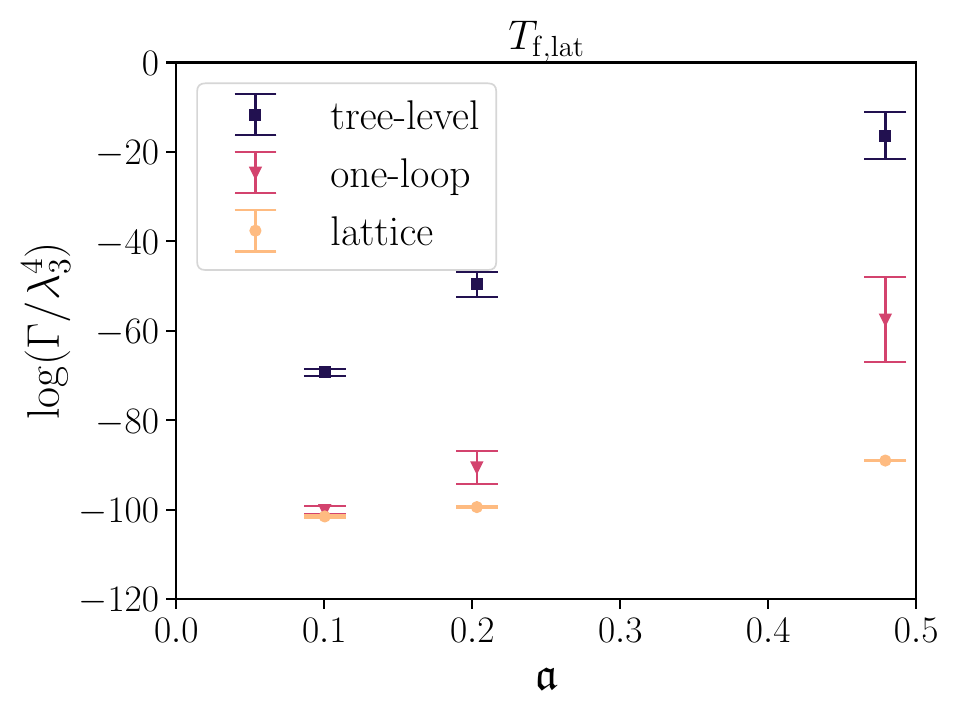}
  \hfill
  \includegraphics[width=0.45\textwidth]{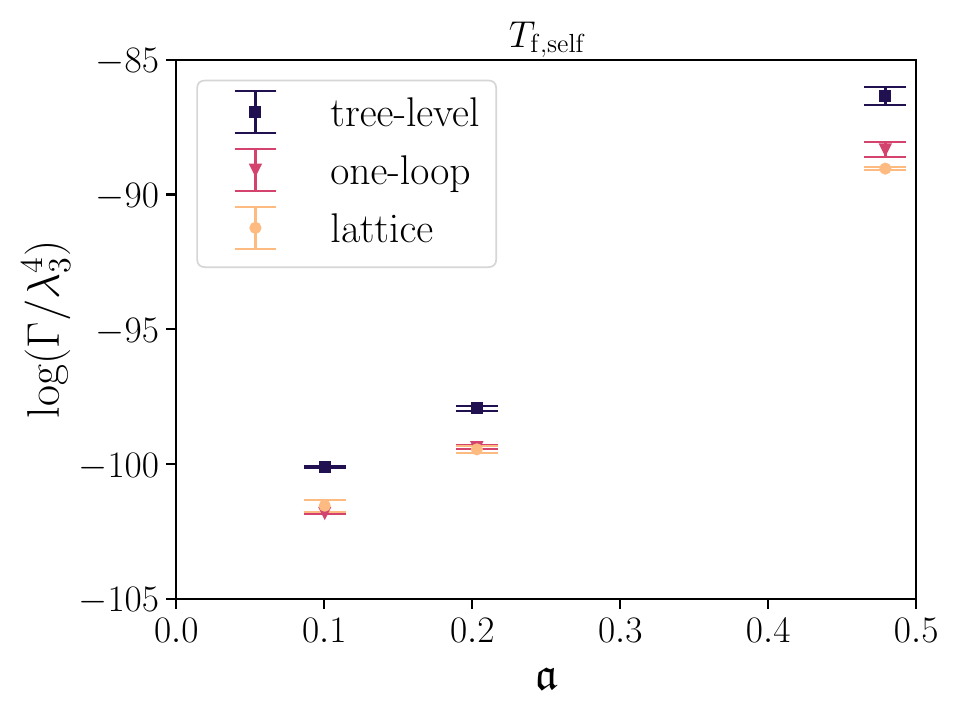}
  \caption{Nucleation rate at the completion  temperature $T_\text{f}$ across our three benchmark parameter points, plotted against the perturbative expansion parameter $\mathfrak{a}$. Two choices are given: either the lattice value for the 
  completion temperature is used (top), or the
  completion
  temperature is computed self-consistently in perturbation theory (bottom). There is poor agreement at tree-level for all parameter points, though this is significantly improved at one-loop, especially for the smallest couplings. Evaluating the nucleation rate at the self-consistently computed nucleation temperature shows improved agreement between the lattice and perturbative estimates, even at large couplings.
   \label{fig:rate_at_percolation}}
\end{figure}  

Figure~\ref{fig:rate_at_percolation} shows the logarithm of the nucleation rate
at the 
completion temperature for all three benchmark points.
In the upper plot the perturbative rate is
evaluated at $\Tlat$, while in the lower plot the perturbative rate is
self-consistently evaluated at the perturbatively computed $\Tself$; the lattice results are the same in both plots.
The lattice rate for BM2 and BM3 is
more suppressed, and hence slower, at the 
completion temperature, but the
opposite is true for BM1. The
discrepancies are largest at tree-level, and reduce significantly at one-loop.

Comparing the upper and lower panels of Figure~\ref{fig:rate_at_percolation}
shows significantly better agreement on $\log(\Gamma/\lambda_3^4)$ between methods at $\Tself$, compared to at
$\Tlat$.
It should be noted that measuring $T_\text{f}$ on the lattice already requires
us to have computed the nucleation rate. The comparison with perturbation theory
in the upper plot of Fig.~\ref{fig:rate_at_percolation} thus principally helps
us to isolate the effect of computing the rate with different methods while
keeping the temperature fixed.
To some extent, this explains
the large discrepancies found in Ref.~\cite{Gould:2024chm}, which made
comparisons at fixed temperature, akin to the upper panel.
However, solving Eq.~\eqref{eq:tperc} for $\Tself$ approximately fixes the
value of $\log(\Gamma/\lambda_3^4)$, which is therefore relatively
insensitive to the specific form of the temperature dependence of the rate.
This insensitivity has even been widely used in the literature, whereby
authors approximate Eq.~\eqref{eq:tperc} by $-\log(\Gamma/\lambda_3^4)\approx
S_0$, for some value $S_0$, taken to be 126 in Ref.~\cite{Ekstedt:2022ceo} and
140 in Ref.~\cite{Wainwright:2011kj}. Within this approximation, the value of
$\log(\Gamma/\lambda_3^4)$ at $\Tself$ is simply $S_0$ regardless of the
method used to compute the rate.

\begin{figure}[tb]
  \includegraphics[width=0.5\textwidth]{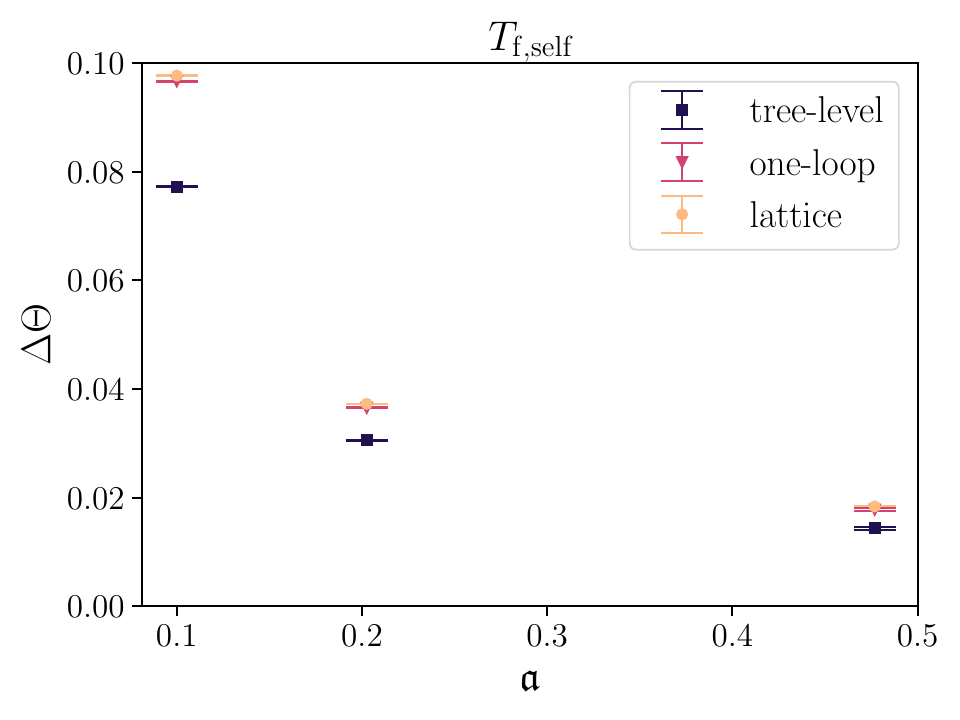}
  \caption{Difference in the interaction measure $\Delta \Theta$ (normalised by
  the temperature) at the self-consistent
  completion temperature $\Tself$
  across our three benchmark parameter points, plotted against the perturbative
  expansion parameter $\mathfrak{a}$. There is very good agreement at one-loop
  order between lattice and perturbation theory. Note that the relatively
  large uncertainty at tree-level for BM1, our most weakly-coupled point, is due
  to the uncertainty in the estimation of the
  completion temperature (see Table~\ref{tab:thermo_results}).
  \label{fig:trace_anomaly_at_percolation}}
\end{figure}

Figure~\ref{fig:trace_anomaly_at_percolation} shows the difference in the
interaction measure at $\Tself$ for all three benchmark points. In this case,
the agreement between lattice and perturbation theory is very good. In particular,
at one-loop order, the perturbative and lattice data are almost
indistinguishable on the figure, even for the parameter point with largest
coupling.
For the more weakly coupled points, BM1 and BM2, this improvement is
further improved to the per mille level
if the perturbative expression is evaluated at $\Tlat$ rather than
at $\Tself$.

At a fixed temperature, our results
support the observation in Ref.~\cite{Gould:2024chm} that, at a given loop order,
agreement between perturbation theory and the lattice is much worse for the
nucleation rate than for homogeneous thermodynamic observables like the
difference in the interaction measure.
For the value of the nucleation rate, this effect is ameliorated by evaluating at the
self-consistent completion temperature for each method, rather than at the same
absolute temperature. However, the opposite is true for the thermodynamic
observables, where the agreement between methods is best at a fixed temperature.

\begin{figure}[tb]
  \includegraphics[width=0.45\textwidth]{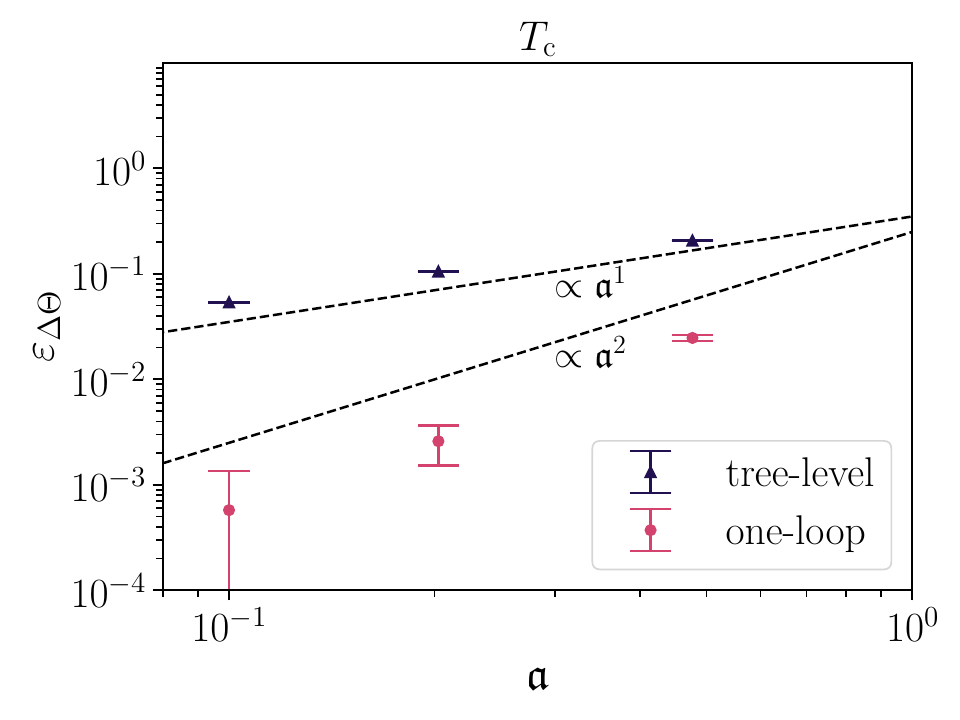}
  \hfill
  \includegraphics[width=0.45\textwidth]{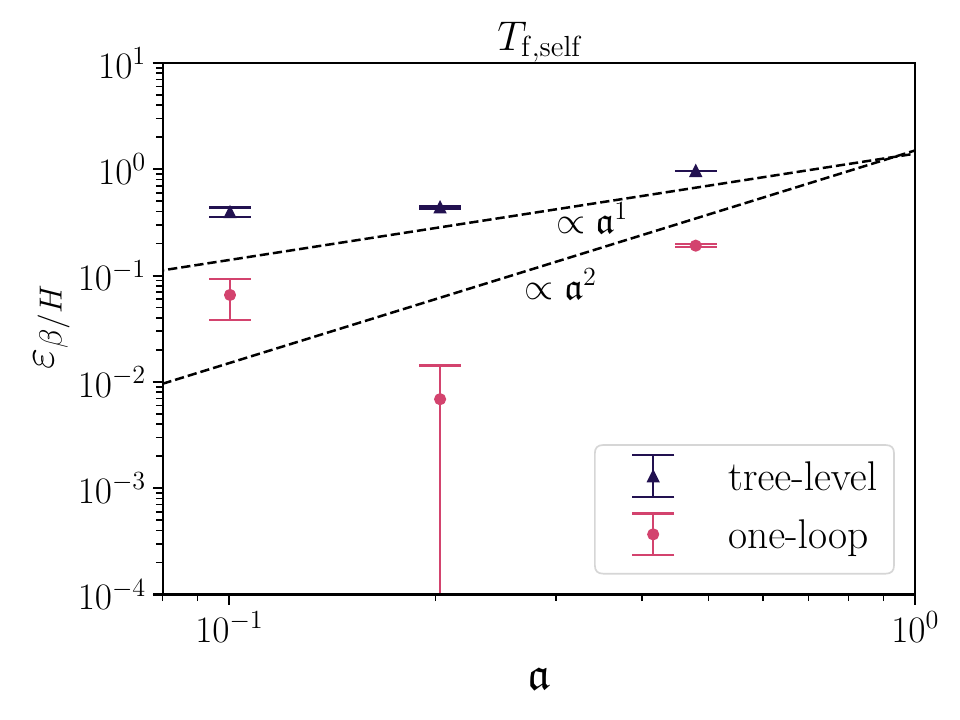}
  \caption{Convergence of perturbative predictions towards the lattice results
  across our three benchmark parameter points, plotted against the perturbative
  expansion parameter $\mathfrak{a}$. The expected rate of convergence at
  $n$-loop order is expected to scale as $\propto
  \mathfrak{a}^{n+1}$; indicative power laws are shown in the figure
  (dashed lines). Note that the difference in the interaction measure
  $\Delta\Theta$ has been evaluated at $T_{\rm c}$ here so that it reflects purely
  equilibrium thermodynamics, uncontaminated by the nucleation rate.
  \label{fig:convergence}
  }
\end{figure}

In the weak-coupling limit $\mathfrak{a}\to 0_+$, introduced in Eq.~\ref{eq:expansion_parameter_3d_definition}, if there are no obstructions such as additional saddlepoints, the perturbative approximation should become exact.
For a given observable $\mathcal{O}$, to quantify the convergence of perturbative estimates towards the lattice result, we define $\varepsilon_{\mathcal{O}}$ as the relative deviation between lattice and perturbation theory
\begin{equation}
  \varepsilon_{\mathcal{O}} \equiv \left|\frac{\mathcal{O}_\text{lat}-\mathcal{O}_\text{pt}}{\mathcal{O}_\text{lat}}\right| \,.
\end{equation}
For sufficiently small perturbative expansion parameter $\mathfrak{a}$, and at fixed $n$-loop order, we expect that as $\mathfrak{a}\to 0_+$,
\begin{equation} \label{eq:deviation_scaling}
  \varepsilon_\mathcal{O}^{n\text{-loop}} = O(\mathfrak{a}^{n+1}) \,.
\end{equation}
Note that this scaling for the relative errors holds for a very wide range
of different observables, including
most of
those we have measured.
There can be $\log\mathfrak{a}$ corrections to this scaling but, given $\mathfrak{a}$
only varies over a factor $\sim 4$ across our benchmark points, we neglect
logarithms in what follows.

In Fig.~\ref{fig:convergence}, we show
$\varepsilon_{\Delta \Theta}$ and $\varepsilon_{\beta/H}$. The perturbative calculations were performed at a fixed renormalisation scale, and
the errors on $\varepsilon_\mathcal{O}$ are due solely to
$\mathcal{O}_\text{lat}$.
For both observables, Fig.~\ref{fig:convergence} shows that the tree-level predictions do appear
to converge towards the lattice as the coupling $\mathfrak{a}$ decreases.
The one-loop predictions also agree better than at tree level.
For $\varepsilon_{\Delta \Theta}$ the rate of convergence at tree-level and
one-loop is in reasonably good agreement with the asymptotic scaling expectations from
Eq.~\eqref{eq:deviation_scaling}, indicated by dashed lines. However, for
$\varepsilon_{\beta/H}$, while
there is some degree of convergence as the coupling $\mathfrak{a}$ decreases,
it is not clear that it agrees with the asymptotic scaling expectations.
Deviation from asymptotic scaling may be due to the presence of a local
zero in $\varepsilon_{\beta/H}$ (in the vicinity of BM2), or due to logarithms
or multiple higher order terms
competing in magnitude.
We also note that for a given parameter point and loop order $\varepsilon_{\beta/H}$ is noticeably larger than $\varepsilon_{\Delta
\Theta}$, in agreement
with the conclusions of Ref.~\cite{Gould:2024chm} that perturbative predictions
of the nucleation rate perform worse than those of static thermodynamic
observables like $\Theta$.

Recently, Ref.~\cite{Zhou:2026vvj} carried out simulations of the same model
we consider, utilising the expanded ensemble method of
Ref.~\cite{Hallfors:2025key}. They studied the nucleation rate at a fixed
temperature, where the rate, $\log\Gamma \sim -360$, is more suppressed than we consider. Their parameter point has $\mathfrak{a}\approx 0.16$, so lies in
between our BM1 and BM2, and they found one-loop perturbation theory to differ
from the lattice by $8\%$ at the simulation temperature. This is broadly in
agreement with our results for the nucleation rate evaluated at the simulation temperature.

As a final application of our lattice simulations, we can contribute to a recent debate about the dependence of the nucleation rate on the damping parameter $\gamma$~\cite{Pirvu:2024nbe, Hirvonen:2025hqn, Gould:2026mtl}. Lattice simulations at zero damping in $1+1$ dimensions showed a significantly slower nucleation rate~\cite{Pirvu:2024nbe} compared to the perturbative predictions~\cite{Langer:1969bc}.
However, agreement with perturbation theory improved as the damping parameter $\gamma$ was increased.
Together, Refs.~\cite{Pirvu:2024nbe, Hirvonen:2025hqn, Gould:2026mtl} showed that this discrepancy was due to the failure of configurations near the critical bubble to thermalise at small $\gamma$. An open question remains about the relevance of these results for higher dimensional field theories. At large damping, good agreement was found for a scalar model in $3+1$ dimensions~\cite{Dutka:2025ghb}.

\begin{figure}[tb]
  \includegraphics[width=1\columnwidth]{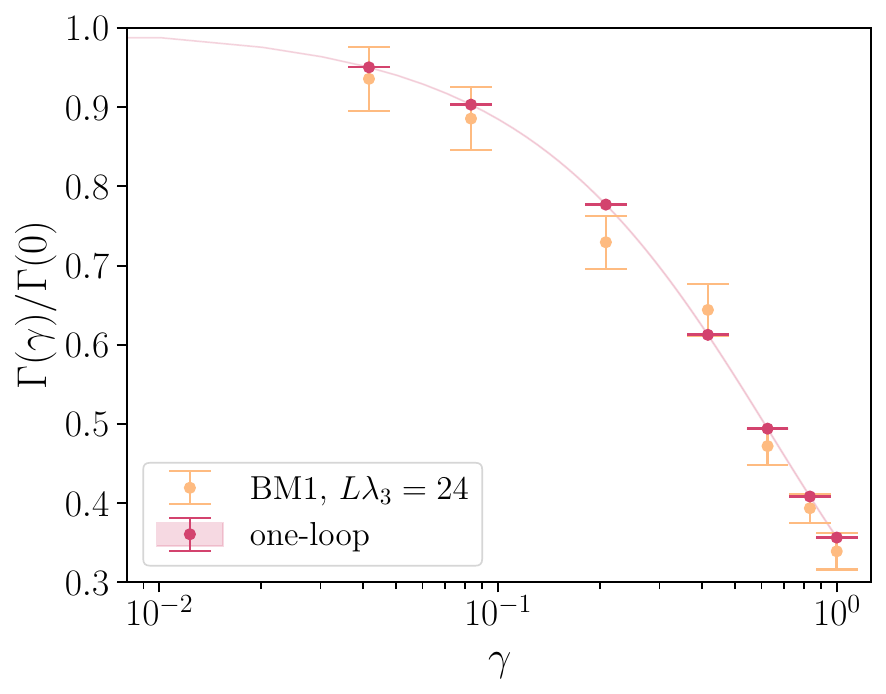}
  \caption{Nucleation rate $\Gamma$ (BM1) as a function of the damping coefficient $\gamma$, normalised to $\Gamma(\gamma=0)$.  The error bands on $\Gamma(\gamma)/\Gamma(0)_\text{pt}$ are not visible, due to the RG scale variation in $\lambda_-$ being minimal.}
  \label{fig:damping}
\end{figure}

In the Yukawa model we consider, and to the order we work at, the effective damping parameter of the IR modes is zero, $\gamma=0$. In practice however, to avoid our finite lattices heating up as the bubble expands, we take $\gamma=1/L$ such that we reach $\gamma\to 0_+$ in the infinite volume limit~\cite{Moore:2001vf}. In order to contribute to this recent debate, we have performed a series of additional simulations at larger values of $\gamma$. The results are reported in Fig.~\ref{fig:damping}. The perturbative results show the one-loop dynamical prefactor due to Langer~\cite{Langer:1969bc}
\begin{align} \label{eq:Langer}
  \frac{\Gamma(\gamma)}{\Gamma(0)} = \frac{\sqrt{|\lambda_-|+\frac{\gamma^2}{4}}-\frac{\gamma}{2}}{\sqrt{|\lambda_-|}} \,.
\end{align}
Our lattice results agree well with the perturbative Eq.~\eqref{eq:Langer} over the full range of $\gamma$. However, the simulation method we have used~\cite{Moore:1998swa, Moore:2000jw, Moore:2001vf} cannot exclude the possibility of oscillon-like configurations reducing the rate at small $\gamma$~\cite{Gould:2026mtl}. This effect could be captured by direct `wait-and-see' simulations, or using the method of Ref.~\cite{Gould:2026mtl} for strongly exponentially suppressed transitions.

Theoretical uncertainties are a thorny issue for studies of cosmological phase
transitions~\cite{Croon:2020cgk, Athron:2022jyi, Gould:2024jjt, Chala:2024xll, Kierkla:2026bnm}. Comparisons between
lattice simulations and perturbation theory have often shown only qualitative
agreement, and at times large discrepancies~\cite{Gould:2019qek, Niemi:2020hto, Niemi:2024axp}.
In this light, one of the main achievements of the present paper is the
demonstration that lattice and perturbation theory can be made to agree to relatively
high precision, even
for the nucleation rate and related observables. Doing so was highly nontrivial, and required taking significant care on both sides: controlled reweighting, and continuum and infinite volume limits, functional determinants computed without approximation, and observables computed self-consistently.

Our conclusions are relatively reassuring for perturbative studies of strongly
first-order cosmological phase transitions. Perturbation theory does appear to
converge for all the observables studied, almost as expected.
Nevertheless, we also find that at fixed couplings and fixed order in
perturbation theory, uncertainties in the nucleation rate are significantly larger than
those in pure thermodynamic quantities.
Whether or not these conclusions carry over to models with gauge fields and more degrees of freedom remains an open question.

\begin{acknowledgments}

  The authors would like to thank Kari Rummukainen for insightful discussions.
  O.G.
  was
  supported by
  the Research Funds of the University of Helsinki,
  U.K. Science and Technology Facilities Council (STFC) Consolidated Grant
  ST/T000732/1,
  a Research Leadership Award from the Leverhulme Trust,
  and a Royal Society Dorothy Hodgkin Fellowship, grant number DHF\textbackslash{}R1\textbackslash{}221001.
  A.K.
  was supported by Research Council of Finland grant no. 328958, the European Research Council grant \textsl{CoCoS}, no. 101142449, and a travel grant from Oskar Öflunds Stiftelse sr.
  D.J.W.
  was
  supported by Research Council of Finland grant nos. 324882, 328958, 349865 and 353131.
  The authors also wish to acknowledge CSC -- IT Center for Science, Finland, for computational resources.

  \smallskip
 No generative AI was used at any stage of this project, including the
  writing of code and the preparation of the manuscript.
\end{acknowledgments}

\section*{Data access statement}
Data supporting this paper is available from Zenodo at \url{https://doi.org/10.5281/zenodo.24752491}.

\clearpage

\bibliography{scalnuc_long}

\clearpage

\appendix

\section{Relationship to cosmological processes}
\label{sec:cosmo}

In this Appendix we give the details required to connect our lattice simulation results to cosmological `phase transition' parameters. These include $\beta$, the inverse duration of the phase transition (related to the nucleation rate) and $\alpha$, the strength of the phase transition (related to some measure of the energy released during the transition).

The speed of sound $c_\mathrm{s}$ is also of importance. Extending the bag model to the constant sound speed `template model' (where the speed of sound is constant, but not necessarily $1/\sqrt{3}$, in both phases), and adopting a `pseudotrace'-based $\alphaT$ are enough to fully describe the hydrodynamics of the phase transition (and thus the principal source of gravitational waves)~\cite{Giese:2020rtr,Giese:2020znk}. This holds under the assumption that the sound speed does not strongly depend on the temperatures experienced during the phase transition -- but we do, in fact, see some temperature dependence in the stable phase.

It remains to compute the wall velocity and then any cosmological observables of interest (such as a gravitational wave power spectrum). However, we defer these to future work
for various reasons. For example, our model embedding is itself not a widely-studied candidate for a gravitational wave signal from a thermal phase transition, and should instead be treated as a toy model with interesting, representative thermodynamics. Furthermore we do not compute the wall velocity in the present work, rather we set it to 0.1 in our calculation of $T_\text{f}$. Not knowing the precise value of $v_\mathrm{w}$ would then be the principal source of theoretical uncertainty in the resulting gravitational wave power spectrum, whose amplitude goes roughly as $v_\mathrm{w}^3$ -- a much stronger dependence than that of $\beta/H$ upon $v_\mathrm{w}$. However, our results are immediately useable in packages such as PTtools~\cite{Maki:2025ykv} if desired.

\subsection{Nucleation rate, completion temperature}
\label{eq:nucleation_percolation}

We begin by motivating Eq.~\ref{eq:tperc} (derived in Ref.~\cite{Huber:2007vva}, with an earlier, similar calculation in Ref.~\cite{Anderson:1991zb}) and calculating $\beta$, the inverse duration of the phase transition at the nucleation temperature.

We need the Friedmann equation to be able to relate the temperature $T$ to the Hubble rate $H = \dot{a}/a$ (with $a$ the scale factor). For a radiation-dominated universe filled with a relativistic plasma, we have
\begin{equation}
H(T)^2 = \frac{8\pi G}{3} \frac{\pi^2}{30} g_*(T) T^4,
\end{equation}
where $g_*(T)$ is the effective number of relativistic degrees of freedom for energy densities. In what follows we assume it is constant.

Suppose the measured nucleation rate per unit volume $\Gamma(T)$ can still be parametrised in the usual way, even for lattice simulations
\begin{equation}
\Gamma(T) = A T^4 e^{-S(T)}
\end{equation}
where $A$ is an $\mathrm{O}(1)$ constant that ensures the correct dimensionality. This expression should be taken as a definition of $S(T)$ (which resembles the perturbative `bounce' action in form, even if it is measured from simulations). The infinitesimal probability of nucleating a bubble in a causal volume $\sim 1/H^3$ in a time interval $\mathrm{d}t$ is
\begin{equation}
\frac{\Gamma(t)}{H(t)^3} \, \mathrm{d}t \sim -\frac{T^3}{H(T[t])^4} A  e^{-S(T)} \mathrm{d}T
\end{equation}
where we have used $(1/T) (\mathrm{d}T/\mathrm{d}t) = -H(T)$ (this expression and the time-temperature relationship $t\propto 1/T^2$ can be obtained via the Friedmann equation).

We label the time at which a bubble is nucleated by $t'$ and the time at which the system is observed $t_\text{obs}$, with corresponding temperatures at nucleation $T'$, and observation, $T_\text{obs}$.
The radius of the bubble is then best expressed as an integral equation,
\begin{align}
R(t_\text{obs},t')  & = v_\mathrm{w}  \int_{t'}^{t_\text{obs}} \mathrm{d} t \  \frac{a(t_\text{obs})}{a(t)} \\
\Rightarrow \quad R(T_\text{obs},T') & = - v_\mathrm{w} \int_{T'}^{T_\text{obs}} \mathrm{d} T \  \frac{1}{T H(T)} \frac{a(T_\text{obs})}{a(T)}
\end{align}
where we have neglected the initial bubble radius (which will be microscopic compared to the Hubble radius) and the acceleration of the bubble to its terminal velocity $v_\mathrm{w}$.
Since we have assumed radiation domination, we have $a(T_\text{obs})/a(T) = T/ T_\text{obs}$ and so
\begin{equation}
 R(T_\text{obs},T') = v_\mathrm{w}\frac{T_\text{obs}}{H(T_\text{obs})} \left[ \frac{1}{T_\text{obs}} - \frac{1}{T'} \right].
\end{equation}

The fraction of the universe $h_\text{ms}$ remaining in the metastable phase at some time $t$ is given by the Johnson-Mehl-Avrami-Kolmogorov (JMAK) equation~\cite{Athron:2023xlk}
\begin{equation}
h_\text{ms}(t) = e^{-\mathcal{V}_\text{s}^\text{ext}(t)}
\end{equation}
where $\mathcal{V}_\text{s}^\text{ext}$ is the `extended' fractional volume in the stable phase that does not account for the overlapping of the expanding bubbles. Note that, somewhat counterintuitively, this gives the volume fraction in the metastable phase in terms of the (extended) volume fraction in the stable phase (see Ref.~\cite{Guth:1981uk} for the first application of the JMAK equation to this problem).

We obtain the expected extended volume fraction at $t_\text{obs}$ by taking the product of the total nucleation rate in a causal volume $\Gamma(t')/H(t')^3$ and the final bubble volume $(4/3)\pi [R(t_\text{obs},t')]^3$ at the observation time for a bubble nucleated at that earlier time $t'$, integrating over the history of the phase transition (we could say it starts at the time $t_\mathrm{c}$ corresponding to the critical temperature $T_\mathrm{c}$). This yields
\begin{align}
  \mathcal{V}_\text{s}^\text{ext}(t_\text{obs}) & = 
   H(t_\text{obs})^3 
  \int_{t_\mathrm{c}}^{t_\text{obs}} \mathrm{d}t' \  \frac{\Gamma(t')}{H(t')^3} \frac{4}{3} \pi \left[R(t_\text{obs},t')\right]^3 \\
\Rightarrow \; \mathcal{V}_\text{s}^\text{ext}(T_\text{obs}) & = - H(T_\text{obs})^3  \int_{T_\mathrm{c}}^{T_\text{obs}} \mathrm{d}T' \  \frac{T'^3}{H(T')^4} A  e^{-S(T')} \nonumber \\
& \qquad \times \frac{4}{3} \pi \left[R(T_\text{obs},T')\right]^3,
\end{align}
where the additional prefactor of $H(t_\text{obs})^3$ arises from us averaging again over the causal volume.
The full expression is then
\begin{multline}
h_\text{ms}(T_\text{obs}) = \exp \bigg[ -  \frac{4}{3} \pi  v_\mathrm{w}^3 T_\text{obs}^3 \\ \times \int_{T_\text{obs}}^{T_\mathrm{c}} \mathrm{d} T' \  \frac{ T'^3 }{H(T')^4} \; A e^{-S(T')} \left(\frac{1}{T_\text{obs}}-\frac{1}{T'}\right)^3 \bigg]
\end{multline}  

We define `completion' as the time when $1/e$ of space remains in the \textsl{metastable} phase, thus $h_\text{ms}(T_\text{f}) = 1/e$ for consistency with the literature (and since it is equivalent to the requirement $\mathcal{V}_\text{s}^\text{ext}=1$).
Percolation happens rather earlier: for uniform spheres nucleated simultaneously there should be a percolating cluster when $h \approx 0.71$~\cite{Athron:2023xlk}, and recent work suggests exponentially nucleated bubbles have a similar percolation threshold~\cite{SihvonenThesis}.

The value of $\mathcal{V}_\text{s}^\text{ext}$ changes so rapidly as the temperature passes through $T_\text{f}$ that we can Taylor expand the exponential as
\begin{equation}
S(T') \approx S(T_\text{f}) + (T'-T_\text{f})S'(T_\text{f}) + \ldots
\end{equation}
meaning we require
\begin{multline}
1 = \frac{4}{3} \pi  v_\mathrm{w}^3 T_\text{f}^3 A \int_{T_\text{f}}^{T_\mathrm{c}} \mathrm{d} T' \  \frac{ T'^3 }{H(T')^4} \; e^{-S(T_\text{f}) - (T'-T_\text{f})S'(T_\text{f})} \\ \times  \left(\frac{1}{T_\text{f}}-\frac{1}{T'}\right)^3
\end{multline}
or (with $M_\mathrm{pl} \equiv 1/\sqrt{8\pi G}$)
\begin{multline}
\frac{1}{Ae^{-S(T_\text{f})}} = \frac{4}{3} \pi  v_\mathrm{w}^3 T_\text{f}^3 \frac{ M_\mathrm{pl}^4 }{\left(\frac{\pi^2}{90}g_*\right)^2} \\ \times \int_{T_\text{f}}^{\infty} \mathrm{d} T' \  \frac{ 1}{T'^5} \, e^{ - (T'-T_\text{f})S'(T_\text{f})}  \left(\frac{1}{T_\text{f}}-\frac{1}{T'}\right)^3
\end{multline}
where we have set without loss of generality the upper limit of integration to infinity (nucleation is zero at, and above, $T_\mathrm{c}$), and taken $g_*$ to be a constant. The integral can be approximately evaluated assuming $T_\text{f} S'(T_\text{f}) \gg 1$, yielding:
\begin{equation}
\frac{1}{Ae^{-S(T_\text{f})}} = \frac{4}{3} \pi  v_\mathrm{w}^3 T_\text{f}^3 \frac{ M_\mathrm{pl}^4 }{\left(\frac{\pi^2}{90}g_*\right)^2} \\ \frac{6}{T_\text{f}^{11} S'(T_\text{f})^4}.
\end{equation}

With our definition,
the 
phase transition completion
temperature is then determined by~\cite{Huber:2007vva,Caprini:2019egz}
\begin{multline}
  \label{eq:betatp_derived}
   S(T_\text{f}) - \log A 
   \simeq 140.1 - 4\log\left(\frac{T_\text{f}}{100\; \text{GeV}}\right) -4\log\left(\frac{\beta/H}{100}\right)  \\
    + 3\log(v_\mathrm{w}) -2\log(g_*)
\end{multline}
where we have defined $\beta$, the inverse duration of the phase transition
as
\begin{align}
\beta \equiv \frac{\mathrm{d}}{\mathrm{d}t} \log \frac{\Gamma}{T^4} & = - H(T) T \frac{\mathrm{d}}{\mathrm{d} T} \log \frac{\Gamma}{T^4} \\
&  = H(T) T S'(T)
\end{align}
for consistency with Ref.~\cite{Gould:2022ran}. Inserting $g_* = 106.75$ into Eq.~\ref{eq:betatp_derived}, we recover the result\footnote{We note that where $\beta$ appears on its own in Ref.~\cite{Huber:2007vva}, the equivalent formula in the later Ref.~\cite{Caprini:2019egz} has $\beta/H$, which seems to have the right units.} of Ref.~\cite{Huber:2007vva}, which with some adaptations is our Eq.~(\ref{eq:tperc}).

Finally, we note that it is more common to perform the above calculation in terms of time rather than temperature, and this approach may be more enlightening.

\subsection{Thermodynamic quantities at coexistence}

Following Ref.~\cite{Giese:2020rtr} we work with the pseudotrace 
\begin{equation}
  \bar{\theta} = e-p/c_s^2
\end{equation}
in contrast to the trace of the energy momentum tensor\footnote{This quantity, occasionally also called the trace anomaly, appears in some publications with a prefactor of $\frac{1}{4}$. This is usually compensated by a definition of $\alpha_\theta$ which does not have a factor 4 on the numerator. Quoted numerical values of $\alpha_\theta$ would therefore be the same regardless.} $\theta$,
\begin{equation}
  \theta=e-3p  \equiv T^4 \Theta.
\end{equation}

In Refs.~\cite{Giese:2020rtr,Giese:2020znk} it was demonstrated that with the speeds of sound in each phase and the pseudotrace-based $\alphaT$, the hydrodynamics of any ensuing thermal phase transition are fully prescribed (so long as the speeds of sound in each phase do not vary too much as a function of temperature).

Our definition of the phase transition strength is then
\begin{equation}
  \label{eq:alpha}
  \alphaT(T) = \frac{D\bar{\theta}(T)}{3w}
\end{equation}
where $D$ means that one takes the difference between the quantity as measured in the metastable and stable phases.

\begin{table*}[p]
  \begin{center}
\standardExtraRowHeight    
    \begin{ruledtabular}
    \begin{tabular}{lD{(}{(}{8,4}D{(}{(}{8,4}D{(}{(}{8,4}D{(}{(}{8,4}D{(}{(}{8,6}D{(}{(}{8,6}}
      & \multicolumn{2}{c}{BM1} & \multicolumn{2}{c}{BM2} & \multicolumn{2}{c}{BM3} \\ \midrule
      $T_\text{f,tree-level}\; (\mathrm{GeV})$ & \multicolumn{2}{c}{$2702.16(197)\hspace{-0.50em}$} & \multicolumn{2}{c}{$2875.19(267)\hspace{-0.50em}$} & \multicolumn{2}{c}{$2992.61(62)$} \\
      $T_\text{f,one-loop}\; (\mathrm{GeV})$ & \multicolumn{2}{c}{$2626.52(249)\hspace{-0.50em}$} & \multicolumn{2}{c}{$2839.99(319)\hspace{-0.50em}$} & \multicolumn{2}{c}{$2989.19(84)$} \\
      $T_\text{f,lat}\; (\mathrm{GeV})$ & \multicolumn{2}{c}{$2622.03(58)$} & \multicolumn{2}{c}{$2832.26(13)$} &  \multicolumn{2}{c}{$2986.660(2)$}\\ \midrule
      & \multicolumn{1}{c}{$\Tself$} & \multicolumn{1}{c}{$\Tlat$} & \multicolumn{1}{c}{$\Tself$} & \multicolumn{1}{c}{$\Tlat$} & \multicolumn{1}{c}{$\Tself$} & \multicolumn{1}{c}{$\Tlat$} \\ \midrule
      $|\log \Gamma|^{\text{pt, tree-level}}$ & 100.11(4) & 69.29(80) & 97.93(9) & 49.62(276) & 86.35(32) & 16.38(528) \\
      $|\log \Gamma|^{\text{pt, one-loop}}$  & 101.81(4) & 100.16(95) & 99.37(9) & 90.57(375) & 88.33(29) & 57.50(950) \\
      $|\log \Gamma|^{\text{pt, lat}}$ & \multicolumn{2}{c}{$101.54(23)$} & \multicolumn{2}{c}{$99.45(14)$} & \multicolumn{2}{c}{$89.04(6)$}\\ \midrule
      $\left(\beta/H\right)_\text{tree-level}$ & 1395(12) & 760(6) & 4806(104) & 2106(79) & 8.2(6)\times 10^4 & 1.4(2)\times 10^4\\
      $\left(\beta/H\right)_\text{one-loop}$ & 939(8) & 911(7) & 3395(63) &2978(109) & 5.0(4)\times 10^4 & 2.7(4)\times 10^4 \\ 
      $\left(\beta/H\right)_\text{lat}$ & \multicolumn{2}{c}{$1000(30)$} & \multicolumn{2}{c}{$3341(25)$}& \multicolumn{2}{c}{$4.15(2) \times 10^4$}\\ \midrule 
      $\Theta_\text{stable}^{\text{pt, tree-level}}$ & 0.105146(5) & 0.111146(4) & 0.332597(20) & 0.342510(17) & 0.216487(102) & 0.216982(89) \\
      $\Theta_\text{stable}^{\text{pt, one-loop}}$ & 0.107722(5) & 0.108055(5) & 0.338284(22) & 0.340080(22) & 0.214951(104) & 0.215170(99) \\
      $\Theta_\text{stable}^{\text{lat}}$ & \multicolumn{2}{c}{$0.108034(7)$} & \multicolumn{2}{c}{$0.339965(3)$} & \multicolumn{2}{c}{$0.2149074(8)$}\\ \midrule
      $\Theta_\text{metastable}^{\text{pt, tree-level}}$ & 0.182384(43) & 0.205686(45) & 0.363158(118) & 0.376519(129) & 0.230 823(240) & 0.231534(302) \\
      $\Theta_\text{metastable}^{\text{pt, one-loop}}$& 0.204353(43) & 0.205754(44) & 0.374828(118)  & 0.377303(120) & 0.232755(239) & 0.233122(250) \\
      $\Theta_\text{metastable}^{\text{lat}}$ & \multicolumn{2}{c}{$0.205706(22)$} & \multicolumn{2}{c}{$0.377240(4)$}& \multicolumn{2}{c}{$0.2332944(8)$ }\\ \midrule
      $\alpha_{\bar{\theta},\text{tree-level}}$ & 0.013 728(82)& 0.016 994(10)& 0.006 241(76)& 0.007 031(31)& 0.002665(71)& 0.002709(73) \\
      $\alpha_{\bar{\theta},\text{one-loop}}$ & 0.017 386(122)& 0.017 590(10)& 0.007 550(95) &0.007 707(30) & 0.003 316(75)& 0.003 345(65)\\
      $\alpha_{\bar{\theta},\text{lat}}$ & \multicolumn{2}{c}{$0.017582293(2178)$} & \multicolumn{2}{c}{$0.007718167(199)$} & \multicolumn{2}{c}{$0.003426139(8)$}  \\
    \end{tabular}
  \end{ruledtabular}
    \caption{Thermodynamic quantities estimated at $\Tself$ in a self-consistent manner for each method: tree-level results are evaluated at $T_\text{f,tree-level}$; one-loop results are evaluated at  $T_\text{f,one-loop}$, and lattice results 
    at $\Tlat$. We also estimate the perturbation theory results using $\Tlat$ as an input, where BM1 exhibits the best agreement with perturbation theory, agreeing at one-loop within 0.019\% in the stable phase on the interaction measure.}
    \label{tab:thermo_results}
  \end{center}
\end{table*}

In Table~\ref{tab:thermo_results} we quote $\alphaT$ at the
completion temperature $T_\text{f}$ for our various calculational approaches and benchmark points. Other choices of $\alpha$, as well as the full thermal history of our phase transition, can if desired be reconstructed from the quantities we plot in Figures~\ref{fig:thermo_part1} and~\ref{fig:thermo_part2}.

\begin{figure*}[p]
  \includegraphics[width=0.3\textwidth]{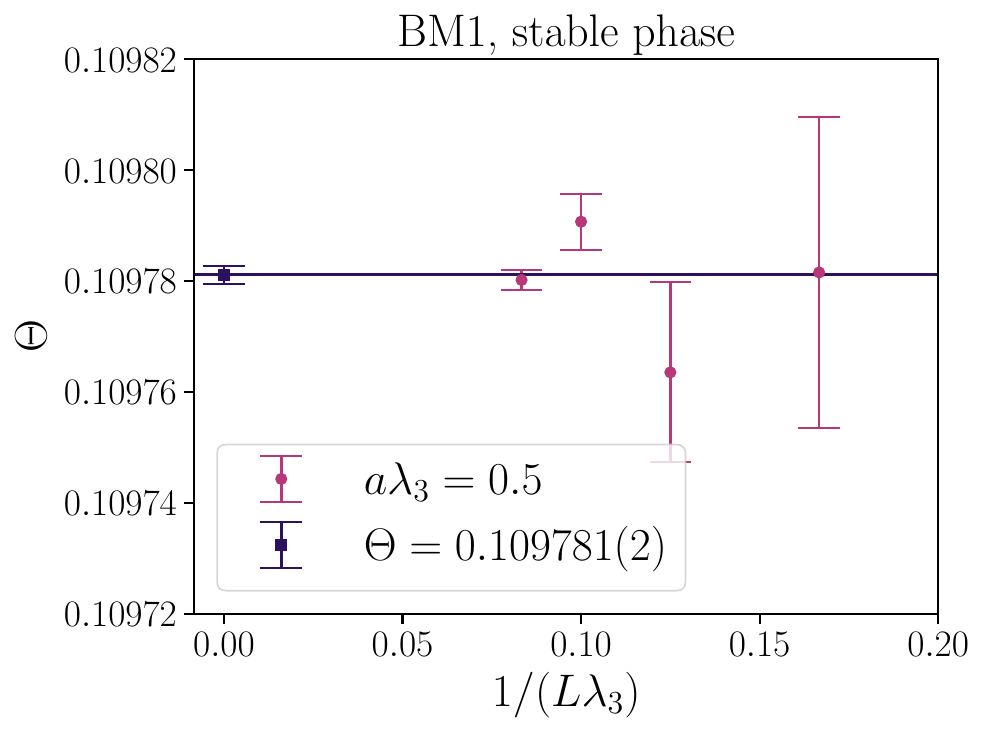}
  \hfill
  \includegraphics[width=0.3\textwidth]{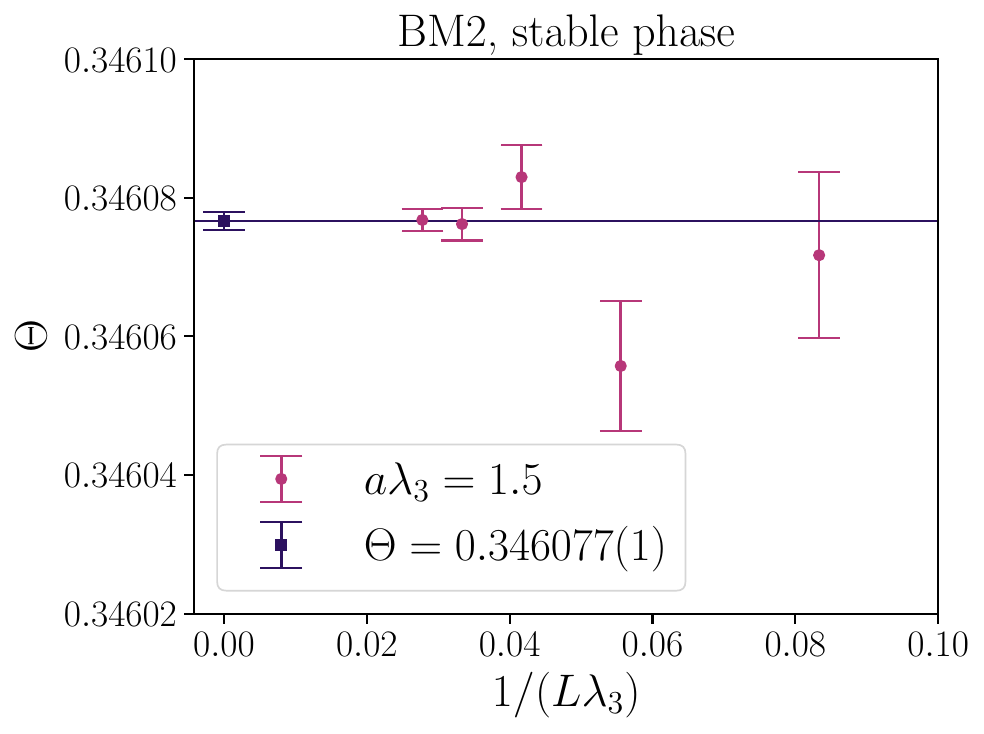}
  \hfill
  \includegraphics[width=0.3\textwidth]{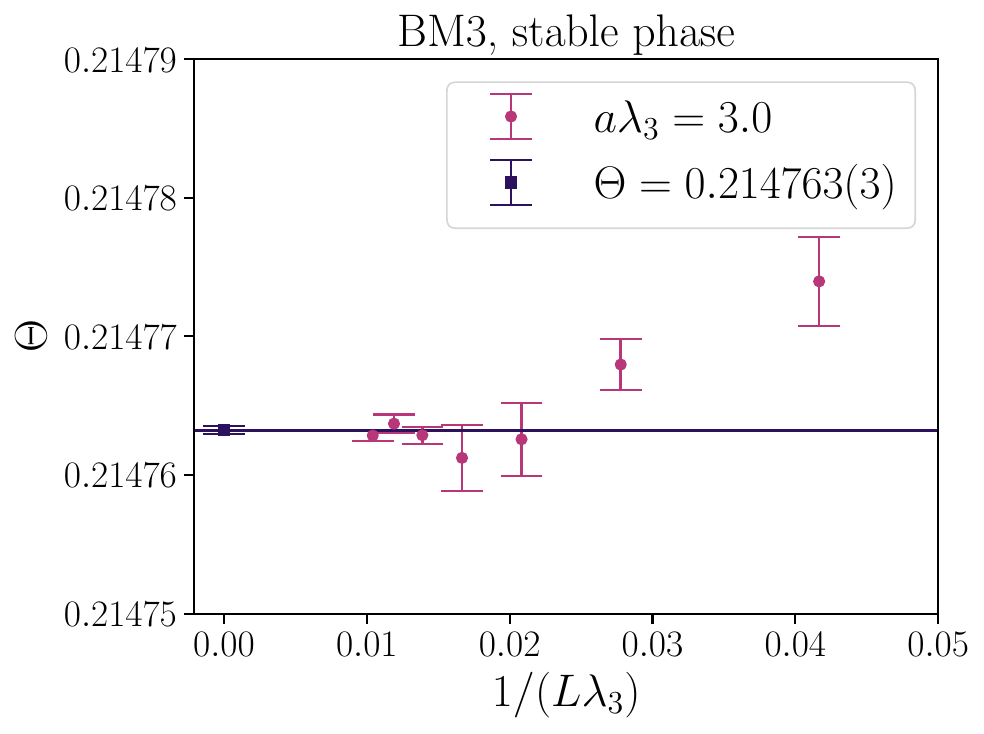}
  \hfill
  \includegraphics[width=0.3\textwidth]{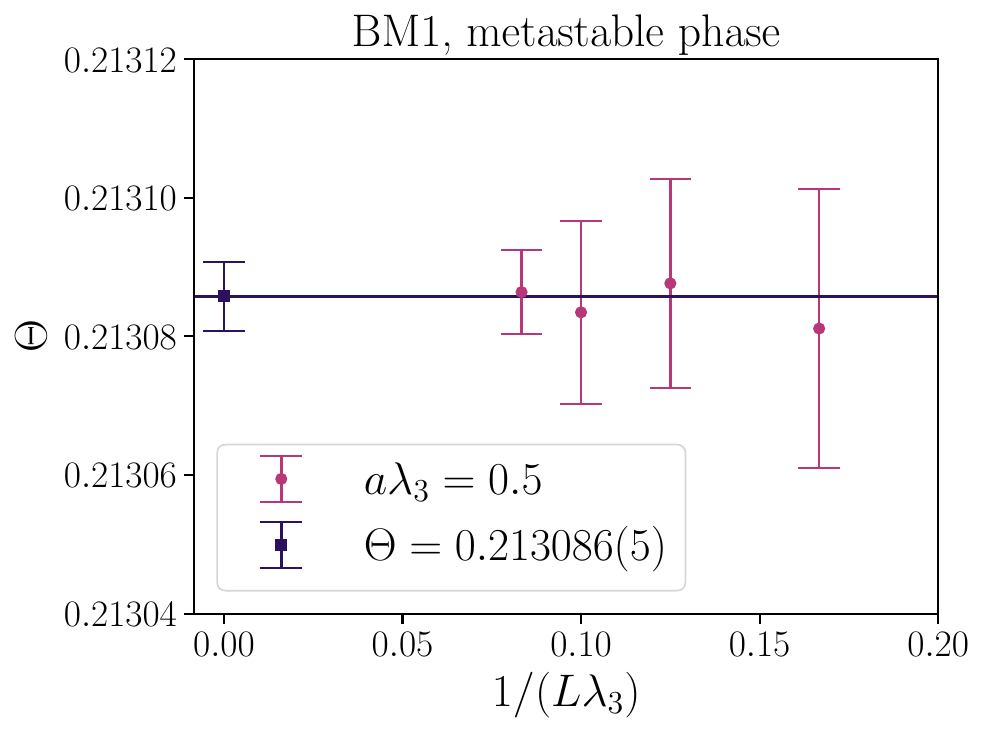}
  \hfill
  \includegraphics[width=0.3\textwidth]{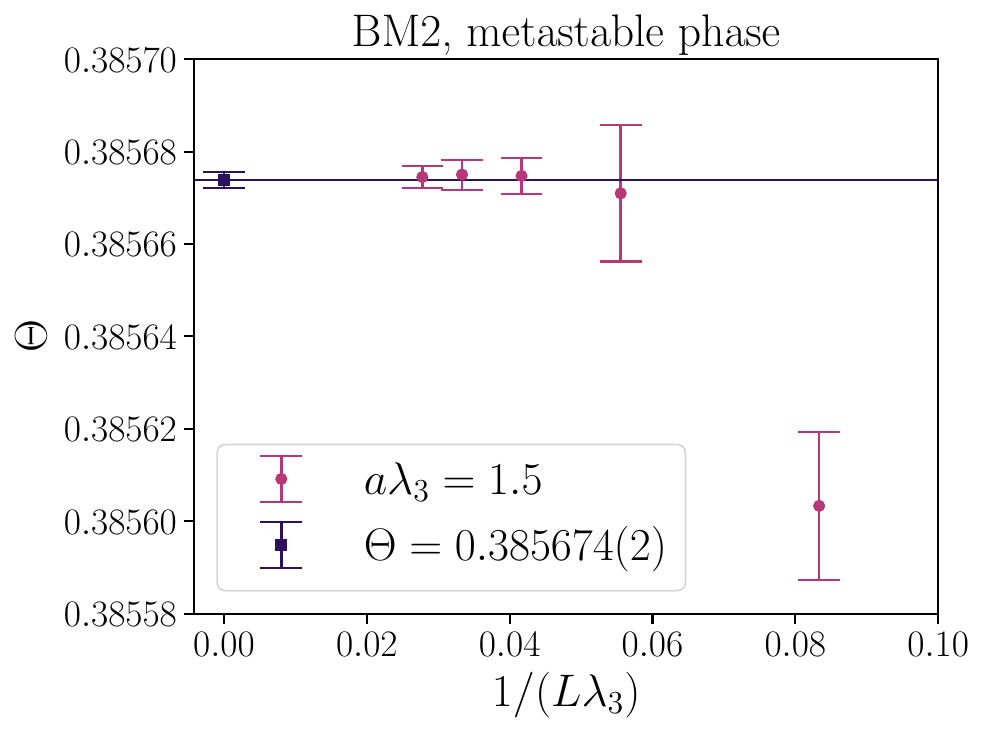}
  \hfill
  \includegraphics[width=0.3\textwidth]{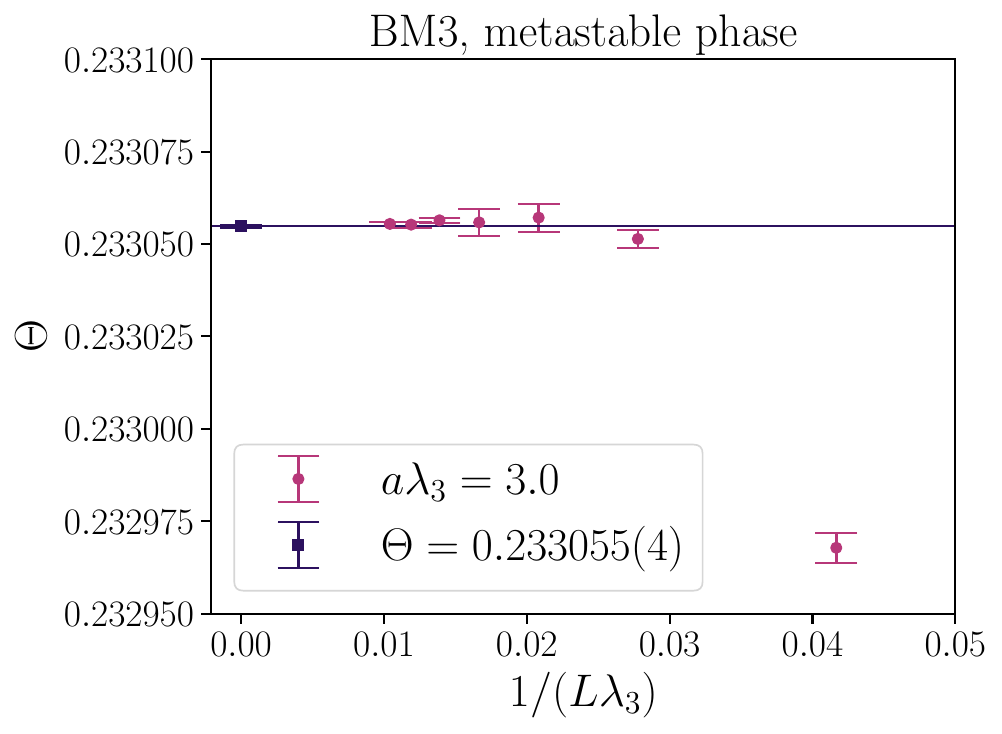}
  \caption{Plots of the interaction measure $\Theta$ as a function of simulation side length, at the simulation temperature $T_\text{sim}$, well into the phase co-existence. We show the infinite volume limits for both the stable and metastable phases for each benchmark, fitting to a constant line. The legend shows the infinite volume extrapolated value of $\Theta$ when fitting to a constant.} 
  \label{fig:trace_anomaly_vol_limit}
\end{figure*}

\subsection{Infinite volume limit of $\Theta$} \label{app:infinite_volume}

In Fig.~\ref{fig:trace_anomaly_vol_limit} we present the infinite volume limits for the interaction measure
$\Theta$, both in the stable and metastable phase.
For the simulations presented here and in
Section~\ref{sec:thermodynamic_observables}, we simulate at relatively small
lattices, see the lines labelled `thermo' in Table~\ref{tab:sim_vols}.
Since we do not need to resolve the bubble branch and metastable phase bulk
fluctuations are not an issue at small volumes, we adopt the simpler order
parameter (Eq.~\ref{eq:op_lin}). This provides a simpler reweighting for our
Monte Carlo samples, as we want to investigate the temperature dependent
behaviour of the thermodynamic observables, but simulate only at a single
$T_\text{sim}$ for a given benchmark point, see Table~\ref{tab:bench_params} for
the temperatures.

We conclude that the infinite volume limit is under control. This agrees with Ref.~\cite{Gould:2021dzl}, where it was also 
observed that the infinite volume limit of $\Delta \langle \phi \rangle$ is rapidly approached.

\end{document}